\documentclass[12pt]{article}
\usepackage[margin=1in]{geometry}
\usepackage{amsmath,amssymb,amsthm}
\usepackage{booktabs}
\usepackage{graphicx}
\usepackage{caption}
\usepackage{subcaption}
\usepackage{setspace}
\usepackage{natbib}
\usepackage{threeparttable}
\usepackage{multirow}
\usepackage{dcolumn}
\usepackage{xcolor}
\usepackage{float}
\usepackage{rotating}
\usepackage{enumitem}
\usepackage{longtable}
\usepackage[hidelinks]{hyperref}
\usepackage{xurl}
\usepackage{microtype}
\usepackage{tikz}
\usepackage{lmodern}
\usepackage[T1]{fontenc}
\usepackage{placeins}
\renewcommand{\thesection}{\Roman{section}}
\renewcommand{\thesubsection}{\Alph{subsection}}

\makeatletter
\renewcommand{\@seccntformat}[1]{\csname the#1\endcsname.\quad}
\makeatother
\DeclareCaptionLabelSeparator{aerdash}{---}
\newtheorem{proposition}{Proposition}
\newtheorem{theorem}{Theorem}
\newtheorem{corollary}{Corollary}
\newtheorem{assumption}{Assumption}

\newcommand{\E}{\mathbb{E}}

\newcommand{\CS}{\mathrm{CS}}
\newcommand{\CV}{\mathrm{CV}}
\newcommand{\figpath}{figures}

\newcommand{\tabnote}[1]{\begin{minipage}{\textwidth}\footnotesize\emph{Notes:} #1\end{minipage}}
\newcommand{\NWeeks}{138}
\newcommand{\NModels}{362}
\newcommand{\NProducts}{448}
\newcommand{\NObs}{15,390}
\newcommand{\FirstWeek}{2024-02-12}
\newcommand{\LastWeek}{2026-10-12}
\newcommand{\NEntrants}{338}
\newcommand{\MatchedModels}{545}
\newcommand{\ORModelsTotal}{880}
\newcommand{\MatchedTokenShare}{85}
\newcommand{\Alpha}{0.186}
\newcommand{\AlphaSE}{0.076}

\newcommand{\ElastMedian}{\ensuremath{-}0.15}
\newcommand{\ElastWeighted}{\ensuremath{-}0.32}
\newcommand{\SigmaIndex}{1.807}
\newcommand{\SigmaIndexSE}{0.423}

\newcommand{\CSTotalLastWeek}{3.99 billion}

\newcommand{\CSTotalSample}{44.67 billion}
\newcommand{\TopModel}{DeepSeek V4 Flash 0731 (Max)}

\newcommand{\EntrantsCSLifetime}{11.27 billion}
\newcommand{\OpenShareEntrantCS}{63}
\newcommand{\EntrantCSMedianFirstThirteen}{589 thousand}

\newcommand{\ORCaptures}{437}
\newcommand{\AASnapshots}{421}
\newcommand{\AAModels}{785}
\newcommand{\MedianEntries}{3}
\newcommand{\MedianExits}{1}

\newcommand{\NRepricings}{299}

\newcommand{\FrontierRatio}{5.0}
\newcommand{\FrontierFirst}{6.1}
\newcommand{\FrontierLast}{30.6}
\newcommand{\PriceFirst}{2.28}
\newcommand{\PriceLast}{1.33}
\newcommand{\IndexFirst}{3.0}
\newcommand{\IndexLast}{40.0}
\newcommand{\UnmatchedShare}{15.2}

\newcommand{\FirstStageCS}{96.9}
\newcommand{\FirstStageFE}{34.7}
\newcommand{\SSIndex}{1.15}
\newcommand{\SSIndexSE}{0.29}
\newcommand{\SSWTPIndexTen}{6.21}
\newcommand{\SSOpen}{0.16}
\newcommand{\SSOpenSE}{0.45}

\newcommand{\SSWTPFree}{\ensuremath{-}6.89}
\newcommand{\SSContext}{0.60}

\newcommand{\AlphaCSIV}{0.058}

\newcommand{\AlphaCSOLS}{0.031}

\newcommand{\AlphaFEOLS}{0.148}
\newcommand{\AlphaFEOLSSE}{0.074}
\newcommand{\AlphaFEIV}{0.279}
\newcommand{\AlphaFEIVSE}{0.416}
\newcommand{\Age}{0.286}

\newcommand{\SigmaConstRCIV}{0.202}
\newcommand{\SigmaConstRCIVSE}{75.166}

\newcommand{\AlphaRCPRICE}{0.430}
\newcommand{\AlphaRCPRICESE}{0.235}
\newcommand{\SigmaPriceRCPRICE}{0.208}
\newcommand{\SigmaPriceRCPRICESE}{0.121}

\newcommand{\OpenEntrants}{193}

\newcommand{\SpendLastWeek}{185.3 million}
\newcommand{\CSoverSpendLastWeek}{21.5}

\newcommand{\EntrantsCSCI}{6.36 billion to 239.73 billion}
\newcommand{\BootDraws}{999}

\newcommand{\RankCorrRequests}{0.87}
\newcommand{\TopTenOverlapRequests}{4}
\newcommand{\ApiOverlapCells}{4,075}
\newcommand{\ApiWeeksOverlap}{67}
\newcommand{\ApiTotalRatio}{1.02}

\newcommand{\ApiShareCorr}{0.92}
\newcommand{\ApiWithinTwenty}{62}
\newcommand{\NApiWeeks}{22}
\newcommand{\ApiMatchedShare}{84}
\newcommand{\ORVolumeOctT}{164}

\newcommand{\CSTotalAlphaArchive}{7.56 billion}

\newcommand{\SupplyMedianMarkup}{5.67}
\newcommand{\SupplyShareNonneg}{27}

\newcommand{\SupplyShareNonnegHigh}{41}
\newcommand{\SupplyMedianRatio}{1.05}

\newcommand{\LogPriceSigma}{0.992}
\newcommand{\LogPriceSigmaSE}{0.529}

\newcommand{\CSTotalLogPrice}{44.77 billion}
\newcommand{\EntrantsLogPrice}{9.93 billion}

\newcommand{\AlphaProgramming}{0.214}

\newcommand{\SigmaIndexProgramming}{2.31}
\newcommand{\CSLastProgramming}{15.46}
\newcommand{\CSTotalProgramming}{24.94 billion}

\newcommand{\EntrantsProgrammingShare}{53}
\newcommand{\AlphaRoleplay}{0.470}

\newcommand{\ElastRoleplay}{\ensuremath{-}0.29}
\newcommand{\WTPRoleplay}{0.28}

\newcommand{\AlphaTechnology}{0.122}

\newcommand{\WTPTechnology}{6.24}

\newcommand{\CSLastTechnology}{12.16}

\newcommand{\AlphaScience}{0.338}

\newcommand{\WTPScience}{2.35}

\newcommand{\DiDStackedAlphaPropCuts}{0.169}
\newcommand{\DiDStackedAlphaPropCutsSe}{0.063}

\newcommand{\DiDPlaceboN}{999}

\newcommand{\CatCorr}{0.88}
\newcommand{\CatWithin}{48}
\newcommand{\CatClassified}{95}
\newcommand{\CatSDCat}{0.51}
\newcommand{\CatSDPlat}{0.46}
\newcommand{\DecayLambda}{0.072}

\newcommand{\DecayHalfLife}{10}

\newcommand{\SteadyStateSum}{21.88 billion}

\newcommand{\SteadyRankCorr}{0.99}
\newcommand{\MicroAlpha}{0.180}
\newcommand{\MicroAlphaSE}{0.023}
\newcommand{\MicroSigmaIndex}{1.69}
\newcommand{\MicroSigmaIndexSE}{0.13}

\newcommand{\MicroMarkets}{74}

\newcommand{\MicroPiIndexTechnology}{0.353}

\newcommand{\MicroPiIndexTranslation}{1.500}

\newcommand{\MicroEntrantsShareProgramming}{56}
\newcommand{\MicroWeightProgramming}{36}

\newcommand{\MicroFitMaxDev}{0.128}
\newcommand{\OverlapPairs}{17,373}
\newcommand{\OverlapIdentical}{99}

\newcommand{\OverlapWithinTen}{99}
\newcommand{\TableChartRatio}{1.00}
\newcommand{\DayRatio}{0.16}

\newcommand{\FlowThirteenShare}{20}

\newcommand{\FlowFiftyTwoShare}{91}

\newcommand{\NestedRho}{0.58}

\newcommand{\HostOpenAlpha}{5.54}
\newcommand{\HostOpenAlphaSE}{0.95}
\newcommand{\HostOpenN}{5,765}
\newcommand{\HostOpenFirstStage}{\ensuremath{-}0.108}
\newcommand{\HostOpenFirstStageT}{13.2}
\newcommand{\HostOpenProducts}{139}
\newcommand{\HostOpenOLSAlpha}{\ensuremath{-}0.188}
\newcommand{\HostOpenOLSAlphaSE}{0.055}
\newcommand{\HostOpenElast}{\ensuremath{-}2.4}

\newcommand{\DiversionTopTen}{17}
\newcommand{\DiversionMedian}{38}

\newcommand{\IncPost}{\ensuremath{-}0.2}
\newcommand{\IncPre}{\ensuremath{-}1.9}
\newcommand{\IncBase}{\ensuremath{-}0.6}
\newcommand{\IncShareCut}{14}
\newcommand{\IncBaseShareCut}{2}
\newcommand{\IncReg}{\ensuremath{-}4.1}
\newcommand{\IncRegSE}{2.3}
\newcommand{\IncRegProp}{\ensuremath{-}2.7}
\newcommand{\IncRegPropSE}{1.3}
\newcommand{\IncCutsUSD}{15.0 million}
\newcommand{\IncEntrantsUSD}{989.2 million}
\newcommand{\IncRatioPct}{1.5}
\newcommand{\IncRegAbs}{4.1}
\newcommand{\IncPlaceboP}{0.14}

\newcommand{\IncRegTwentyFive}{0.5}
\newcommand{\IncRegSETwentyFive}{1.1}

\newcommand{\AsymNUp}{73}
\newcommand{\AsymNDown}{83}
\newcommand{\AsymUpStatic}{0.42}
\newcommand{\AsymUpStaticSE}{0.15}
\newcommand{\AsymDownStatic}{0.13}
\newcommand{\AsymDownStaticSE}{0.07}
\newcommand{\AsymUpSR}{0.099}
\newcommand{\AsymUpSRSE}{0.043}
\newcommand{\AsymDownSR}{0.037}
\newcommand{\AsymDownSRSE}{0.017}
\newcommand{\AsymUpLR}{0.37}
\newcommand{\AsymDownLR}{0.14}
\newcommand{\AsymPStatic}{0.04}
\newcommand{\AsymPDyn}{0.14}
\newcommand{\LIAlpha}{0.190}
\newcommand{\LIAlphaSE}{0.076}
\newcommand{\LIPi}{0.89}
\newcommand{\LIPiSE}{4.22}
\newcommand{\LISigma}{0.47}
\newcommand{\LISigmaSE}{1.29}
\newcommand{\LIIndexMean}{2.71}
\newcommand{\LIIndexMedian}{2.42}
\newcommand{\LIIndexSD}{1.35}

\newcommand{\LIEntrants}{11.04 billion}
\newcommand{\LIRankCorr}{1.000}

\newcommand{\AlphaSEWeek}{0.026}

\newcommand{\IORatioAll}{17.3}

\newcommand{\NoStealthAlpha}{0.231}

\newcommand{\IndexLastAlpha}{0.183}

\newcommand{\IndexLastRankCorr}{1.000}

\newcommand{\TruncAlpha}{0.295}
\newcommand{\TruncAlphaSE}{0.044}

\newcommand{\TruncEntrants}{7.06 billion}

\newcommand{\TruncRankCorr}{0.993}
\newcommand{\TruncTopTen}{10}

\newcommand{\PropPriceAlpha}{0.181}
\newcommand{\PropPriceAlphaSE}{0.078}

\newcommand{\PropPriceRankCorr}{1.000}
\newcommand{\PropPriceTopTen}{10}
\newcommand{\PropPriceElastMedian}{\ensuremath{-}0.15}
\newcommand{\PVEvents}{299}
\newcommand{\PVProducts}{93}
\newcommand{\PVPaidProducts}{337}
\newcommand{\PVPropEvents}{36}
\newcommand{\PVPropCuts}{25}
\newcommand{\PVPropInc}{11}
\newcommand{\PVPropProducts}{27}
\newcommand{\PVPropMedian}{35}
\newcommand{\PVOpenEvents}{263}

\newcommand{\PVOpenProducts}{67}
\newcommand{\PVOpenMedian}{18}
\newcommand{\PVPropVarShare}{89}

\newcommand{\PVPropVarShareTok}{57}

\newcommand{\PVFreeWeeks}{2037}
\newcommand{\PVFreeModels}{86}
\newcommand{\PVOpenHeldWeeks}{3139}
\newcommand{\AlphaSETwoWay}{0.077}

\newcommand{\BlendRatio}{17}
\newcommand{\BlendAlpha}{0.290}
\newcommand{\BlendAlphaSE}{0.101}

\newcommand{\RegimeJulyCorr}{0.78}
\newcommand{\RegimeJulyN}{43}
\newcommand{\RegimeFebCorr}{0.40}
\newcommand{\RegimeFebN}{81}

\newcommand{\BlendScalePct}{36}

\newcommand{\RWEnterpriseRankCorr}{0.99}
\newcommand{\RWEnterpriseTopTen}{10}
\newcommand{\RWEnterpriseTopThree}{DeepSeek V4 Flash 0731 (Max); Hy3; MiMo-V2.5}

\newcommand{\RWPlatformRankCorrMain}{0.97}

\newcommand{\RWProgWeight}{54}
\newcommand{\IncEventsShare}{43}
\newcommand{\IncEntrantsShare}{67}
\newcommand{\IncRegShare}{0.3}
\newcommand{\IncRegSEShare}{0.7}

\newcommand{\IncRatioPctShare}{1.4}

\newcommand{\PlatGrowthAprToMay}{65}
\newcommand{\PlatGrowthMayToOct}{1.08}
\newcommand{\ORVolumeFirstB}{12}

\newcommand{\ORVolumeMayTwentySixT}{26}
\newcommand{\ORVolumeMidTwentyFiveT}{2.2}

\newcommand{\IdInvAlpha}{5.38}
\newcommand{\IdRatioPten}{5.38}
\newcommand{\IdRatioPninety}{5.52}

\newcommand{\IdSpearman}{1.000}
\newcommand{\IdTopTenCS}{49}
\newcommand{\IdTopTenTok}{48}

\newcommand{\IdOpenShareTok}{63}
\newcommand{\IdNestedRatio}{6.08}
\newcommand{\IdNestedPten}{6.08}
\newcommand{\IdNestedPninety}{6.41}
\newcommand{\IdNestedRho}{0.58}
\newcommand{\IdNestedAlpha}{0.069}
\newcommand{\LinRCEntrants}{5.88}
\newcommand{\LinRCRatio}{0.52}

\newcommand{\ElMeasProp}{\ensuremath{-}1.10}
\newcommand{\ElMeasOpen}{\ensuremath{-}0.33}

\newcommand{\ElRCProp}{\ensuremath{-}0.65}
\newcommand{\ElRCOpen}{\ensuremath{-}0.09}
\newcommand{\ElVertProp}{\ensuremath{-}182}
\newcommand{\ElVertOpen}{\ensuremath{-}401}
\newcommand{\NEventsEl}{39}

\newcommand{\RatioAtMatchProp}{0.60}
\newcommand{\RatioAtMatchOpen}{0.30}
\newcommand{\VNEntrants}{0.13}

\newcommand{\VNRatio}{85}
\newcommand{\VNTopTen}{72}

\newcommand{\VNA}{0.044}
\newcommand{\VNASE}{0.010}
\newcommand{\VNOpenShare}{36}
\newcommand{\VNZeroShare}{90}

\newcommand{\VLaRatio}{68}

\newcommand{\VLbRatio}{59}

\newcommand{\VNElastMedian}{\ensuremath{-}10833}

\newcommand{\VNHalfLife}{5}

\newcommand{\VNFlowFiftyTwo}{48}

\newcommand{\LcBase}{0.179}

\newcommand{\LcTrends}{0.111}
\newcommand{\LcTrendsSE}{0.050}
\newcommand{\LcDropEight}{0.270}
\newcommand{\LcDropEightSE}{0.100}

\newcommand{\RCAgebinsAlpha}{0.184}
\newcommand{\RCAgebinsSE}{0.074}

\newcommand{\RCAgebinsPropAlpha}{0.179}
\newcommand{\RCAgebinsPropSE}{0.071}

\newcommand{\ScaleTrend}{1.68}
\newcommand{\HomQ}{97}
\newcommand{\HomI}{95}
\newcommand{\HomPW}{0.154}
\newcommand{\HomMin}{\ensuremath{-}1.58}
\newcommand{\HomMax}{3.52}
\newcommand{\EvPostMinusOne}{0.000}
\newcommand{\EvPostMinusOneSE}{0.106}
\newcommand{\EvPostPre}{0.168}
\newcommand{\EvPostPreSE}{0.065}

\newcommand{\RRTenLo}{\ensuremath{-}0.29}
\newcommand{\RRTenHi}{0.29}

\newcommand{\MatchedTwentyFour}{76}
\newcommand{\MatchedTwentyFive}{95}
\newcommand{\MatchedTwentySix}{89}
\newcommand{\MatchedFirst}{56}
\newcommand{\MatchedLast}{85}
\newcommand{\ProductsApiWeeks}{53}
\newcommand{\ProductsTwentyFive}{164}
\newcommand{\CSShareApiWeeks}{84}

\newcommand{\MultiSigIndex}{1.79}
\newcommand{\MultiSigOpen}{0.00}
\newcommand{\MultiSigTps}{0.16}

\newcommand{\MDSigma}{1.81}
\newcommand{\MDCIHi}{2.06}
\newcommand{\MDJ}{594}
\newcommand{\MDDF}{38}

\newcommand{\MDN}{39}
\newcommand{\SlLevel}{0.156}
\newcommand{\SlLevelSE}{0.077}

\newcommand{\SlLogProp}{0.58}
\newcommand{\SlLogPropSE}{0.35}
\newcommand{\SlLogOpen}{0.22}
\newcommand{\SlLogOpenSE}{0.20}
\newcommand{\SlTierLow}{0.11}
\newcommand{\SlTierLowSE}{0.37}
\newcommand{\SlTierLowPrice}{0.16}
\newcommand{\SlTierMid}{0.41}
\newcommand{\SlTierMidSE}{0.22}
\newcommand{\SlTierMidPrice}{0.80}
\newcommand{\SlTierHigh}{0.65}
\newcommand{\SlTierHighSE}{0.38}
\newcommand{\SlTierHighPrice}{4.81}

\newcommand{\BdLogitLo}{5.88}
\newcommand{\BdLogitHi}{11.76}

\newcommand{\BdLogitTopTen}{50}

\newcommand{\BdTypeLo}{4.46}
\newcommand{\BdTypeHi}{8.92}
\newcommand{\BdTypeOverlap}{4}
\newcommand{\BdTypeOpen}{47}

\newcommand{\BdTypeTopTen}{42}
\newcommand{\BdTypeTopThree}{Kimi K3 (Max), Claude Opus 4.7 (Max), GLM-5.2 (Max)}
\newcommand{\BdTierLo}{3.90}
\newcommand{\BdTierHi}{7.80}

\newcommand{\OpenShareSpend}{22}
\newcommand{\UnCover}{66}
\newcommand{\UnN}{279}
\newcommand{\UnWeeks}{116}
\newcommand{\UnReqSpear}{0.90}
\newcommand{\UnReqOverlap}{5}
\newcommand{\UnTaskSpear}{0.97}
\newcommand{\UnTaskOverlap}{5}

\newcommand{\UnReasTok}{35}
\newcommand{\UnReasTask}{28}
\newcommand{\UnReasReq}{15}
\newcommand{\UnTPTReas}{333}
\newcommand{\UnTPTNon}{97}
\newcommand{\UnAlphaTask}{0.231}
\newcommand{\UnAlphaTaskSE}{0.154}

\newcommand{\GainLogit}{3.42}

\newcommand{\ShareElasticAboveOne}{15}

\newcommand{\TvXi}{0.20}
\newcommand{\TvXiSE}{0.18}
\newcommand{\TvTheta}{0.33}
\newcommand{\TvThetaSE}{0.19}

\newcommand{\TvXiMin}{0.17}
\newcommand{\TvXiMax}{0.26}
\newcommand{\TvThMin}{0.32}
\newcommand{\TvThMax}{0.39}

\newcommand{\TvLamTyp}{1.29}
\newcommand{\TvLamFr}{1.26}

\newcommand{\TvRatio}{0.32}

\newcommand{\TvOverlap}{8}
\newcommand{\TvOpen}{47}

\newcommand{\TvGain}{1.08}

\newcommand{\InWildP}{0.08}

\newcommand{\InAsyP}{0.0004}

\newcommand{\InXiLo}{\ensuremath{-}0.05}

\newcommand{\InXiHi}{0.66}
\newcommand{\InThetaLo}{\ensuremath{-}0.12}

\newcommand{\InThetaHi}{0.71}

\newcommand{\InRatioLo}{0.14}

\newcommand{\InRatioHi}{1.12}

\newcommand{\InOpenLo}{29}

\newcommand{\InOpenHi}{62}

\newcommand{\HmXi}{0.12}
\newcommand{\HmXiSE}{0.06}
\newcommand{\HmTheta}{0.37}
\newcommand{\HmThetaSE}{0.07}

\newcommand{\DyRho}{0.75}

\newcommand{\DyRatio}{0.53}

\newcommand{\TfXi}{\ensuremath{-}0.20}
\newcommand{\TfXiSE}{0.08}

\newcommand{\UcProgXi}{0.09}
\newcommand{\UcProgXiSE}{0.09}
\newcommand{\UcProgTheta}{0.28}
\newcommand{\UcProgThetaSE}{0.19}
\newcommand{\DaEventsStrict}{14}
\newcommand{\DaEventsRelaxed}{24}
\newcommand{\DaSemi}{0.024}
\newcommand{\DaSemiSE}{0.144}
\newcommand{\DaSemiStrict}{0.021}
\newcommand{\DaSemiStrictSE}{0.185}
\newcommand{\DaMapped}{83}

\newcommand{\OrCaptures}{230}
\newcommand{\OrVariants}{1,216}
\newcommand{\OrPriceChangesAll}{2,444}
\newcommand{\OrFirstCapture}{July 2023}
\newcommand{\OrLastCapture}{November 2026}
\newcommand{\OrCoverTok}{82}
\newcommand{\OrCoverProd}{80}
\newcommand{\OrCorrAA}{0.95}
\newcommand{\OrChanges}{679}
\newcommand{\OrProdChanging}{156}
\newcommand{\AaChanges}{358}
\newcommand{\AaProdChanging}{98}
\newcommand{\OrXi}{0.06}
\newcommand{\OrXiSE}{0.02}
\newcommand{\OrTheta}{0.41}
\newcommand{\OrThetaSE}{0.04}

\newcommand{\OrAlpha}{0.218}
\newcommand{\OrAlphaSE}{0.070}
\newcommand{\OrRatio}{0.24}
\newcommand{\OrOverlap}{7}
\newcommand{\OrOpen}{43}
\newcommand{\OrSpear}{0.98}

\newcommand{\OrTopFive}{DeepSeek V4 Flash 0731 (Max); DeepSeek V4.1 Flash (Max); Claude Sonnet 4.6 (Non-reasoning, High); GPT-5.6 Luna (Max); Claude Opus 4.7 (Max)}
\newcommand{\TopFiveSwap}{Hy3 takes the place of Claude Opus 4.7 (Max)}
\newcommand{\OrWildPLt}{=0.003}
\newcommand{\ObXiLo}{0.00}

\newcommand{\ObXiHi}{0.20}
\newcommand{\ObThetaLo}{0.32}

\newcommand{\ObThetaHi}{0.60}

\newcommand{\ObRatioLo}{0.14}
\newcommand{\ObRatioMed}{0.25}
\newcommand{\ObRatioHi}{0.44}
\newcommand{\ObOvLo}{3}
\newcommand{\ObOvMed}{7}

\newcommand{\ObDraws}{999}

\newcommand{\OrMedXi}{0.09}
\newcommand{\OrMedTheta}{0.37}
\newcommand{\OrMedAlpha}{0.057}
\newcommand{\ExEvents}{35}
\newcommand{\ExFreeEnd}{18}
\newcommand{\ExConfirmed}{26}
\newcommand{\ExObsOwn}{0.26}
\newcommand{\ExObsOwnSE}{0.13}
\newcommand{\ExObsNb}{0.12}
\newcommand{\ExObsNbSE}{0.10}

\newcommand{\ExConfNb}{0.01}
\newcommand{\ExConfNbSE}{0.09}

\newcommand{\ExRCOwn}{0.07}

\newcommand{\ExRCNb}{0.00}

\newcommand{\ExPlacOwn}{\ensuremath{-}0.12}
\newcommand{\ExPlacOwnSE}{0.20}
\newcommand{\ExPlacNb}{0.04}
\newcommand{\ExPlacNbSE}{0.05}

\newcommand{\ExVertNb}{0.52}

\newcommand{\ArXi}{0.37}
\newcommand{\ArLo}{0.3}
\newcommand{\ArHi}{0.4}
\newcommand{\ArLR}{43.8}
\newcommand{\ArN}{203,521}

\newcommand{\ArBigGapObs}{10.1}
\newcommand{\ArBigGapLogit}{8.7}
\newcommand{\ArBigGapN}{1,678}
\newcommand{\OutIncidents}{291}
\newcommand{\OutDays}{162}
\newcommand{\OutOwn}{0.41}
\newcommand{\OutOwnSE}{0.14}
\newcommand{\OutOwnNL}{0.34}
\newcommand{\OutOwnNLSE}{0.18}
\newcommand{\GpuFAA}{0.13}
\newcommand{\GpuFOR}{2.77}
\newcommand{\GpuOlsOR}{0.39}
\newcommand{\GpuOlsORSE}{0.13}
\newcommand{\GpuOlsAA}{\ensuremath{-}0.12}
\newcommand{\GpuOlsAASE}{0.28}
\newcommand{\AltOrAlpha}{0.227}
\newcommand{\AltOrAlphaSE}{0.070}
\newcommand{\AltOrRatio}{0.82}
\newcommand{\AltOrSpear}{1.00}
\newcommand{\AltOrOverlap}{10}

\newcommand{\AltAnchAlpha}{0.181}
\newcommand{\AltAnchAlphaSE}{0.079}
\newcommand{\AltAnchRatio}{1.03}
\newcommand{\AltAnchSpear}{1.00}

\newcommand{\AltTruncAlpha}{0.186}

\newcommand{\AltAnchShareFirst}{22}
\newcommand{\AltAnchShareLast}{52}
\newcommand{\FtAaOne}{0.31}

\newcommand{\FtAaTwentyFive}{0.32}
\newcommand{\FtAaFreeShare}{5}
\newcommand{\FtOrOne}{0.24}

\newcommand{\FtOrTwentyFive}{0.25}

\newcommand{\GainPairsLo}{0.49}
\newcommand{\GainPairsHi}{3.83}
\newcommand{\GainOr}{0.80}
\newcommand{\GainOrLo}{0.46}
\newcommand{\GainOrHi}{1.49}
\newcommand{\CwRemap}{10}
\newcommand{\CwDrop}{66}
\newcommand{\CwShare}{0.2}

\renewcommand{\OrRatio}{0.25}

\renewcommand{\OrOverlap}{7}
\renewcommand{\OrOpen}{43}
\renewcommand{\OrSpear}{0.98}
\renewcommand{\OrTopFive}{DeepSeek V4 Flash 0731 (Max); DeepSeek V4.1 Flash (Max); Claude Sonnet 4.6 (Non-reasoning, High); GPT-5.6 Luna (Max); Claude Opus 4.7 (Max)}
\renewcommand{\GainOr}{0.84}
\renewcommand{\TopFiveSwap}{Hy3 takes the place of Claude Opus 4.7 (Max)}
\renewcommand{\FrontierRatio}{9.5}
\renewcommand{\FrontierFirst}{6.1}
\renewcommand{\FrontierLast}{57.6}
\renewcommand{\DiDStackedAlphaPropCuts}{0.236}
\renewcommand{\DiDStackedAlphaPropCutsSe}{0.118}

\renewcommand{\HomMin}{0.00}
\renewcommand{\HomMax}{7.58}
\renewcommand{\HomQ}{328}
\renewcommand{\HomI}{99}
\renewcommand{\HomPW}{0.330}
\renewcommand{\EvPostMinusOne}{0.069}
\renewcommand{\EvPostMinusOneSE}{0.091}
\renewcommand{\EvPostPre}{0.157}
\renewcommand{\EvPostPreSE}{0.124}

\newcommand{\EvPretrendP}{0.11}
\newcommand{\EvPretrendW}{11.7}
\newcommand{\EvPretrendDF}{7}

\renewcommand{\RRTenLo}{\ensuremath{-}0.22}
\renewcommand{\RRTenHi}{0.36}

\renewcommand{\NEventsEl}{35}
\renewcommand{\ElMeasProp}{\ensuremath{-}1.44}
\renewcommand{\ElMeasOpen}{\ensuremath{-}0.10}
\renewcommand{\ElRCProp}{\ensuremath{-}0.89}
\renewcommand{\ElRCOpen}{\ensuremath{-}0.09}
\renewcommand{\ElVertProp}{\ensuremath{-}2,004}
\renewcommand{\ElVertOpen}{\ensuremath{-}401}

\renewcommand{\RatioAtMatchProp}{0.64}
\renewcommand{\RatioAtMatchOpen}{0.83}
\renewcommand{\MDSigma}{4.03}

\renewcommand{\MDCIHi}{6.18}
\renewcommand{\MDJ}{787}
\renewcommand{\MDDF}{34}
\renewcommand{\MDN}{35}

\newcommand{\MDRatioHat}{0.73}
\newcommand{\MDRatioCIHi}{0.58}

\newcommand{\AlphaCIConvLo}{0.031}
\newcommand{\AlphaCIConvHi}{0.327}
\newcommand{\AlphaRegBase}{0.179}
\newcommand{\AlphaLooMin}{0.149}
\newcommand{\AlphaLooMax}{0.272}
\newcommand{\AlphaLooN}{93}
\newcommand{\AlphaLooWithin}{95}
\newcommand{\AlphaRetimed}{0.175}
\newcommand{\AlphaRetimedSE}{0.062}
\newcommand{\AlphaPropListed}{0.185}
\newcommand{\AlphaPropListedSE}{0.064}
\newcommand{\AlphaProdTok}{0.169}
\newcommand{\AlphaProdTokSE}{0.070}
\newcommand{\AlphaProdRegime}{0.191}
\newcommand{\AlphaProdRegimeSE}{0.068}
\newcommand{\AlphaDropBreak}{0.174}
\newcommand{\AlphaDropBreakSE}{0.075}
\newcommand{\TimingN}{36}
\newcommand{\TimingProducts}{27}
\newcommand{\TimingWeek}{5}
\newcommand{\TimingWeekVar}{69}
\newcommand{\TimingLate}{2}
\newcommand{\TimingLateVar}{4}
\newcommand{\TimingEarly}{5}
\newcommand{\TimingEarlyVar}{23}
\newcommand{\TimingNone}{23}
\newcommand{\TimingNoneVar}{4}
\newcommand{\TimingUnobs}{1}

\newcommand{\ShiftBreakPct}{89th}
\newcommand{\ShiftBreakSD}{0.79}
\newcommand{\ShiftMedianSD}{0.65}
\newcommand{\TpPropA}{0.459}
\newcommand{\TpPropASE}{0.243}
\newcommand{\TpPropXi}{0.12}
\newcommand{\TpPropXiSE}{0.06}
\newcommand{\TpPropTheta}{0.62}
\newcommand{\TpPropThetaSE}{0.22}
\newcommand{\TpPropWald}{9.7}
\newcommand{\TpPropP}{0.0080}
\newcommand{\TpPropWild}{0.102}
\newcommand{\TpPropN}{161}
\newcommand{\TpPropCh}{41}
\newcommand{\TpPropChProd}{32}
\newcommand{\TpHostA}{0.790}
\newcommand{\TpHostASE}{0.179}
\newcommand{\TpHostXi}{0.07}
\newcommand{\TpHostXiSE}{0.02}
\newcommand{\TpHostTheta}{0.41}
\newcommand{\TpHostThetaSE}{0.04}
\newcommand{\TpHostWald}{20.6}
\newcommand{\TpHostP}{0.0000}
\newcommand{\TpHostWild}{0.003}
\newcommand{\TpHostN}{337}

\newcommand{\TpHostRatio}{0.26}
\newcommand{\TpRegA}{0.835}
\newcommand{\TpRegASE}{0.186}
\newcommand{\TpRegXi}{0.03}
\newcommand{\TpRegXiSE}{0.02}
\newcommand{\TpRegTheta}{0.40}
\newcommand{\TpRegThetaSE}{0.04}
\newcommand{\TpRegWald}{12.4}
\newcommand{\TpRegP}{0.0021}
\newcommand{\TpRegWild}{0.310}
\newcommand{\TpRegN}{337}

\newcommand{\TaRegWild}{0.289}

\newcommand{\AlphaWildInvLo}{0.037}
\newcommand{\AlphaWildInvHi}{0.407}
\newcommand{\AlphaWildInvP}{0.035}

\newcommand{\TokSwitchDate}{21 July 2025}
\newcommand{\TokSwitchMed}{0.14}
\newcommand{\TokOtherMed}{0.00}
\newcommand{\TokFebMed}{\ensuremath{-}0.04}
\newcommand{\TokNDates}{68}
\newcommand{\TokNPrecise}{81}
\newcommand{\TokMedPrecise}{0.12}
\newcommand{\TokIQRLo}{0.03}
\newcommand{\TokIQRHi}{0.25}
\newcommand{\TokShareOwn}{74}
\newcommand{\TokAlphaB}{0.178}
\newcommand{\TokAlphaC}{0.179}
\newcommand{\TokAlphaCSE}{0.075}
\newcommand{\TokAlphaCL}{0.220}
\newcommand{\TokAlphaCLSE}{0.069}
\newcommand{\TokAlphaSw}{0.206}
\newcommand{\TokAlphaSwSE}{0.076}
\newcommand{\TokShiftPct}{52nd}

\newcommand{\TokReqSlope}{0.88}
\newcommand{\TokReqSlopeSE}{0.15}
\newcommand{\TokUsdSlope}{\ensuremath{-}0.07}
\newcommand{\TokUsdSlopeSE}{0.15}
\newcommand{\TokReqN}{81}

\newcommand{\TokFacMist}{0.18}
\newcommand{\TokFacOAI}{0.07}
\newcommand{\TokFacCoh}{0.03}
\newcommand{\TokFacGoog}{0.07}
\newcommand{\TcCA}{0.854}
\newcommand{\TcCASE}{0.176}
\newcommand{\TcCXi}{0.06}
\newcommand{\TcCXiSE}{0.02}
\newcommand{\TcCTheta}{0.41}
\newcommand{\TcCThetaSE}{0.04}
\newcommand{\TcCWald}{21.4}
\newcommand{\TcCP}{0.0000}
\newcommand{\TcCWild}{0.005}
\newcommand{\TcCN}{337}
\newcommand{\TcCRatio}{0.24}
\newcommand{\TcSwA}{0.777}
\newcommand{\TcSwASE}{0.188}
\newcommand{\TcSwXi}{0.05}
\newcommand{\TcSwXiSE}{0.03}
\newcommand{\TcSwTheta}{0.40}
\newcommand{\TcSwThetaSE}{0.05}
\newcommand{\TcSwWald}{9.5}
\newcommand{\TcSwP}{0.0089}
\newcommand{\TcSwWild}{0.204}
\newcommand{\TcSwN}{337}

\newcommand{\TcAAWild}{0.063}

\newcommand{\TcCrXi}{0.07}

\newcommand{\TcCrTheta}{0.41}

\newcommand{\TcCrWild}{0.003}

\newcommand{\TpArcA}{0.849}
\newcommand{\TpArcASE}{0.195}
\newcommand{\TpArcXi}{0.06}
\newcommand{\TpArcXiSE}{0.02}
\newcommand{\TpArcTheta}{0.41}
\newcommand{\TpArcThetaSE}{0.04}
\newcommand{\TpArcWald}{18.1}
\newcommand{\TpArcP}{0.0001}
\newcommand{\TpArcN}{285}
\newcommand{\TpArcWild}{0.009}

\newcommand{\AtShape}{0.50}
\newcommand{\AtConst}{1.03}
\newcommand{\AtThetaOnly}{0.54}
\newcommand{\AtGammaOnly}{0.93}
\newcommand{\AtHbarRescaled}{0.418}
\newcommand{\AtHbar}{0.847}
\newcommand{\AtAlpha}{0.218}
\newcommand{\AtLogTotal}{\ensuremath{-}1.41}
\newcommand{\AtLogLevel}{\ensuremath{-}0.71}
\newcommand{\AtLogConst}{0.03}
\newcommand{\AtLogTheta}{\ensuremath{-}0.63}
\newcommand{\AtLogGamma}{\ensuremath{-}0.10}
\newcommand{\AtRgTheta}{0.40}
\newcommand{\AtRgRatio}{0.28}
\newcommand{\AtRtXi}{0.21}
\newcommand{\AtRtRatio}{0.79}
\newcommand{\AtRnA}{0.208}
\newcommand{\AtRnRatio}{1.08}
\newcommand{\AtMeanPow}{0.442}
\newcommand{\AtMeanLin}{0.232}

\newcommand{\UnObsN}{36}
\newcommand{\UnObsShare}{16}
\newcommand{\UnObsSpear}{0.87}
\newcommand{\UnObsOverlap}{8}

\newcommand{\FigVolume}{\begin{figure}[t]
\centering\includegraphics[width=\textwidth]{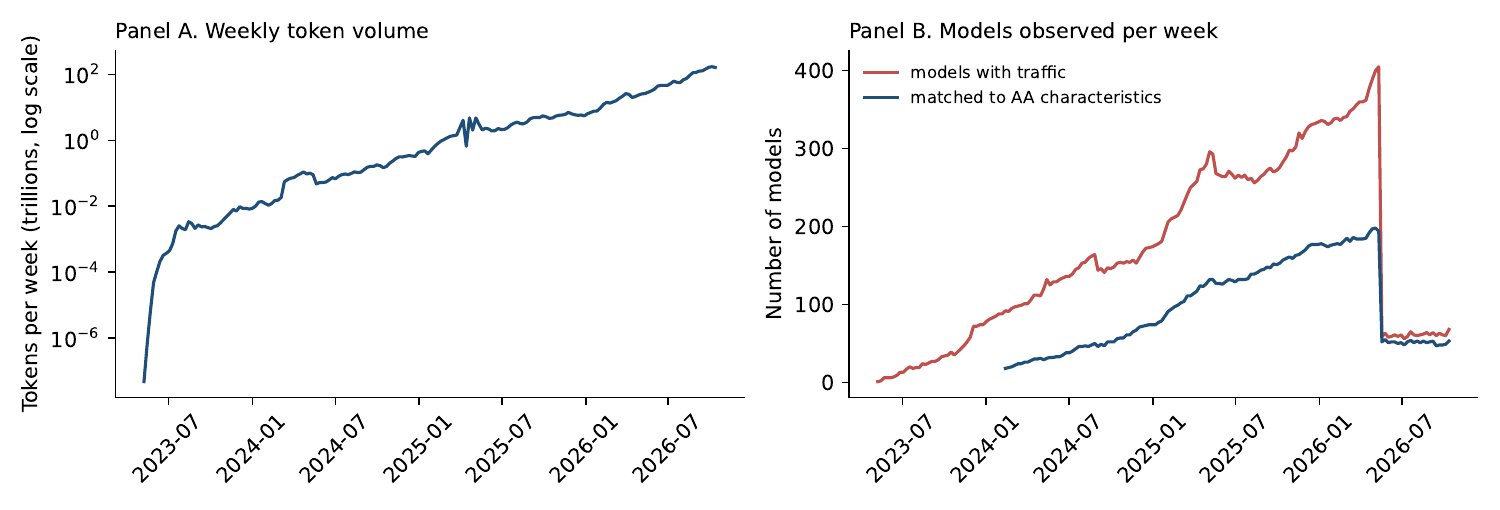}
\caption{Token volume and number of models on OpenRouter, weekly, May 2023 to October 2026}
\label{fig:volume}
\tabnote{Panel A plots total prompt and completion tokens per week across all models on the platform. Panel B plots the number of models with positive traffic and the number matched to Artificial Analysis characteristics and included in the estimation sample. Source: OpenRouter (openrouter.ai/rankings), Internet Archive captures and Data API.}
\end{figure}}

\newcommand{\FigQuality}{\begin{figure}[t]
\centering\includegraphics[width=\textwidth]{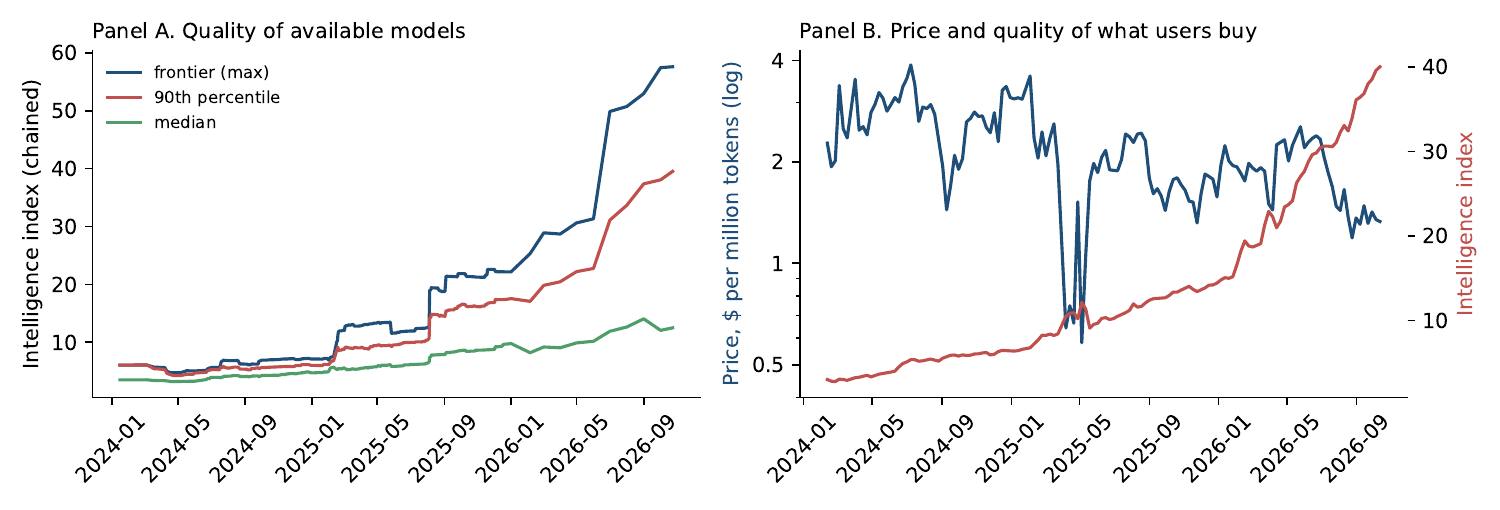}
\caption{The quality of available models and what users buy}
\label{fig:quality}
\tabnote{Panel A: maximum, 90th percentile and median of the chain-linked Artificial Analysis intelligence index across models listed in each capture, on the scale of the October 2026 index. Panel B: token-weighted average blended price (blue, left axis, log scale) and token-weighted average chained intelligence index (red, right axis) of products in the estimation sample, by week. Free tiers enter Panel B at a price of zero; the dip in April 2025 occurs when free pre-release tiers carried about two-thirds of the platform's tokens. The paid-only averages in the text exclude them. Source: based on data from Artificial Analysis (\url{https://artificialanalysis.ai/}) and OpenRouter (\url{https://openrouter.ai/rankings}). The chain-linked index is constructed by the authors and is not endorsed by Artificial Analysis.}
\end{figure}}

\newcommand{\FigPriceQuality}{\begin{figure}[t]
\centering\includegraphics[width=0.85\textwidth]{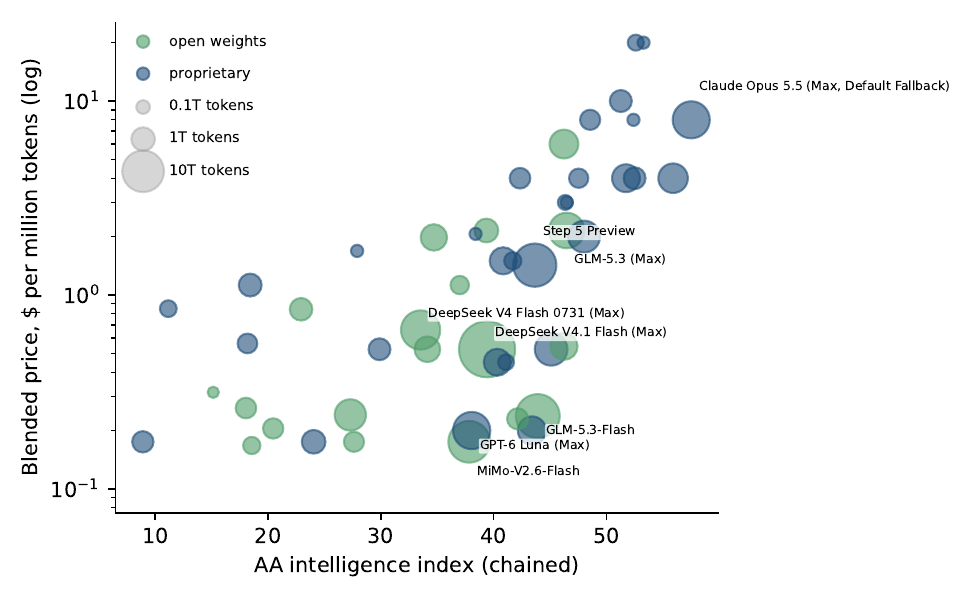}
\caption{Price and quality of paid models in the last sample week}
\label{fig:price_quality}
\tabnote{Each bubble is a paid model in the week of \LastWeek{}; bubble area is proportional to tokens. Green bubbles are open-weight models and blue bubbles proprietary models. Prices are blended at three input tokens per output token. Source: based on data from Artificial Analysis (\url{https://artificialanalysis.ai/}) and OpenRouter (\url{https://openrouter.ai/rankings}). The chain-linked index is constructed by the authors and is not endorsed by Artificial Analysis.}
\end{figure}}

\newcommand{\FigTopModels}{\begin{figure}[t]
\centering\includegraphics[width=0.9\textwidth]{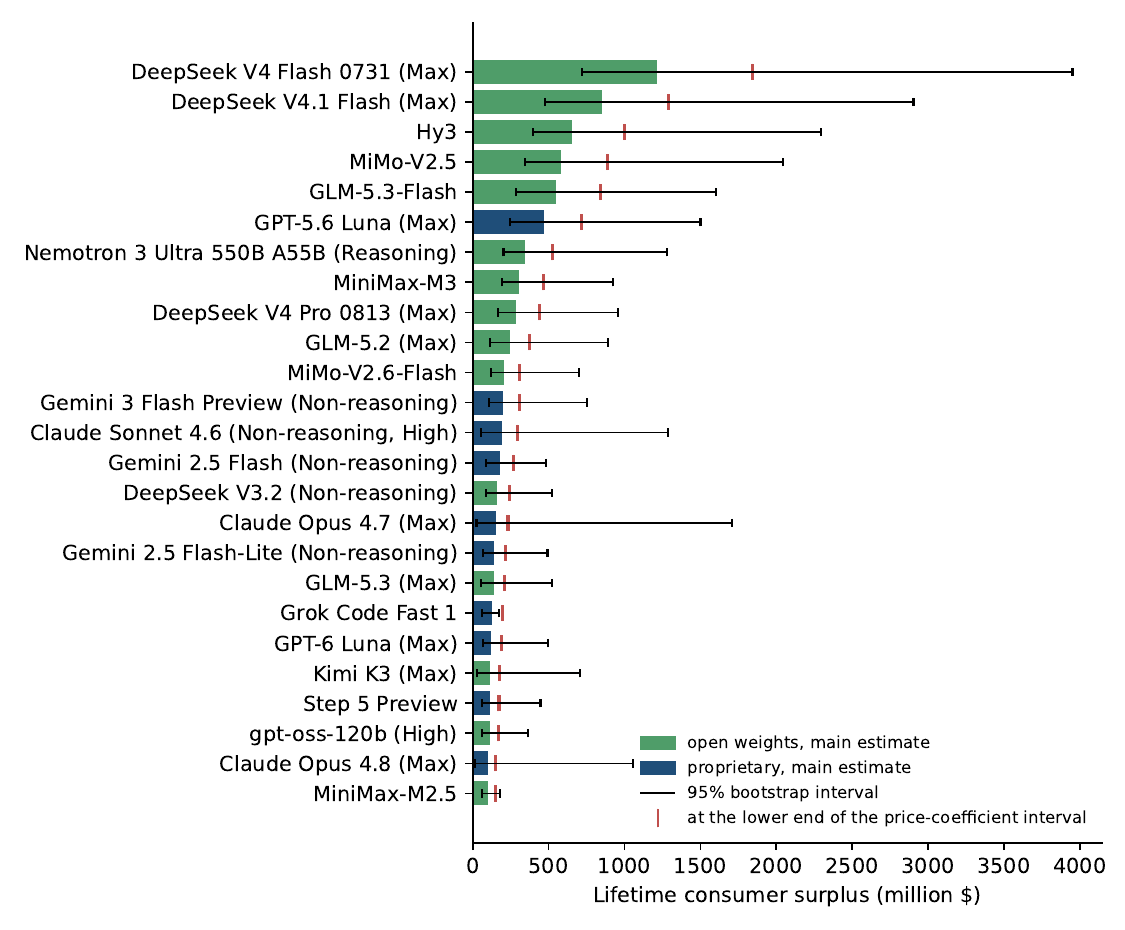}
\caption{The twenty-five entrants with the largest consumer-surplus contribution}
\label{fig:top_models}
\tabnote{Sum over the weeks in which the model is available of the compensating variation of removing it from the choice set, prices of other products held fixed, from the main specification. Green bars are open-weight models.}
\end{figure}}

\newcommand{\FigEntryQuarter}{\begin{figure}[t]
\centering\includegraphics[width=0.85\textwidth]{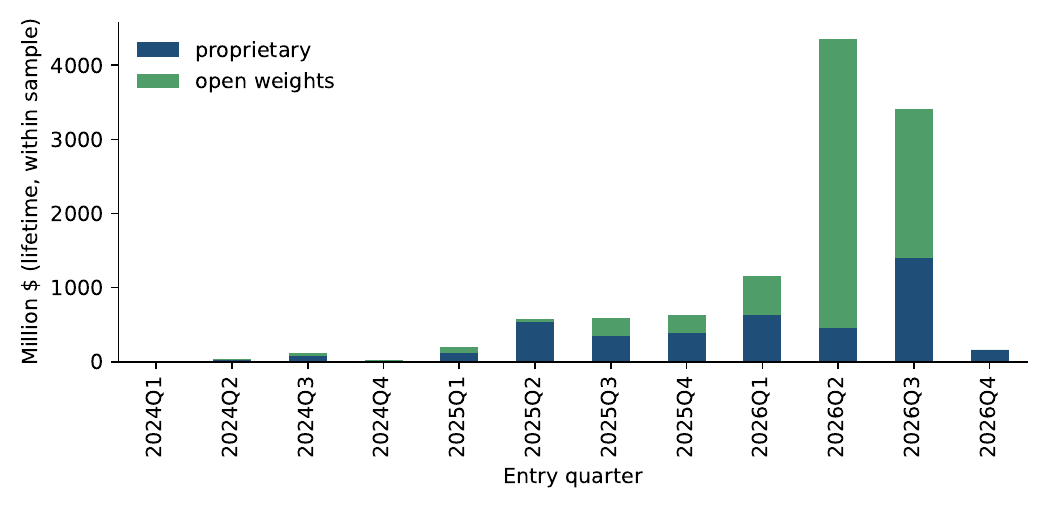}
\caption{Consumer surplus created by entrants, by quarter of entry}
\label{fig:entry_quarter}
\tabnote{Lifetime (within-sample) consumer-surplus contribution of models entering in each quarter, split by whether the model's weights are open. Later quarters are truncated by the end of the sample.}
\end{figure}}

\newcommand{\FigLifecycle}{\begin{figure}[t]
\centering\includegraphics[width=0.8\textwidth]{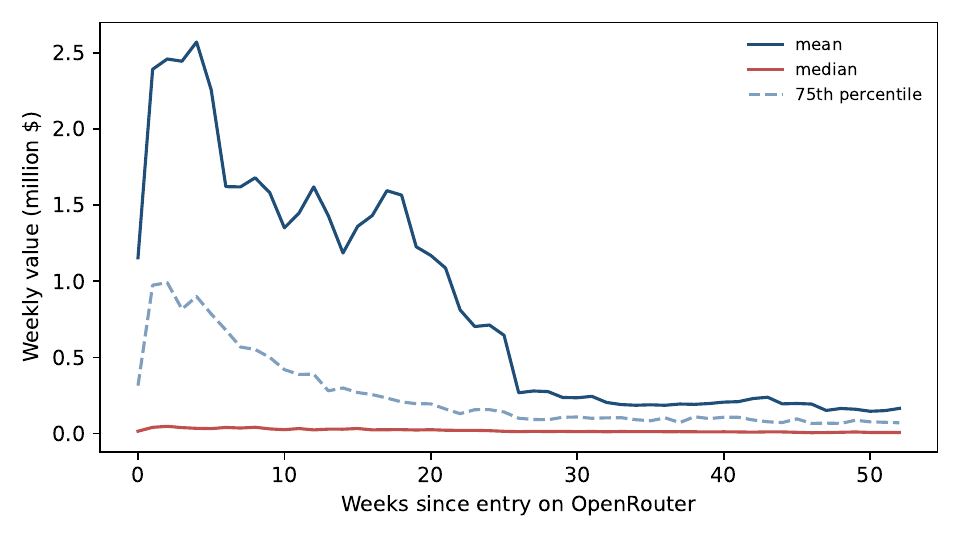}
\caption{The life cycle of a new model's welfare contribution}
\label{fig:lifecycle}
\tabnote{Weekly consumer-surplus contribution of entrants as a function of weeks since entry on OpenRouter: mean, median and 75th percentile across entrants. The half-life reported in the text is estimated from each entrant's share of total weekly contributions.}
\end{figure}}

\newcommand{\FigEventStudy}{\begin{figure}[t]
\centering\includegraphics[width=0.85\textwidth]{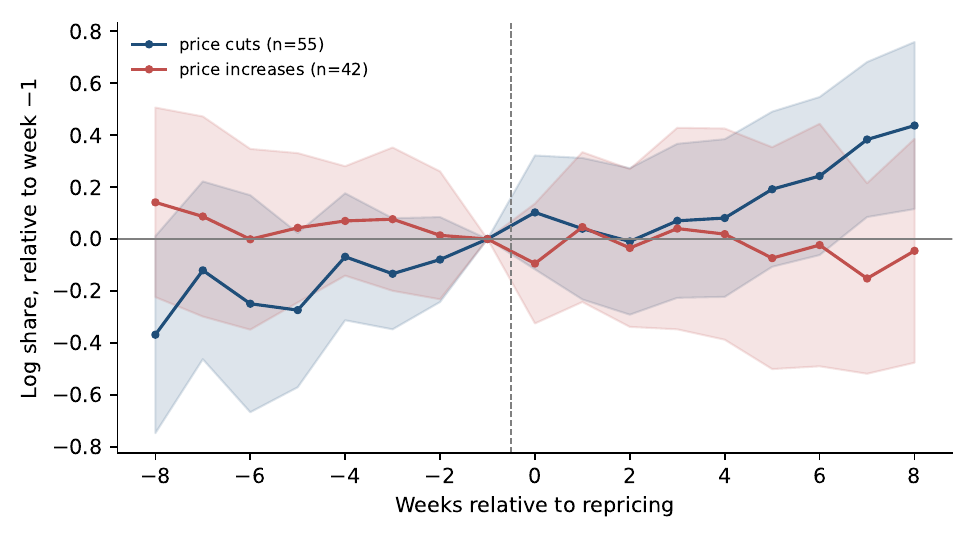}
\caption{Shares around posted-price changes}
\label{fig:event_study}
\tabnote{Log share relative to the outside good, residualized on product and week effects, in the eight weeks before and after a change in a product's posted blended price of more than twenty percent, normalized to the week before the change; means and 95 percent bands across events. One event per product per sixteen-week window.}
\end{figure}}

\newcommand{\FigPretrends}{\begin{figure}[t]
\centering\includegraphics[width=0.8\textwidth]{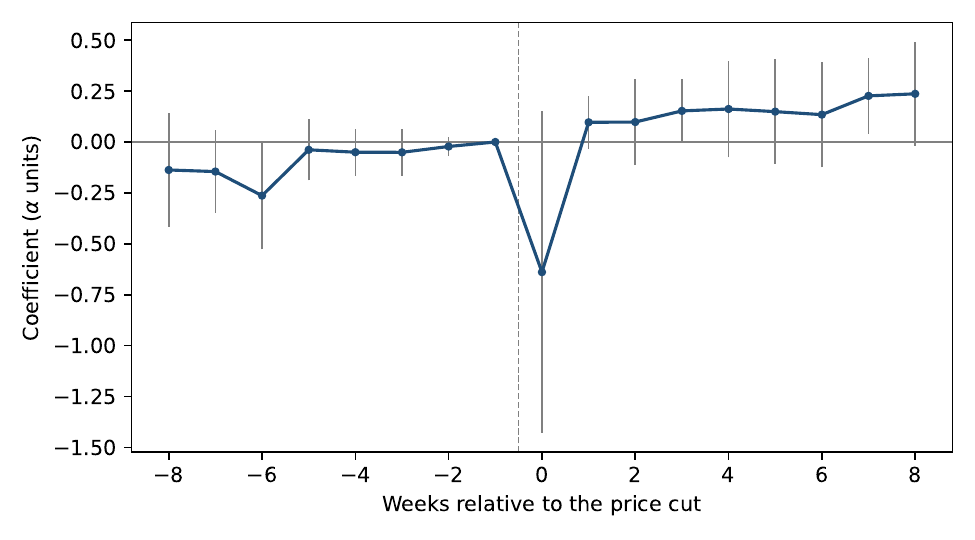}
\caption{Event-time coefficients around proprietary list-price cuts}
\label{fig:pretrends}
\tabnote{Coefficients on treated $\times$ event-week indicators, scaled by the dollar price change so that they are in the units of $\alpha$, reference week $-1$, with 95 percent intervals; stacked across the four re-dated proprietary cuts with event-specific product and week effects. The week containing a cut is dropped where the cut took effect after its Monday.}
\end{figure}}

\newcommand{\FigPlacebo}{\begin{figure}[t]
\centering\includegraphics[width=0.75\textwidth]{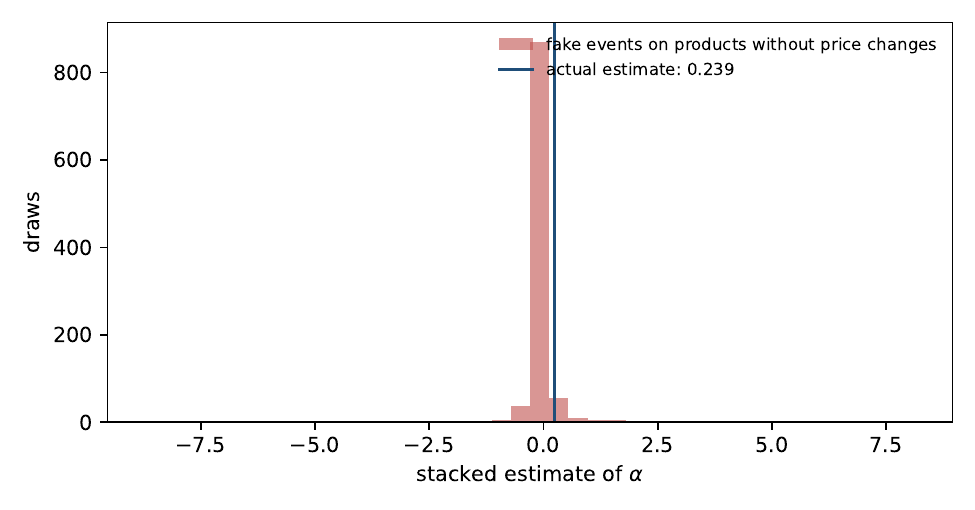}
\caption{Placebo distribution of the stacked estimate}
\label{fig:placebo}
\tabnote{Distribution of the stacked estimate across \DiDPlaceboN{} draws in which the actual price changes are assigned to randomly chosen proprietary products whose posted price never changed, at random dates; the vertical line is the actual estimate.}
\end{figure}}

\newcommand{\FigIdentity}{\begin{figure}[t]
\centering\includegraphics[width=0.85\textwidth]{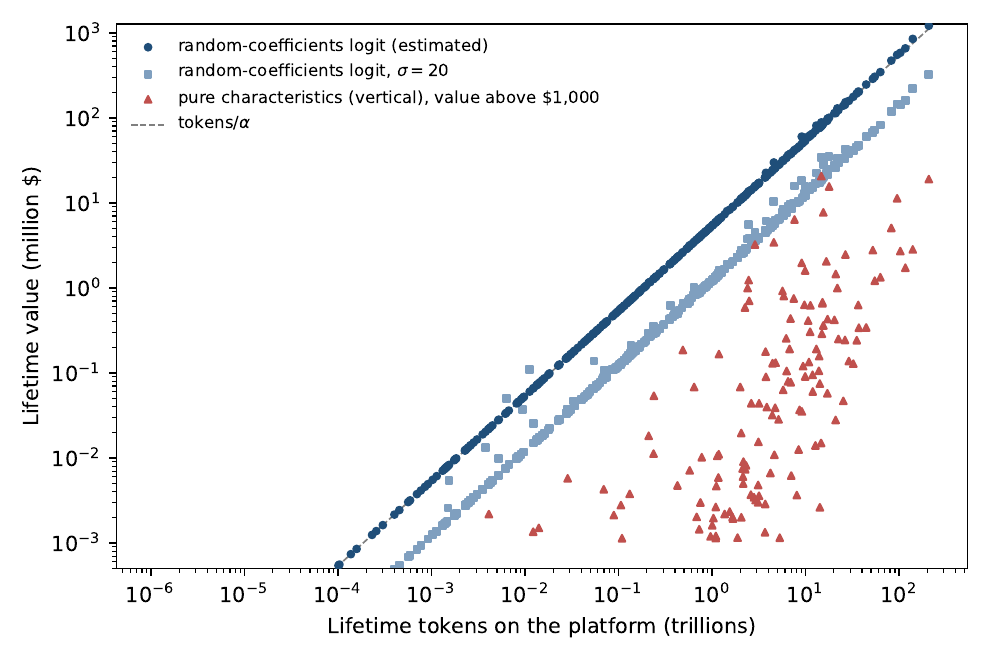}
\caption{Lifetime value and lifetime tokens of the entrants under three demand systems}
\label{fig:identity}
\tabnote{Each point is one of the \NEntrants{} entrants. Lifetime value is the sum over the weeks in which the model is available of the compensating variation of removing it, prices of other products held fixed. Dark circles: random-coefficients logit at the estimated $\sigma$; light squares: random-coefficients logit with $\sigma$ fixed at 20 and the price coefficient re-estimated; triangles: the vertical (pure characteristics) model, entrants valued above \$1,000 (the remaining entrants are worth less). The dashed line is lifetime tokens divided by the main price coefficient. Both axes are logarithmic.}
\end{figure}}

\newcommand{\FigPath}{\begin{figure}[t]
\centering\includegraphics[width=\textwidth]{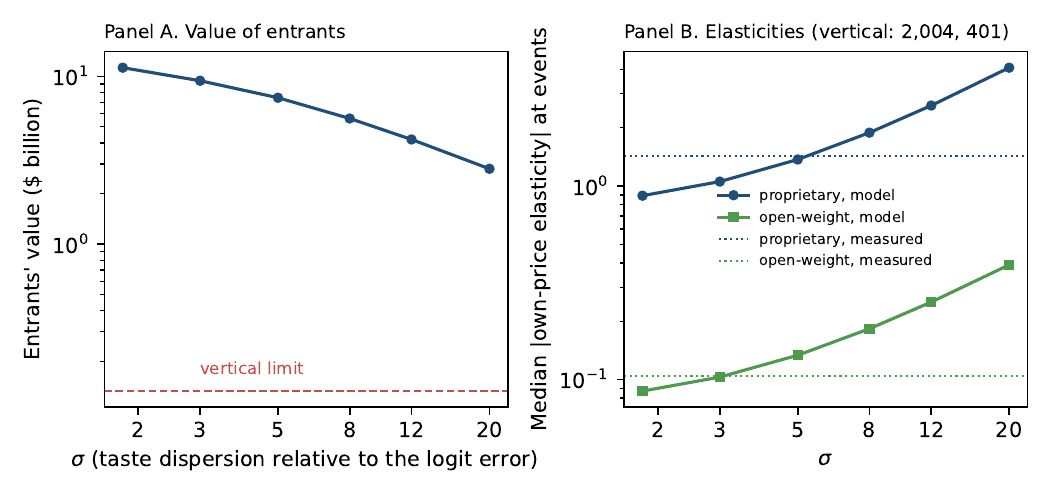}
\caption{From the random-coefficients logit toward pure characteristics}
\label{fig:path}
\tabnote{The horizontal axis is the standard deviation $\sigma$ of the taste for the intelligence index relative to the logit error; the first point is the estimate and the others fix $\sigma$ and re-estimate the price coefficient. Panel A: sum of entrants' lifetime values; the dashed line is the vertical model. Panel B: median absolute own-price elasticity implied for the repriced products in the week before the repricing, proprietary and open-weight separately; dotted lines are the medians measured by difference-in-differences at the same events. The vertical model's medians, given in the panel title, are off the scale.}
\end{figure}}

\begin{document}

\hypersetup{pageanchor=false}
\begin{titlepage}
\begin{center}
\vspace*{0.2cm}
{\LARGE\bfseries What Is a New Model Worth?\\[0.5ex] Testing the Valuation of New Goods in the Market for Language-Model Inference\par}
\vspace{0.8cm}
\hypersetup{pdfauthor={Yukun Zhang, Yifan Xia}, pdftitle={What Is a New Model Worth? Testing the Valuation of New Goods in the Market for Language-Model Inference}}
\begin{tabular}{c@{\hspace{3em}}c}
{\large Yukun Zhang} & {\large Yifan Xia}\\[0.4ex]
The Chinese University of Hong Kong & Imperial College London\\[0.2ex]
\href{mailto:215010026@link.cuhk.edu.cn}{\small\texttt{215010026@link.cuhk.edu.cn}} & \href{mailto:yx4024@ic.ac.uk}{\small\texttt{yx4024@ic.ac.uk}}
\end{tabular}\par
\vspace{0.6cm}
{\large December 2026\par}
\vspace{0.8cm}
\begin{minipage}{0.92\textwidth}
\singlespacing\noindent\textbf{Abstract.} A product's removal value equals its spending divided by its own-price elasticity, times a factor set by the distribution of winning margins. With a common price coefficient and small conditional shares, logit-family values are therefore nearly proportional to quantity, whatever the random coefficients. Extreme-value theory links value per unit and price sensitivity to share through the tail of tastes, and to price through their dollar scale. For \NEntrants{} new language models, own-price responses at listed prices reject constant elasticities and, in most specifications, the logit's common semi-elasticity: the tail is near-exponential, but cheaper products are more price-sensitive per dollar. Valued with the fitted semi-elasticities, which give each product's buyers a common dollar scale, entrants are worth \OrRatio{} of their logit value (bootstrap range \ObRatioLo{}--\ObRatioHi{}). Heterogeneity in price sensitivity among a product's buyers raises this figure, and logit-family fits to the same responses give \RatioAtMatchProp{}--0.88. Rankings by value track rankings by tokens.

\end{minipage}
\vspace{0.6cm}

\begin{minipage}{0.9\textwidth}
\noindent\textbf{JEL codes:} L15, L86, O33, D12, C51, E31.\\
\textbf{Keywords:} new goods, consumer surplus, discrete-choice demand, pure characteristics model, large language models, price indices.
\end{minipage}
\end{center}
\end{titlepage}
\hypersetup{pageanchor=true}

\section{Introduction}\label{sec:intro}

Between February 2024 and October 2026, \NEntrants{} new large language models entered the market for inference, in which a model's output is sold by the token. Most were superseded within months. This paper asks what they were worth to the people who bought them. The answer bears on an older question: how much the standard method of valuing new goods, the compensating variation of a product's removal computed from an estimated discrete-choice demand system \citep{Trajtenberg1989,Hausman1997,Petrin2002}, measures beyond the functional form of demand.

\citet{Bresnahan1997} argued that in logit models the value of a new good comes from the idiosyncratic error rather than from the data, because the error makes every product valuable, however close it is to existing ones. The usual reply was to add random coefficients, so that close products are close substitutes \citep{BLP1995,Petrin2002}. Others removed the idiosyncratic error altogether \citep{BerryPakes2007,AckerbergRysman2005}, and \citet{Song2007} found that doing so cut the estimated gains from new computer processors sharply. The question has remained open because the competing models are rarely estimated on the same data together with the evidence needed to choose between them. The market for language-model inference has that evidence. Several hundred products compete, an independent organization measures the dimension along which they differ most, prices are posted per token and change at discrete dates, and a marketplace records how many tokens went to each model every week.

We build the data from two sources. Artificial Analysis scores every widely available model on a common set of benchmarks and records its posted price and other attributes, and we reconstruct its history from \AASnapshots{} archived captures of its leaderboard. OpenRouter, a marketplace through which developers reach every major model with a single interface, reports the tokens routed to each model. We reconstruct a weekly panel from \ORCaptures{} archived captures of its rankings page, which contain far more data than they display, and extend it with the platform's data interface. The result is a panel of \NObs{} product-weeks on \NModels{} models over \NWeeks{} weeks.

The paper makes three contributions, which correspond to its three main results: a decomposition of product-level consumer surplus, with testable restrictions linking taste distributions to shares and own-price responses; a demonstration of what these imply for standard demand systems estimated on the same data; and tests of the restrictions in a market with rapid product turnover. The first result is a decomposition. The value of a product equals its spending divided by its own-price elasticity, multiplied by a number $\Lambda$ that depends on how much the product's buyers prefer it to their next-best option. $\Lambda$ is one when those margins of preference are exponentially distributed and one-half when demand is linear. In a market with many products, a product with a small share is chosen only when the taste shocks in its favor are large, so $\Lambda$ depends on the tail of the distribution of tastes, summarized by a tail index $\gamma$. The same index governs how a product's value per unit and its semi-elasticity of demand vary with its market share. The logit has $\gamma=0$ and, for small shares, a common semi-elasticity, so a product is worth approximately its quantity divided by the price coefficient. In a one-dimensional vertical model, close quality neighbors instead bound an interior product's winning margin. Constant-elasticity demand corresponds to tastes whose dollar scale rises in proportion to price, and the CES correction for new varieties of \citet{Feenstra1994} is the case $\gamma=1/\eta$, where $\eta$ is the elasticity of substitution.

The second result is that this logit-family property holds in our estimates and that the choice of demand system has large consequences. In the random-coefficients logit, the values of the \NEntrants{} entrants per million tokens lie between \IdRatioPten{} and \IdRatioPninety{} dollars at the 10th and 90th percentiles, against $1/\alpha=\IdInvAlpha{}$, and the rank correlation between entrants' values and their tokens is \IdSpearman{}. A pure characteristics model with one dimension of taste heterogeneity, the vertical model of \citet{Bresnahan1987}, fits the same shares and takes its price coefficient from the same price changes. Summed over entrants, its individual removal values are 1/\VNRatio{} of the logit's, and it ranks Claude Opus 5.5, twenty-eighth under the logit, first. The choice between two standard demand systems thus changes the sum of entrants' removal values by two orders of magnitude and reverses their ranking. The gap is much smaller for the entrants taken together: on a crowded quality ladder a neighbor readily replaces any single entrant, but removing every model less than a year old still costs \VNFlowFiftyTwo{} percent of the menu's value under the vertical model, against \FlowFiftyTwoShare{} percent under the logit. The vertical benchmark, however, implies own-price responses roughly three orders of magnitude larger than those we measure, so the contrast illustrates how much functional form can matter.

The third result is that own-price responses discriminate among some of these restrictions. At the \NEventsEl{} repricings in the sample, difference-in-differences estimates give median elasticities of \ElMeasProp{} for proprietary models and \ElMeasOpen{} for open-weight models, against \ElVertProp{} and \ElVertOpen{} in the vertical model. More generally, the theory implies that the semi-elasticity of demand varies across products as $s_j^{\gamma}p_j^{-\theta}$, where $\theta$ measures how the dollar scale of tastes rises with price, and we estimate both parameters from within-product price responses. For this we use the prices the platform lists, which we reconstruct from \OrCaptures{} archived captures of its model list and which change about twice as often as creators' list prices. The estimates, $\gamma=\OrXi{}$ (\OrXiSE{}) and $\theta=\OrTheta{}$ (\OrThetaSE{}), describe a tail close to exponential in which cheaper products are more price-sensitive per dollar than the logit allows. A wild cluster bootstrap rejects the logit's restriction $\gamma=\theta=0$ ($p\OrWildPLt{}$). The pattern holds among proprietary products alone, so the entry of hosts for open-weight models does not produce it, and it survives converting all token counts to a common basis, although the rejection is lost once each product's effect may shift freely at the dates when the platform changed how it reported tokens. With creators' list prices the estimates have the same signs and the bootstrap rejects at the 10 percent level ($p=\InWildP{}$). Under either price measure the estimates reject constant-elasticity demand and a strongly negative tail index, even though the Artificial Analysis bootstrap includes mildly negative values. Exits add descriptive evidence on substitution, but they would need a common product definition before they could test the vertical benchmark.

Valuing entrants with the fitted semi-elasticities gives \OrRatio{} of their logit value, with a bootstrap range of \ObRatioLo{} to \ObRatioHi{}, and their ranking stays close to the ranking by tokens. Because the tail is close to exponential, the departure comes almost entirely from $\theta$, and it relies on a calibration of $\Lambda$ and on a common dollar scale among each product's buyers. Fits of the random-coefficients path to the elasticities measured at repricings, and a model with a log-normal price coefficient, give between \RatioAtMatchProp{} and 0.88 of the logit value (Table~\ref{tab:synthesis}). Those approaches let price sensitivity vary partly among each product's buyers, which by Theorem~\ref{thm:tail}(iii) raises the margin factor $\Lambda$, whereas the tail-based value places all of it across products. Every approach disciplined by price responses puts entrants below the logit benchmark, and the two ends give a range for how far below.

The price coefficient, which sets the dollar scale of every value, is identified with product fixed effects from \NRepricings{} within-product price changes on \PVProducts{} paid products. \PVPropEvents{} creator list-price changes on \PVPropProducts{} proprietary models account for \PVPropVarShare{} percent of the within-product price variance, so the effective number of independent price shocks is small. The estimate, \Alpha{} (standard error \AlphaSE{}, clustered by product), is unchanged with flexible controls for a product's age (\RCAgebinsAlpha{}), falls to \LcTrends{} with product-specific trends and rises to \LcDropEight{} when each product's first eight weeks are dropped. The announced list-price cuts of proprietary flagships cannot confirm it. Of the six cuts that Artificial Analysis's records suggest, only four can be dated from the creators' announcements and the platform's own listed prices. Dated correctly, they give event-level coefficients that differ far more than sampling error allows, and measured against the week before the cut the average response is \EvPostMinusOne{} (\EvPostMinusOneSE{}). Daily data on the price changes of 2025 do not settle the matter either. The estimate is therefore conditional on the predetermined-price assumption and the included product, week and life-cycle controls.

Several facts hold across the logit-family and slope-based specifications we consider, though not in the vertical benchmark, in which the ten largest entrants hold \VNTopTen{} percent of entrants' value and the half-life is \VNHalfLife{} weeks. Ten of the \NEntrants{} entrants carry \IdTopTenTok{} percent of entrants' tokens and between \BdTypeTopTen{} and \BdLogitTopTen{} percent of their value. An entrant's share of the platform's traffic halves within \DecayHalfLife{} weeks. Incumbents barely change their prices after entry, so the calculation at fixed prices is close to the total gain. The unit in which demand is counted (tokens, tasks or requests) moves the ranking of entrants about as much as the choice of demand system does, because logit-family values are proportional to the quantity in which the model is estimated.

The paper contributes to the literature on the value of new goods and the price indices built on it, to the literature on demand with many products and extreme-value shocks, and to the young literature on the market for AI inference, as Section~\ref{sec:lit} discusses. Section~\ref{sec:data} describes the data and Section~\ref{sec:model} the demand model. Section~\ref{sec:identity} shows what identifies the value of a new good. Section~\ref{sec:results} reports the demand estimates and the evidence on the price coefficient. Section~\ref{sec:valuation} values entrants under alternative demand systems and uses price responses and exits to choose among them. Section~\ref{sec:facts} reports the facts about the market, Section~\ref{sec:measurement} draws implications for measurement, and Section~\ref{sec:conclusion} concludes.

\section{Related Literature}\label{sec:lit}

\textit{The value of new goods.} The modern approach values a new good by the compensating variation of its removal, computed from an estimated demand system. \citet{Trajtenberg1989} applied it to computed tomography scanners with a discrete-choice model, and \citet{Hausman1997} to a new breakfast cereal by estimating the price at which its demand would fall to zero; \citet{Hausman2003} argued that the omission of such gains biases the consumer price index upward, and \citet{HausmanLeonard2002} separated a new brand's effect on rivals' prices from the value of the added variety. \citet{Petrin2002} valued the minivan with a random-coefficients logit disciplined by micro data on who bought which car, and found that the logit without random coefficients gave much larger gains. Later studies applied the same tools to satellite television \citep{GoolsbeePetrin2004}, online newspapers \citep{Gentzkow2007}, personal computers \citep{Greenwood2013}, the variety of products sold online \citep{BrynjolfssonHuSmith2003,Quan2018} and new recorded music \citep{AguiarWaldfogel2018}. \citet{Nevo2003} showed how such estimates enter a price index.

\citet{Bresnahan1997} raised the main objection to this approach. He argued that in logit models the idiosyncratic error, which is independent across products, makes every new product valuable however close it is to existing ones, so that the estimated gain reflects the functional form more than the data. One response adds random coefficients, so that close products are close substitutes \citep{BLP1995,Petrin2002}. Another removes the idiosyncratic error altogether: \citet{BerryPakes2007} developed the pure characteristics model and an algorithm for estimating it, \citet{BajariBenkard2005} estimated demand with a hedonic approach that has no idiosyncratic error, \citet{AckerbergRysman2005} let the variance of the error shrink as products crowd the market, and \citet{Song2007} estimated a pure characteristics model of the market for computer processors and found gains from new processors far below those of the random-coefficients logit. We identify a limitation of the first response: with a common price coefficient and small conditional choice probabilities, a product's removal value is approximately its quantity divided by that coefficient, up to the nested-logit scale factor. We then examine the own-price responses that determine the conversion of quantity into value. Our vertical benchmark is one restricted member of the class of pure characteristics models that \citet{BerryPakes2007} developed.

\textit{Demand estimation.} Our estimates use the methods of \citet{Berry1994}, \citet{BLP1995} and \citet{Nevo2001}, with the implementation of \citet{ConlonGortmaker2020}. The random coefficients are identified by changes in the choice set \citep{BerryHaile2014}, which in this market occur every week. \citet{Grigolon2014} compare the nested and the random-coefficients logit as models of substitution; in our data the two imply the same ranking of new products. Our tests of the demand system rely on within-product price changes rather than on instruments built from rivals' characteristics, whose weakness in this setting we document; \citet{GandhiHoude2019} and \citet{ReynaertVerboven2014} discuss the construction of such instruments.

\textit{Variety, price indices and trade.} A parallel literature values new varieties with constant-elasticity demand. \citet{Feenstra1994} showed that the gain from new varieties can be computed from their expenditure share and one elasticity of substitution, \citet{Broda2006} used the correction to measure the gains from imported varieties, and \citet{Redding2020} extended it to demand with time-varying tastes. \citet{KroftEtAl2019Variety} identify the welfare effect of variety through its causal effect on market demand, using instruments for price and variety. Our object is the removal value of an individual product, decomposed into spending, its own-price elasticity and the distribution of winning margins; we do not claim that sufficient-statistics valuation of variety is new. In international trade, \citet{ArkolakisCostinotRodriguezClare2012} show that in a class of models the gains from trade depend on the trade elasticity and the share of domestic expenditure, with the Pareto tail of firm productivity setting the elasticity, and \citet{MrazovaNeary2017}, \citet{Melitz2018} and \citet{ArkolakisEtAl2019} show how the curvature of demand governs the competitive effects of trade. Subject to a condition on overlapping gains from new products, Corollary~\ref{cor:index} relates the product-level decomposition to the first-order CES correction.

\textit{Extreme values and the shape of demand.} Discrete choice models of product differentiation are developed in \citet{AndersonDePalmaThisse1992}. \citet{PerloffSalop1985} showed that with many firms the equilibrium markup depends on the distribution of consumers' taste shocks, and \citet{Gabaix2016} show that when firms are numerous it depends on the tail of that distribution. \citet{KroftEtAl2022} show that inverse aggregate demand curves in discrete choice models are parallel exactly when the shocks are Gumbel and approximately when they are in the Gumbel domain of attraction and products are many. The markup papers study equilibrium prices; \citet{KroftEtAl2022} study shifts in inverse aggregate demand as variety changes. \citet{Gabaix2016} and \citet{KroftEtAl2022} use the theory of extremes \citep{BalkemaDeHaan1974,Pickands1975}, which we use for individual removal values and cross-product differences in own-price responses. \citet{AndersonRenault2003} bound consumer surplus, and \citet{WeylFabinger2013} pass-through, by the curvature of demand. We apply the same theory to the value of an individual product, show that the tail index and the dollar scale of tastes determine how value per unit and price sensitivity vary across products, and estimate both from a product's own price responses.

\textit{The market for AI inference.} A small literature studies the market in which language models are sold. \citet{Demirer2025Market,Demirer2026JEP} document the pricing, supply and demand of models sold through application programming interfaces, including on OpenRouter, and estimate short-run demand elasticities. \citet{Fradkin2025} describes substitution, market expansion and multihoming on the same platform, and \citet{Lisk2026} estimates substitution between its products. \citet{Wang2026Deflation} estimates a structural demand system on the platform to ask who captures the fall in quality-adjusted prices, and finds that most of the growth in consumer surplus comes from the entry of more capable models. Quality-adjusted price indices for inference \citep{Zhu2026PriceIndex,Gundlach2025PriceProgress,Epoch2025Prices} and measures of the output of the AI sector \citep{KorinekMcKelvey2026} add to earlier work on the prices of computing and cloud services \citep{Pakes2003,Byrne2018}. \citet{Nguyen2026GenAIWorth} ask what generative AI is worth to the people who use it, in the tradition of \citet{BrynjolfssonCollisEggers2019}. A separate literature studies the effects of generative AI on work, productivity and growth \citep{NoyZhang2023,BrynjolfssonLiRaymond2025,HumlumVestergaard2025,Eloundou2024,Acemoglu2025}. Our contribution to this literature is a revealed-preference valuation of individual models together with tests of the assumptions that drive it. Where a logit-family specification has a common price coefficient and small conditional shares, our result implies that individual removal values are approximately proportional to traffic. This differs from Wang's question about the incidence of quality-adjusted price declines and does not equate every decomposition of aggregate surplus growth with a sum of individual removal values.

\section{Data}\label{sec:data}

The analysis combines product characteristics from Artificial Analysis with quantities from OpenRouter. We link their historical records at the model-week level. This section describes each, the construction of the weekly panel, and the matching between them. Appendix~\ref{app:data} gives further detail, and Appendix~\ref{app:availability} describes data sources, licensing and replication materials.

\subsection{Quantities: OpenRouter}

OpenRouter is an aggregator that resells API access to language models from every major creator through a single endpoint. Developers pay OpenRouter the creator's posted price plus a small platform fee, and OpenRouter routes the request to the creator or to a third-party inference host. Its public rankings page reports, for every model, the number of prompt and completion tokens processed in the trailing day, week and month. The page is the basis of the descriptive studies in \citet{Fradkin2025}, \citet{Demirer2026JEP} and \citet{Lisk2026}, and OpenRouter publishes its rankings and Data API datasets under a CC~BY~4.0 license (Appendix~\ref{app:availability}).

Because the page shows only a snapshot, we build the panel from the Internet Archive's captures of it, of which there are \ORCaptures{} between November 2023 and October 2026. Each capture embeds, in the data payload that renders the page, considerably more than the page displays. Captures from February 2024 to January 2025 embed a complete weekly series of tokens and requests for every model for the preceding 45 to 88 weeks, which gives a weekly panel reaching back to May 2023. Captures from May 2025 onward embed the trailing-seven-day totals for every model variant on the platform. We classify the window of each capture as daily, weekly or monthly by comparing its totals with the 52-week chart series that the same page embeds for the ten largest models, and we keep one capture per calendar week, preferring captures that report a full week.\footnote{For the weeks between February and mid-May 2025 only daily tables are archived. We flag these weeks and show in Appendix~\ref{sec:robust} that dropping them does not change the results.} From mid-May 2026 the page no longer embeds its data. For the \NApiWeeks{} weeks from then to \LastWeek{} we use OpenRouter's official Data API, which reports daily tokens for the fifty largest model variants and a single ``other'' row for the rest. In the \ApiWeeksOverlap{} weeks in which the archive and the API overlap, weekly platform totals agree (median ratio \ApiTotalRatio{}) and model-level log shares have a correlation of \ApiShareCorr{} (Appendix~\ref{app:data}). \FigVolume

The panel runs from \FirstWeek{} to \LastWeek{}, with \NWeeks{} weeks of data. Figure~\ref{fig:volume} plots total weekly volume, which grows from about \ORVolumeFirstB{} billion tokens a week in February 2024 to \ORVolumeMidTwentyFiveT{} trillion in mid-2025 and \ORVolumeOctT{} trillion by October 2026, and the number of models with traffic, which grows from under a hundred to more than four hundred.

Two features of the measurement matter for what follows. The platform bills tokens as the serving provider's tokenizer counts them, so tokens of different models are not identical units of output. For most of the sample, moreover, its rankings reported token counts normalized to a common tokenizer instead. The dollar volumes it reports date its switch to native counts to mid-July 2025, inside a single source of the data (Appendix~\ref{app:data}). Because tokenizers differ across models, the switch shifts measured shares product by product, a shift that product fixed effects do not absorb. We measure each product's conversion factor from the change in its spending per listed-price token at the switch. Our estimates use the reported counts; putting every week on native counts leaves the price coefficient of the mean-utility regression at \TokAlphaC{} (\TokAlphaCSE{}), against \TokAlphaB{} with the reported counts, and leaves the tail estimates of Section~\ref{sec:valuation} unchanged. Letting each product's effect differ before and after the switch gives \TokAlphaSw{} (\TokAlphaSwSE{}), and letting it differ across the four sources of the token data gives \AlphaProdRegime{} (\AlphaProdRegimeSE{}). And OpenRouter's traffic is a particular slice of the inference market. Table~\ref{tab:composition} in the appendix documents it from the platform's classification of prompts and from the twenty largest applications: programming grows from 31 percent of classified tokens in mid-2025 to 62 percent in late 2026, role-play falls from 23 to 6 percent, and coding agents and agent frameworks carry roughly nine-tenths of tokens by 2026. The platform's users are developers and the agents they build. The elasticities and welfare levels we estimate are for this population, and the differences across use cases within it (Section~\ref{sec:facts}) indicate how an extrapolation to other populations would move.

\subsection{Characteristics and prices: Artificial Analysis}

Artificial Analysis (AA) is an independent benchmarking organization that evaluates every widely available language model on a common battery of tests. For each model it publishes an aggregate intelligence index, the posted input and output prices, measured output speed in tokens per second, time to first token, the context window, and whether the weights are open. Its leaderboard is the reference that developers, and OpenRouter's own benchmark page, use to compare models. As with OpenRouter, the site shows only the present. We assembled a history of \AASnapshots{} captures of the leaderboard between January 2024 and October 2026 from the Internet Archive and from AA's API, covering \AAModels{} models.

The intelligence index is a composite of accuracy on reasoning, knowledge, mathematics, coding and agentic benchmarks. AA has revised the composition of the index several times as benchmarks saturate, and each revision rescales the scores of all models. We chain-link the index across revisions by regressing the log index on model and capture fixed effects. The capture effects absorb every rescaling, and the model effects give each model's quality on a common scale, which we normalize to the October 2026 version of the index. \FigQuality

Figure~\ref{fig:quality} shows the frontier, the 90th percentile and the median of the chained index over time. The frontier rises by a factor of about \FrontierRatio{} over the sample, from \FrontierFirst{} to \FrontierLast{} on the October 2026 scale, and the median model available in late 2026 is more capable than the best model available in early 2024. We use a model's time-averaged chained index as its quality characteristic. Measured quality is a property of the model and does not change after release, so within-model variation in the chained index reflects benchmark revisions rather than the model. Two revisions, in July 2024 and February 2025, reordered models as well as rescaling them (Appendix~\ref{app:data}); Appendix~\ref{sec:robust} shows that taking each model's index from the last regime in which it was scored does not change the results.

For proprietary models, prices are the creators' posted list prices for the primary API; for open-weight models, which several hosts serve, the Artificial Analysis price is the median across the hosts serving the model. Both are in dollars per million tokens, blended at three input tokens per output token. OpenRouter lists its own price for every model variant. For proprietary models it is the creator's posted price, occasionally with a temporary launch discount; for open-weight models it is the price of the cheapest host, to which the platform routes by default. We reconstruct these listed prices from \OrCaptures{} archived captures of the platform's model list between \OrFirstCapture{} and \OrLastCapture{} and use them as a second price measure in Section~\ref{sec:valuation} (Appendix~\ref{app:orprices}). All of these are standardized posted prices, which can differ from what users pay on average. The platform's traffic averages \IORatioAll{} input tokens per output token; using a fixed \BlendRatio{}:1 blend lowers the estimated dollar welfare levels by \BlendScalePct{} percent and leaves entrant rankings essentially unchanged (Appendix~\ref{sec:robust}). Prompt caching and traffic-specific discounts can further separate posted prices from effective marginal payments. The median paid product has one price over its life in our data, and \NRepricings{} repricing events account for all of the within-product variation.

\subsection{Matching and the estimation sample}

Linking the two sources requires a crosswalk between OpenRouter's model identifiers and AA's. We match on creator and on the tokens of the model name, verify every match among the three hundred largest models by hand, and resolve the remaining cases with a curated override file. A later audit of every Artificial Analysis entry to which more than one OpenRouter identifier maps re-pointed \CwRemap{} and removed \CwDrop{} identifiers that are distinct products, such as vision-language, image and ``pro'' versions and older generations, carrying \CwShare{} percent of matched tokens (Appendix~\ref{app:orprices}); all estimates use the corrected crosswalk. Of the \ORModelsTotal{} models that ever appear on OpenRouter, \MatchedModels{} are matched to an AA entry, and they account for \MatchedTokenShare{} percent of all tokens. The unmatched remainder consists of community fine-tunes for role-play, embedding and reranking models, and small models that AA never benchmarked; it is part of the outside option. Pre-release models that OpenRouter listed free of charge under its own name, and whose identity was later made public, are treated as the free tier of the model they previewed. Where OpenRouter lists a ``thinking'' variant of a model separately, we add its tokens to the model's; such variants carry 0.1 percent of the platform's tokens. Model names in the tables are Artificial Analysis's labels for the evaluated configuration, and the terms in parentheses, such as Max or Xhigh, record the reasoning-effort setting at which the model was evaluated.

\begin{table}[t]
\centering\caption{Summary statistics of the estimation sample}\label{tab:summary}\small
\resizebox{\textwidth}{!}{\begin{tabular}{lrrrrrr}
\toprule
Variable & Mean & SD & P10 & Median & P90 & N \\
\midrule
Tokens per product-week (billions) & 130 & 884 & 0.032 & 1.38 & 154 & 15390 \\
Share of market (percent) & 0.389 & 1.33 & 0.001 & 0.025 & 0.860 & 15390 \\
Price, \$ per M tokens (paid products) & 4.07 & 16.61 & 0.131 & 0.800 & 6.00 & 12883 \\
Intelligence index (chained) & 9.90 & 8.18 & 3.14 & 7.34 & 19.12 & 15390 \\
Output speed (tokens/s) & 98.39 & 79.49 & 25.50 & 78.34 & 195 & 12732 \\
Time to first token (s) & 6.22 & 26.47 & 0.266 & 0.641 & 7.64 & 12732 \\
Context window (thousand tokens) & 342 & 838 & 32.00 & 128 & 1,000 & 15377 \\
Open weights (0/1) & 0.612 & 0.487 & 0.000 & 1.00 & 1.00 & 15390 \\
Reasoning model (0/1) & 0.175 & 0.380 & 0.000 & 0.000 & 1.00 & 15390 \\
Free tier (0/1) & 0.163 & 0.369 & 0.000 & 0.000 & 1.00 & 15390 \\
Weeks since entry & 29.01 & 23.55 & 3.00 & 23.00 & 63.00 & 15390 \\
\bottomrule
\end{tabular}
}
\tabnote{One observation is a product (model, or free tier of a model) in a week. Prices are blended at three input tokens per output token. The intelligence index is chain-linked to the October 2026 scale.}
\end{table}

The estimation sample contains \NObs{} product-week observations on \NProducts{} products (\NModels{} models, counting the free tier of a model as a separate product) over \NWeeks{} weeks. Table~\ref{tab:summary} reports summary statistics, and Table~\ref{tab:coverage} in the appendix reports coverage by half-year. The token-weighted average paid price falls from \PriceFirst{} to \PriceLast{} dollars per million tokens over the sample, while the token-weighted intelligence index rises from \IndexFirst{} to \IndexLast{} (Figure~\ref{fig:quality}B). Users buy far more quality for about two-fifths less money, and the welfare calculation puts a value on the difference. \FigPriceQuality

Figure~\ref{fig:price_quality} shows the cross-section of price and quality in the last week of the sample. At any level of measured intelligence, prices differ by more than an order of magnitude, and the open-weight models (in green) sit well below the proprietary ones.

Coverage of the matched sample changes over time, and one consequence deserves a statement here. The matched models carry \MatchedFirst{} percent of platform tokens in the first week, \MatchedTwentyFour{} percent on average in 2024, \MatchedTwentyFive{} percent in 2025 and \MatchedTwentySix{} percent in 2026 (unweighted averages of weekly shares), and in the \NApiWeeks{} weeks from the Data API the menu has a median of \ProductsApiWeeks{} products against \ProductsTwentyFive{} in 2025. The unmatched traffic is part of the outside option. Under the market-size convention of Section~\ref{sec:model}, the value of the whole menu per choice occasion is $\ln(1/s_{0t})/\alpha$ in the logit, and $s_{0t}$ falls mechanically as coverage rises; in the nested logit the series of surplus per token is exactly proportional to $\ln(1/s_{0t})$, and the rise in coverage from \MatchedFirst{} to \MatchedLast{} percent accounts for all of its growth over the sample. We therefore do not report the growth of surplus per token of the whole menu as a result. Individual removal values do not inherit this mechanical whole-menu trend, but their estimated slopes and dollar levels can still change with product coverage.

The switch to the Data API in May 2026 is also a break in the menu. In the \NApiWeeks{} API weeks only the fifty largest variants are observed, the median menu shrinks from \ProductsTwentyFive{} to \ProductsApiWeeks{} products, and these weeks carry a large share of the platform's volume and of the entrants of 2026. Tables~\ref{tab:robustness} and \ref{tab:tail}, Panel~A, report archived-only estimates using Artificial Analysis prices; Appendix~\ref{app:top50} applies a common top-fifty restriction. Restricted to the archived weeks, the OpenRouter-price tail specification of Panel~B gives $\gamma=\TpArcXi{}$ and $\theta=\TpArcTheta{}$, and the wild cluster bootstrap still rejects the logit's restriction ($p=\TpArcWild{}$). Because current share also identifies the tail interaction, truncation can change the estimated taste distribution as well as welfare levels. We treat the common-menu exercise as a sensitivity check.

\section{Demand for Inference and the Value of a Model}\label{sec:model}

\subsection{Setting}

The product is a unit of inference: a request sent to a language model, measured in tokens. A developer, or an application acting for its end users, chooses which model to route the request to. On the marketplace we observe every model is reachable through the same API with the same request format, the posted per-token price is visible next to every alternative, and switching requires changing a string in the request. Switching is cheaper than in most differentiated-product markets, but it is not free. Applications set default models that govern many requests, the platform falls back to another host or model when a request fails, and shares respond to prices with a lag. Routing shares are therefore a record of revealed preference in which some choices are made in advance, and Section~\ref{sec:valuation} reports how the results change when lagged shares are allowed for.

We treat each calendar week $t$ as a market and each model $j$ available in that week as a product. Products are differentiated vertically, in that some models answer harder questions correctly, and horizontally, in that some are faster, some have open weights that can be audited or self-hosted, and some reason step by step before answering. Prices are posted per million tokens. A free tier of a model is a different product from its paid tier: it is rate-limited, has no uptime guarantee, and its traffic may be used for training. We therefore treat the free tier as a separate product with a price of zero and its own characteristic.

\subsection{Preferences}

Choice occasion $i$ in week $t$, weighted by its token volume, chooses among the $J_t$ products in the choice set and an outside option. The indirect utility from product $j$ is
\begin{equation}
u_{ijt} \;=\; x_{jt}\beta_i \;-\; \alpha p_{jt} \;+\; \xi_{jt} \;+\; \varepsilon_{ijt}, \qquad u_{i0t} = \varepsilon_{i0t},
\label{eq:utility}
\end{equation}
where $p_{jt}$ is the blended price in dollars per million tokens, at three input tokens per output token, the convention used by Artificial Analysis. The vector $x_{jt}$ contains the observed characteristics: the chained intelligence index, log output speed, log time to first token, log context window, indicators for open weights, reasoning models and the free tier, and log weeks since entry. The term $\xi_{jt}$ captures everything about the product that users value and we do not measure, such as tone, instruction following, tool-use reliability, documentation and brand. The idiosyncratic term $\varepsilon_{ijt}$ is i.i.d.\ type-I extreme value. The price coefficient is common across choice occasions, as is the marginal utility of money in the welfare decomposition; random-price-coefficient estimates are reported in Section~\ref{sec:results} and Appendix~\ref{sec:robust}.

The taste coefficients are $\beta_i = \beta + \Sigma \nu_i$ with $\nu_i$ standard normal, so that users differ in how much they care about the measured quality of a model. We write $\delta_{jt} = x_{jt}\beta - \alpha p_{jt} + \xi_{jt}$ for mean utility and $\mu_{ijt} = x_{jt}\Sigma\nu_i$ for the individual deviation, so that $u_{ijt} = \delta_{jt} + \mu_{ijt} + \varepsilon_{ijt}$. The market share of product $j$ is
\begin{equation}
s_{jt}(\delta_t,\Sigma) \;=\; \int \frac{\exp(\delta_{jt}+\mu_{ijt})}{1+\sum_{k\in J_t}\exp(\delta_{kt}+\mu_{ikt})}\, dF(\nu),
\label{eq:share}
\end{equation}
and the model is estimated by matching \eqref{eq:share} to observed token shares \citep{BLP1995,Nevo2001}.

Three features of the setting deserve comment. First, the baseline measures token-weighted welfare. A request contributes to a product's share in proportion to its token length, so the estimated taste distribution weights use cases by token consumption. It is not a distribution over individual users or equally weighted requests. Request-weighted demand counts each request once; task-weighted demand adjusts for the tokens needed to perform a task. These define different welfare objects when request length, reasoning intensity or token efficiency differs across models. The baseline holds the observed token weights fixed in the removal counterfactual. It does not model how the length of a request would change if routed to another model. Tokens are also not independent decisions: an application's default model governs many requests. We use the product-week as the observation for inference, clustering by product and, as a check, by week.

Second, the outside option is unobserved. A request not routed through OpenRouter may go directly to a provider's API, to a self-hosted open model, or nowhere. Following \citet{Lisk2026}, we set the potential market to a multiple of observed weekly volume.
\begin{assumption}[Market size]\label{ass:kappa}
The mass of token-weighted choice occasions in week $t$ is $M_t = \kappa Q_t$, where $Q_t$ is the platform's observed volume in millions of tokens and $\kappa>1$ is constant over time; $\kappa=2$ in the main specification. Product quantities $q_{jt}$ and $M_t$ use this same unit, matching prices in dollars per million tokens.
\end{assumption}
Appendix~\ref{app:kappa} discusses the choice of $\kappa$. Because the potential market moves with observed volume, the observed inside share of the platform cannot trend, and the week effects adjust so that the model reproduces it. The value of individual entrants is insensitive to $\kappa$ over a wide range, because it depends on the price coefficient and on relative shares. The level and the time path of the value of the whole menu are not, which is one reason, with the coverage changes of Section~\ref{sec:data}, that we do not build on them.

Third, the extreme-value error gives every product a positive choice probability for every consumer. Section~\ref{sec:identity} shows what this implies for the value of a product, and Section~\ref{sec:valuation} estimates demand systems in which it does not hold.

\subsection{Identification}

The price coefficient converts utility into dollars and enters every welfare number in the paper. Two sources of variation identify it. Across models, prices range over three orders of magnitude at similar measured quality; open-weight models are typically an order of magnitude cheaper than proprietary models with the same intelligence index \citep{Demirer2026JEP}. Within models, prices change at discrete dates: cuts on OpenAI's and Google's flagships, the repricing of reasoning models, and changes in the median price across the hosts that serve an open-weight model. Because unobserved appeal $\xi_{jt}$ is large and comoves with price across models, the main specification absorbs it with product fixed effects and identifies $\alpha$ from the \NRepricings{} within-product price changes. A free tier is a separate product whose price is always zero, so it contributes nothing to this variation. Week fixed effects absorb everything common to a week, including the market-size assumption and platform-wide demand shocks. The tastes for time-invariant characteristics are recovered in a second stage that regresses the product effects on characteristics and creator effects. The random-coefficient variances are identified by the way substitution patterns change as the choice set changes, which in these data happens every week, with a median of \MedianEntries{} entries and \MedianExits{} exit \citep{BerryHaile2014}.

Within a product, the posted price could still respond to transitory demand shocks on the platform, and the main specification rules this out by assumption.
\begin{assumption}[Predetermined posted prices]\label{ass:price}
Write $\xi_{jt} = \xi_j + \xi_t + \Delta\xi_{jt}$. Then $\E[\Delta\xi_{jt} \mid p_{jt}, x_{jt}, j, t] = 0$: conditional on product and week effects, the posted price is uncorrelated with the transitory component of a product's unobserved appeal on the platform.
\end{assumption}
The ground for the assumption is institutional. List prices are set by creators for a global customer base, of which the platform is a small part, and are changed at a few discrete dates for reasons the creators announce. Under Assumption~\ref{ass:price} the price coefficient is identified by the covariance between within-product price changes and within-product share changes; Appendix~\ref{app:pricevar} documents where that variation comes from. The threat the data reveal is the life cycle: creators cut prices while a model's share is still rising, a few months after launch. Section~\ref{sec:results} controls for the life cycle flexibly, with age effects and product-specific trends, and examines the announced list-price cuts of proprietary flagships.

\subsection{From Demand Estimates to the Value of a New Model}\label{sec:welfare_method}

The compensating variation of a change in the choice set follows \citet{SmallRosen1981} and \citet{McFadden1981}. For choice occasion $i$ in week $t$, the expected maximum utility from choice set $J$ at prices $p$ is $\E\max_j u_{ijt} = \ln\big(1+\sum_{k\in J}\exp(\delta_{kt}+\mu_{ikt})\big)$ up to a constant, and the dollar value of moving from choice set $J\setminus\{j\}$ to $J$ is
\begin{equation}
\CV_{ijt} \;=\; \frac{1}{\alpha}\left[\ln\Big(1+\sum_{k\in J_t}e^{\delta_{kt}+\mu_{ikt}}\Big) - \ln\Big(1+\sum_{k\in J_t\setminus\{j\}}e^{\delta_{kt}+\mu_{ikt}}\Big)\right].
\label{eq:cv}
\end{equation}
Integrating over the token-weighted taste distribution and multiplying by $M_t$ gives weekly dollar surplus attributable to product $j$:
\begin{equation}
\Delta \CS_{jt} \;=\; M_t \int \CV_{ijt}\, dF(\nu).
\label{eq:dcs}
\end{equation}
This is the object that \citet{Petrin2002} computes for the minivan and \citet{Hausman1997} for Apple-Cinnamon Cheerios: the amount consumers would have to be paid to be indifferent to the product's disappearance, holding the prices of all other products fixed. We call its sum over the weeks the model is available the model's \emph{lifetime} contribution within the sample, and its sum over the first thirteen weeks the \emph{entry-quarter} contribution. Because entrants in this market are rapidly superseded, the lifetime number depends on when the sample ends; the entry-quarter number is comparable across models.

Equation \eqref{eq:cv} holds rival prices fixed. Entry of a cheap model may push incumbents to cut prices, a channel that \citet{Petrin2002} finds to be a large part of the minivan's value. We do not compute this channel, because the natural pricing model, in which creators set per-token prices for their portfolios in Bertrand--Nash equilibrium, is rejected by the data: with a single marginal utility of money it implies a markup of at least $1/\alpha$ per million tokens for every product, which exceeds the posted price of most open-weight models, which competing hosts serve near compute cost (Appendix~\ref{app:supply}). Our estimates are of the demand-side value of availability. They are a lower bound on the total gain when entry also lowers rivals' prices. Appendix~\ref{app:inc} finds that observed incumbent price changes are small relative to entrants' removal values; it does not identify the full equilibrium price response.

\section{What Identifies the Value of a New Good}\label{sec:identity}

The compensating variation in equation \eqref{eq:cv} is specific to the logit. A general statement shows what it measures. Let the utility of a choice occasion $i$ from product $j$ be $u_{ij} = \delta_j + e_{ij}$, with $u_{i0}=e_{i0}$ for the outside option, where the vector $e_i$ has any distribution that does not depend on $\delta$. The random-coefficients logit is the case $e_{ij}=\mu_{ij}+\varepsilon_{ij}$; the nested logit and the pure characteristics model, in which $e_{ij}=\nu_i x_j$ and there is no idiosyncratic error, are others. With a common price coefficient $\alpha$, surplus per choice occasion is $\alpha^{-1}\E\max_j u_{ij}$, and its derivative with respect to $\delta_j$ is $s_j(\delta)/\alpha$ \citep{McFadden1981}.

\begin{proposition}[The value of a product]\label{prop:area}
Holding the mean utilities of all other products fixed, the compensating variation of removing product $j$ is
\begin{equation}
\Delta\CS_j \;=\; \frac{M}{\alpha}\int_{-\infty}^{\delta_j} s_j(t,\delta_{-j})\,dt \;=\; M\int_{p_j}^{\bar p_j} s_j(p)\,dp,
\label{eq:area}
\end{equation}
where $s_j(t,\delta_{-j})$ is the product's share when its mean utility is $t$ and $\bar p_j\le\infty$ is the price at which its share reaches zero.
\end{proposition}

Removing a product is the limit of lowering its mean utility without bound, and the expression integrates the derivative of surplus along that path; the second form changes the variable from mean utility to the product's own price. The value of a product is the area under its own demand curve between its price and its choke price, which is the virtual-price calculation of \citet{Hausman1997}. The data identify the height of the curve at the observed point, the product's quantity, and, where the price has changed, something about its slope, leaving the rest of the area to the demand system.

The logit family sets it in a particular way.

\begin{proposition}[Logit-family values]\label{prop:logit}
(a) In the logit, $\Delta\CS_j = -(M/\alpha)\ln(1-s_j) = (q_j/\alpha)\,(1+s_j/2+\dots)$, where $q_j=Ms_j$ is the product's quantity. (b) In the random-coefficients logit, $\Delta\CS_j = -(M/\alpha)\int\ln(1-s_{ij})\,dF = (q_j/\alpha)\,(1+O(\max_i s_{ij}))$. (c) In the nested logit with nesting parameter $\rho$, $\Delta\CS_j = -(M/\alpha)\ln\big(1-s_g[1-(1-s_{j|g})^{1-\rho}]\big) = (1-\rho)(q_j/\alpha)\,(1+O(s_{j|g}))$, where $s_g$ is the share of $j$'s nest and $s_{j|g}$ its share within the nest. (d) A linear demand curve through the observed point with the product's own slope gives $q_j^2/(2|\partial q_j/\partial p_j|) = p_jq_j/(2|\epsilon_{jj}|)$, which in the logit equals $q_j/(2\alpha(1-s_j))$.
\end{proposition}

In the logit the share of a product falls exponentially as its mean utility falls and never reaches zero, so the area in \eqref{eq:area} is $-\ln(1-s_j)$, which is the product's share to first order. Random coefficients change the share of each type but not this property, unless some types route most of their requests to the product. The consequence is approximate proportionality to quantity when the relevant choice probabilities are small: aggregate shares in the logit, conditional shares in the random-coefficients logit, and within-nest shares in the nested logit. A small aggregate share alone does not ensure small conditional shares. Under these conditions, the leading term determines the dollar scale and gives the ranking by quantity; finite-share corrections can change that ranking. Part (d) says where the small-share logit approximation comes from: roughly half its area lies within a linear extrapolation of demand and half beyond. The property is implicit in textbook treatments of logit surplus \citep{Train2009}; its consequence for the ranking of new goods is the formal content of the objection of \citet{Bresnahan1997}, and it is not answered by random coefficients. Quantities that the model fits by any combination of characteristics, unobserved quality and taste heterogeneity are converted into values at a constant rate.

In the one-dimensional vertical model, an interior product is chosen over a bounded interval of the common quality coefficient $\nu$. Its quality neighbors therefore bound its winning margin and give it a finite choke price. The normal distribution of $\nu$ used below is itself unbounded, and a quality-frontier product can have an unbounded choice region and winning margin. More general pure characteristics models need not share the interior-product geometry. Where demand falls linearly to zero, the area in \eqref{eq:area} is $s_j^2/(2\,\partial s_j/\partial\delta_j)$ times $M/\alpha$. Its order in the share depends on the slope as well as the share.

The two cases differ in their own-price slopes and in the curvature of demand beyond the observed point. Price variation can inform the slope locally. Curvature restrictions can then bound the remaining area.

\begin{proposition}[Slope bounds]\label{prop:bounds}
Let $q$ and $b=-\partial q_j/\partial p_j>0$ be the product's quantity and own-price slope at its observed price. If its demand is convex in its own price beyond the observed price, then $\Delta\CS_j\ge q^2/(2b)$. If its demand is log-concave in its own price, then $\Delta\CS_j\le q^2/b$. If both conditions hold throughout the relevant price range, then, for $p_j>0$, the own-price elasticity $\epsilon_{jj}$ gives
\begin{equation}
\frac{p_jq_j}{2|\epsilon_{jj}|}\;\le\;\Delta\CS_j\;\le\;\frac{p_jq_j}{|\epsilon_{jj}|}.
\label{eq:bounds}
\end{equation}
\end{proposition}

A convex demand curve lies above its tangent, so the area under it exceeds the triangle under the tangent; a log-concave demand curve lies below the exponential curve with the same slope, so the area under that curve is an upper bound. Both properties are statements about the curvature of demand of the kind used to bound surplus by \citet{AndersonRenault2003} and pass-through by \citet{WeylFabinger2013}. The logit's own-price demand $s_j(p_j)$ is log-concave everywhere and convex where $s_j<1/2$; its value approaches the upper bound as its share tends to zero. Linear demand attains the lower bound. The bounds do not apply to demand shapes that fail the respective curvature conditions, and pure characteristics specifications need not satisfy them. Within this class, then, the value of a product is determined by its own-price slope up to a factor of two. The logit makes value proportional to quantity because its slope is $b=\alpha q_j(1-s_j)$, so that $q^2/b = q_j/(\alpha(1-s_j))$: every product's elasticity is proportional to its price, $|\epsilon_{jj}|=\alpha p_j(1-s_j)$. In the estimated vertical specification, most products have low values because their implied slopes are steep. What a new good is worth therefore depends on its own-price slope, and so on how elasticities vary across products.

\subsection{The tail of tastes}\label{sec:tailtheory}

Proposition~\ref{prop:bounds} restricts the curvature of demand by assumption. An exact decomposition shows what the curvature is and what determines it. Measure utility in dollars, so that $w_{ij}=u_{ij}/\alpha$, and define product $j$'s \emph{winning margin} for choice occasion $i$ as $D_{ij}=w_{ij}-\max_{k\ne j}w_{ik}$, the amount by which $j$ beats the best alternative, including the outside option.

\begin{theorem}[Value, spending and elasticity]\label{thm:decomp}
Suppose $D_j$ has a density continuous at zero, with $0<f_j(0)<\infty$, $s_j=\Pr(D_j>0)>0$, and $\E[D_j^+]<\infty$. The price enters dollar utility additively with coefficient $-1$, holding the joint taste distribution fixed. Then $s_j=\Pr(D_j>0)$, $-\partial s_j/\partial p_j=f_j(0)$, $\Delta\CS_j=M\,\E[D_j^+]$, and, for $p_j>0$,
\begin{equation}
\Delta\CS_j \;=\; \Lambda_j\,\frac{p_jq_j}{|\epsilon_{jj}|},\qquad \Lambda_j \;=\; \E[D_j\mid D_j>0]\cdot\frac{f_j(0)}{\Pr(D_j>0)}.
\label{eq:decomp}
\end{equation}
\end{theorem}

For $p_j>0$, the value of a product is spending divided by the magnitude of its own-price elasticity, multiplied by a pure number $\Lambda_j$: the mean margin of the occasions that choose the product, measured in units of the margin at which it loses them. $\Lambda_j$ describes the shape of the distribution of winning margins among the product's buyers. It is one for an exponential conditional winning margin and one-half for a uniform margin on its positive support, corresponding to linear demand up to the choke price. In a finite-share logit, $\Lambda_j=-(1-s_j)\ln(1-s_j)/s_j$, which tends to one as $s_j\to0$. Convexity and log-concavity together imply $\Lambda_j\in[1/2,1]$; this is not a universal bound. At a zero price the spending--elasticity ratio is undefined, but the equivalent expression $\Delta\CS_j=\Lambda_j q_j/h_j$, with $h_j=-\partial\ln s_j/\partial p_j$, remains valid. Subject to its regularity conditions, Theorem~\ref{thm:decomp} allows any joint distribution of tastes. In a market with many products it can be sharpened, because a product with a small share is chosen only when the shocks that favor it are extreme, and the distribution of extreme excesses has a universal form \citep{BalkemaDeHaan1974,Pickands1975}.

\begin{theorem}[Fringe products and crowded markets]\label{thm:tail}
Let dollar utility be $m_j+\tau_j\zeta_{ij}$, with $\zeta_{ij}$ independent across products and distributed as $F$, and $\tau_j>0$ fixed during an own-price perturbation. Suppose $F$ is in the domain of attraction of an extreme-value law with index $\gamma<1$. As the relevant thresholds approach the upper endpoint, assume the conditional excess means and densities at zero converge to their generalized Pareto limits and that these approximations remain valid after averaging over the rival threshold. The precise weighted convergence conditions are given in Appendix~\ref{app:proofs}.

(i) If the competitive threshold concentrates relative to the excess scale, as for a fringe product, $\Lambda_j\to1/(1-\gamma)$. In the symmetric crowded-market benchmark, where the product and its $n$ rivals have the same mean and scale and i.i.d.\ shocks, suppose additionally that $-2<\gamma<1$ and the normalized moments used in the proof converge. Then, as $n\to\infty$,
\[
\Lambda_j\longrightarrow\Gamma(2+\gamma)\Gamma(1-\gamma)
=\frac{(1+\gamma)\pi\gamma}{\sin(\pi\gamma)},
\]
with the last expression defined by continuity at $\gamma=-1$ and $\gamma=0$.

(ii) In the concentrating-threshold limit, and along the symmetric crowded-market sequence, value per unit and the semi-elasticity satisfy
\begin{equation}
\frac{\Delta\CS_j}{q_j}\;\propto\;\frac{\tau_j\,s_j^{-\gamma}}{1-\gamma},\qquad -\frac{\partial\ln s_j}{\partial p_j}\;\propto\;\frac{s_j^{\gamma}}{\tau_j},
\label{eq:tail}
\end{equation}
up to slowly varying factors in $s_j$ and constants specific to the limit. These relations do not follow from a small share alone in an arbitrary asymmetric market.

(iii) Under the weighted conditional-excess convergence conditions, $\liminf\Lambda_j\ge1/(1-\gamma)$.
\end{theorem}

Theorem~\ref{thm:tail} organizes two determinants of value. The tail index $\gamma$ governs how the excess scale varies with rarity. In the independent-shock setting, Gumbel-domain tails give $\gamma=0$, Weibull-domain tails with a finite upper endpoint give $\gamma<0$, and regularly varying Pareto tails give $\gamma>0$. A negative index makes small products more elastic; a positive index makes them less elastic. The logit's constant value per unit is recovered at $\gamma=0$ with a common scale and small shares. Its extension to mixtures requires the conditional-share condition in Proposition~\ref{prop:logit}, rather than just an assertion about the marginal tail of each product's utility. The vertical model has shocks generated by a common $\nu$ and therefore does not satisfy the independence assumption of Theorem~\ref{thm:tail}. Bounded coefficients, bounded product shocks and bounded winning margins are different restrictions.

Part (iii) has a further implication that matters for the application. Its proof writes $\Lambda_j$ as $(1-\gamma)^{-1}$ times $\E_*[b]\,\E_*[1/b]\ge1$, where $b$ is the excess scale and $\E_*$ weights by the probability that $j$ wins. The same argument applies when the dollar scale differs across the occasions that choose a product, for example because price sensitivity differs across them: in the concentrating-threshold limit, mixing over such occasions multiplies the homogeneous-scale constant by $\E_*[b]\,\E_*[1/b]$. In that limit $1/(1-\gamma)$ is therefore a lower bound whenever a product's buyers are heterogeneous in the dollar scale of their tastes; at $\gamma=0$ the same holds for any mixture of exponential margins.

The scale $\tau_j$ controls the dollar size of the margin. We parameterize its cross-product association with a reference price as $\tau_j\propto p_j^{\theta}$, holding this scale fixed during each local price perturbation. The restriction $\theta=0$ gives a common scale; $\theta=1$ gives locally price-proportional scales and, at a fixed share, constant own-price elasticities. This local scaling restriction alone does not establish a globally CES demand system. The two limits in part (i) are close near the estimated positive tail indices: at $\gamma=0.2$ they are 1.25 and 1.28, at $\gamma=0.06$ they are 1.064 and 1.066, and both equal one at $\gamma=0$. In \citet{Gabaix2016} the tail index governs markups with many firms; here it governs product removal values. In \citet{ArkolakisCostinotRodriguezClare2012} the Pareto tail is on the supply side and the object is the aggregate gain from trade. Our empirical application asks whether the corresponding share and price patterns appear in products' own-price responses.

Both numbers are testable, because equation \eqref{eq:tail} says how the semi-elasticity of demand varies across products: as $s_j^{\gamma}p_j^{-\theta}$. The logit is the restriction $\gamma=\theta=0$. Outside the two limits of part (ii), and in a market whose products differ in means and scales, this cross-product scaling is a parametrization motivated by Theorem~\ref{thm:tail} rather than an implication of it. Section~\ref{sec:valuation} estimates the two parameters from within-product price responses and treats the scaling in that way.

The decomposition also gives a first-order new-goods term for a price index when overlapping gains from entrants are negligible.

\begin{corollary}[New goods in a price index]\label{cor:index}
Let $N$ be a finite set of new products with unique choices almost surely. Write $B_i=\max_{k\notin N}w_{ik}$ and let $A_{i,2}$ be the second-highest utility among products in $N$. Along a sequence with small shares, suppose
\[
\E[(A_{i,2}-B_i)^+]=o\!\left(\sum_{j\in N}\E[D_{ij}^+]\right),
\]
with the left side zero for a singleton. Then their joint compensating variation, divided by expenditure, equals $\sum_{j\in N}\Lambda_j\omega_j/|\epsilon_{jj}|$ to first order, where $\omega_j$ is product $j$'s expenditure share. Zero-priced products use $\Lambda_j q_j/h_j$ divided by expenditure instead. A sufficient condition is that the probability of two entrants beating all outside alternatives is second order in their total share, their expected second winning margin conditional on that event is bounded, and total individual removal value per occasion is at least of first order in that share.

For constant-elasticity demand of elasticity $\eta>1$, $\Lambda_j=\eta/(\eta-1)$, corresponding to the fringe excess index $\gamma=1/\eta$. The contribution is $\sum_j\omega_j/(\eta-1)$, the first-order form of the correction of \citet{Feenstra1994}.
\end{corollary}

The additivity condition is additional to Theorem~\ref{thm:decomp}: highly correlated entrants may jointly create much more value than the sum of their individual removal values. The CES correction is one point in the family of product-level decompositions, using the fringe factor in place of the symmetric crowded-market one. It requires $\eta>1$, because a tail index of one or more gives an infinite mean excess; with own-price elasticities below one, as the logit estimates imply for most products in this market, the CES correction is unavailable while equation \eqref{eq:decomp} is not. Section~\ref{sec:measurement} shows that the steeper own-price responses of Section~\ref{sec:valuation} change this comparison.

\FigIdentity

Figure~\ref{fig:identity} shows Proposition~\ref{prop:logit} at work in the estimates of Section~\ref{sec:results}. Each dark point is one of the \NEntrants{} entrants, with its lifetime tokens on the horizontal axis and its lifetime value from the random-coefficients logit on the vertical; the dashed line is tokens divided by $\alpha$. The entrants' values per million tokens lie between \IdRatioPten{} and \IdRatioPninety{} dollars at the tenth and ninetieth percentiles, against $1/\alpha=\IdInvAlpha{}$, and the rank correlation between values and tokens is \IdSpearman{}. The ten largest entrants by value are the ten largest by tokens; they carry \IdTopTenCS{} percent of entrants' value and \IdTopTenTok{} percent of entrants' tokens. The random coefficient on quality, whose standard deviation is as large as its mean, does not move any entrant off the line. Nor does the destination of an entrant's traffic. For the ten largest entrants \DiversionTopTen{} percent of tokens would go to the outside option if they were removed, against \DiversionMedian{} percent for the median entrant, a difference in substitution patterns that leaves their values per token the same. In the nested logit, with $\rho=\IdNestedRho{}$ and $\alpha=\IdNestedAlpha{}$, the values per million tokens lie between \IdNestedPten{} and \IdNestedPninety{}, against $(1-\rho)/\alpha=\IdNestedRatio{}$. The linear demand curve through each product's observed point, with the slope the random-coefficients logit implies, values the entrants at \LinRCEntrants{} billion dollars, \LinRCRatio{} of the logit value, as part (d) says it should.

The proposition changes what the familiar welfare results mean. That a few entrants account for most of the value of entry, that the valuable ones were cheap models, and that a model's value decays within months are, in a logit-family model, statements that a few entrants carried most of the tokens, that the high-volume models were cheap, and that a model's traffic moves to newer models within months. They are worth knowing, and the data establish them directly. Whether they are statements about value depends, by Theorem~\ref{thm:decomp}, on the elasticities and the tail of tastes, which Section~\ref{sec:valuation} takes to the data.

\section{Demand Estimates}\label{sec:results}

\begin{sidewaystable}
\centering\caption{Demand estimates}\label{tab:estimates}\footnotesize
\resizebox{\textheight}{!}{\begin{tabular}{lccccccccc}
\toprule
 & Logit & Logit, IV & Logit, product FE & Logit, FE, diff.\ IV & Logit, FE, host IV & RC, FE (main) & RC, FE, realized price & RC, FE, request shares & RC incl.\ price \\
\midrule
Price (\$ per M tokens) & $-$0.031*** & $-$0.058* & $-$0.148** & $-$0.279 & $-$2.335*** & $-$0.186** & $-$0.002 & $-$0.222*** & $-$0.430* \\
 & (0.008) & (0.031) & (0.074) & (0.416) & (0.395) & (0.076) & (0.004) & (0.073) & (0.235) \\
Intelligence index (/10) & 1.660*** & 1.694*** &  &  &  &  &  &  &  \\
 & (0.227) & (0.225) &  &  &  &  &  &  &  \\
log output speed & 0.386*** & 0.331*** & 0.042 & 0.043 & 0.064** & 0.045 & 0.109** & 0.041 & 0.052 \\
 & (0.076) & (0.083) & (0.032) & (0.032) & (0.025) & (0.031) & (0.054) & (0.033) & (0.034) \\
log time to first token & $-$0.315*** & $-$0.343*** & 0.055 & 0.052 & $-$0.012 & 0.048 & 0.085 & 0.063 & 0.039 \\
 & (0.089) & (0.092) & (0.040) & (0.040) & (0.046) & (0.040) & (0.058) & (0.041) & (0.042) \\
log context window & 0.489*** & 0.479*** &  &  &  &  &  &  &  \\
 & (0.096) & (0.096) &  &  &  &  &  &  &  \\
Open weights & 0.471 & 0.376 &  &  &  &  &  &  &  \\
 & (0.333) & (0.338) &  &  &  &  &  &  &  \\
Reasoning model & $-$0.954*** & $-$0.803*** &  &  &  &  &  &  &  \\
 & (0.282) & (0.299) &  &  &  &  &  &  &  \\
Free tier & $-$1.080*** & $-$1.112*** &  &  &  &  &  &  &  \\
 & (0.260) & (0.259) &  &  &  &  &  &  &  \\
log(1 + weeks since entry) & $-$0.071 & $-$0.073 & 0.179*** & 0.172*** & 0.054 & 0.286*** & 0.260*** & 0.340*** & 0.358*** \\
 & (0.092) & (0.092) & (0.058) & (0.060) & (0.054) & (0.066) & (0.077) & (0.072) & (0.071) \\
$\sigma$: intelligence &  &  &  &  &  & 1.807*** & 0.000 & 2.373*** & 2.415*** \\
 &  &  &  &  &  & (0.423) & (---) & (0.481) & (0.479) \\
$\sigma$: price &  &  &  &  &  &  &  &  & 0.208* \\
 &  &  &  &  &  &  &  &  & (0.121) \\
\midrule
\multicolumn{10}{l}{\emph{Second stage: product fixed effects on characteristics (creator effects included)}} \\
Intelligence index (/10) &  &  & 2.092*** & 2.008*** &  & 1.153*** &  &  & 1.420*** \\
 &  &  & (0.233) & (0.375) &  & (0.288) &  &  & (0.297) \\
log context window &  &  & 0.542*** & 0.455*** &  & 0.596*** &  &  & 0.708*** \\
 &  &  & (0.131) & (0.175) &  & (0.143) &  &  & (0.133) \\
Open weights &  &  & 0.261 & $-$0.159 &  & 0.156 &  &  & 0.611 \\
 &  &  & (0.426) & (0.510) &  & (0.455) &  &  & (0.517) \\
Reasoning model &  &  & $-$0.625 & $-$0.146 &  & $-$0.435 &  &  & $-$2.046** \\
 &  &  & (0.766) & (1.453) &  & (0.964) &  &  & (1.010) \\
Free tier &  &  & $-$1.237*** & $-$1.387*** &  & $-$1.279*** &  &  & $-$1.334*** \\
 &  &  & (0.288) & (0.293) &  & (0.296) &  &  & (0.309) \\
\midrule
Median own-price elasticity & $-$0.02 & $-$0.05 & $-$0.12 & $-$0.22 & $-$1.87 & $-$0.15 & $-$0.00 & $-$0.18 & $-$0.31 \\
Token-weighted own-price elasticity & $-$0.06 & $-$0.10 & $-$0.26 & $-$0.50 & $-$4.75 & $-$0.32 & $-$0.00 & $-$0.47 & $-$0.48 \\
Fixed effects & week, creator & week, creator & week, product & week, product & week, product & week, product & week, product & week, product & week, product \\
Price instrumented & no & yes & no & yes & yes & no & no & no & no \\
Price variable & posted & posted & posted & posted & posted & posted & realized & posted & posted \\
Share variable & tokens & tokens & tokens & tokens & tokens & tokens & tokens & requests & tokens \\
Observations & 15,390 & 15,390 & 15,390 & 15,390 & 12,488 & 15,390 & 7,861 & 14,239 & 15,390 \\
Products & 448 & 448 & 448 & 448 & 448 & 448 & 284 & 385 & 448 \\
Weeks & 138 & 138 & 138 & 138 & 138 & 138 & 138 & 116 & 138 \\
First-stage $F$ (differentiation IVs) &  & 96.9 &  & 34.7 &  &  &  &  &  \\
GMM objective &  &  &  &  &  & 127.2 & 113.0 & 212.3 & 88.3 \\
Second stage: products &  &  & 448 & 448 &  & 448 &  &  & 448 \\
Second stage: $R^2$ &  &  & 0.53 & 0.35 &  & 0.37 &  &  & 0.34 \\
\bottomrule
\end{tabular}
}
\tabnote{Dependent variable: token share of the product in the week (request share in the column so labeled). Standard errors clustered by product in parentheses. IV columns instrument price with the differentiation instruments, rival characteristic sums and cost shifters of Appendix~\ref{app:iv}, or with the number of inference hosts. In the fixed-effects columns, coefficients on time-invariant characteristics come from a second-stage regression of the product effects on characteristics and creator effects. Random-coefficient columns use 300 Halton draws per market; in the realized-price column the dispersion of tastes is estimated at its lower bound of zero and has no standard error (---). The second stage is weighted least squares of the estimated product effects on characteristics and creator effects, with weights equal to the number of product-weeks and heteroskedasticity-robust standard errors that do not correct for estimation error in the first stage \citep{Nevo2001}. ***, **, *: significance at the 1, 5 and 10 percent levels.}
\end{sidewaystable}

Table~\ref{tab:estimates} reports the demand estimates. The columns move from a plain logit with creator and week effects to the random-coefficients model with product fixed effects, and then to alternative price and share measures. Unobserved quality is large and correlated with price, so that cross-sectional comparisons understate price sensitivity badly; conditional on product fixed effects, the response of shares to posted prices is of the same magnitude across the specifications that treat those prices as predetermined.

\subsection{The price coefficient}\label{sec:ident_evidence}

In the cross-sectional logit the price coefficient is \AlphaCSOLS{} per dollar per million tokens, and instrumenting prices with the differentiation instruments raises it only to \AlphaCSIV{}. The reason is visible in Figure~\ref{fig:price_quality}. The most expensive products on the platform, Claude Sonnet and Opus, GPT-5 and its successors, and Gemini Pro, also carry the largest shares at their price points, because they are better along dimensions that the intelligence index measures only partly, such as reliability in agentic coding loops, instruction following and tool use, and the instruments, which are functions of rivals' characteristics, cannot separate price from the unobserved quality that moves with it.

With product fixed effects the coefficient is identified from the \NRepricings{} within-product price changes, which occur at \PVProducts{} of the \PVPaidProducts{} paid products. The logit with product and week effects gives $\alpha=\AlphaFEOLS{}$ (standard error \AlphaFEOLSSE{}), five times the cross-sectional value, and the main random-coefficients specification gives $\alpha=\Alpha{}$ (\AlphaSE{}, clustered by product). Clustering by week instead gives \AlphaSEWeek{} and two-way clustering by product and week \citep{CameronGelbachMiller2011} \AlphaSETwoWay{}, so the effective sample is the products that repriced rather than the \NObs{} product-weeks. Because \PVPropProducts{} proprietary products supply most of the dollar price variation, the number of effective clusters is small, and conventional clustered standard errors should be read with that in mind. A wild cluster bootstrap by product, designed for this situation, rejects $\alpha=0$ ($p=\AlphaWildInvP{}$) and, inverted, gives a 95 percent interval of [\AlphaWildInvLo{}, \AlphaWildInvHi{}] for the coefficient in the regression of the mean utilities on price at the estimated $\sigma$ (\AlphaRegBase{}), against [\AlphaCIConvLo{}, \AlphaCIConvHi{}] with conventional clustered standard errors. No single product drives the estimate: dropping each of the \AlphaLooN{} products whose price changes, one at a time, moves the coefficient between \AlphaLooMin{} (without Gemini 1.5 Pro) and \AlphaLooMax{} (without o3), and within ten percent of the estimate in \AlphaLooWithin{} percent of cases. The recorded dates of the proprietary changes that carry most of this variation agree with the prices OpenRouter listed (Appendix~\ref{app:timing}). Appendix~\ref{app:pricevar} shows that the large changes are the \PVPropEvents{} list-price changes of \PVPropProducts{} proprietary models, which account for \PVPropVarShare{} percent of the within-product variance of the price, and that holding every open-weight price fixed at its first value gives \PropPriceAlpha{} (\PropPriceAlphaSE{}). The implied own-price elasticities have a median of \ElastMedian{} across paid products and a token-weighted average of \ElastWeighted{}, smaller in magnitude than the preferred short-run estimate of \citet{Demirer2025Market} and the composite-product estimate of \citet{Lisk2026}. These studies use model-provider-day and provider-bucket observations, respectively, so their aggregation, samples and price variation differ from ours. The steeper semi-elasticities that Section~\ref{sec:valuation}.\ref{sec:tail} estimates for cheap, high-volume products move their implied elasticities toward these external estimates. The instruments available within products fail in ways we can identify: the differentiation instruments vary within a product only through the entry and exit of rivals, which moves shares directly, and give an imprecise estimate (\AlphaFEIV{}, standard error \AlphaFEIVSE{}) that changes sign across instrument sets, while the number of inference hosts also raises availability and gives a coefficient ten times the baseline (Appendix~\ref{app:iv}). In the main random-coefficients specification the price is therefore treated as predetermined and serves as its own instrument, and the twelve principal components of the instrument matrix enter only as moment conditions that help identify the dispersion of tastes for quality, $\sigma$. That use still requires rivals' characteristics and the cost shifters to be mean-independent of the transitory component $\Delta\xi_{jt}$ given product and week effects, so that rivals do not enter in response to a product's transitory demand shocks. Table~\ref{tab:ident_full} in the appendix lists every estimate.

\begin{table}[t]
\centering\caption{The price coefficient: life-cycle controls and announced price cuts}\label{tab:alpha_v14}\small
\resizebox{\textwidth}{!}{\begin{tabular}{llrr}
\toprule
Design & Life-cycle control & $\alpha$ & (s.e.) \\
\midrule
\multicolumn{4}{l}{\emph{Panel A. Within-product variation in the panel (Assumption 2)}} \\
Random coefficients, main specification & $\log(1+\text{age})$ & 0.186 & (0.076) \\
Random coefficients, re-estimated & age bins & 0.184 & (0.074) \\
Random coefficients, re-estimated & age bins $\times$ ownership & 0.179 & (0.071) \\
Mean utilities at $\hat\sigma$ & $\log(1+\text{age})$ & 0.179 & (0.076) \\
Mean utilities at $\hat\sigma$ & product-specific linear trends & 0.111 & (0.050) \\
Mean utilities at $\hat\sigma$, first eight weeks dropped & $\log(1+\text{age})$ & 0.270 & (0.100) \\
\midrule
\multicolumn{4}{l}{\emph{Panel B. Announced list-price cuts of proprietary models (four events, re-dated)}} \\
Event-time coefficients: post mean against the eight pre-event weeks & event effects & \EvPostPre{} & (\EvPostPreSE{}) \\
Event-time coefficients: post mean against the week before the cut & event effects & \EvPostMinusOne{} & (\EvPostMinusOneSE{}) \\
Precision-weighted event estimates & & \HomPW{} & \\
\quad homogeneity: $Q=\HomQ{}$ on 3 d.f., $I^2=\HomI{}$ percent & & & \\
\quad pre-trend test: $\chi^2=\EvPretrendW{}$ on \EvPretrendDF{} d.f., $p=\EvPretrendP{}$ & & & \\
\quad relative-magnitudes bound, $\bar M=0.1$: 95 percent interval & & \multicolumn{2}{r}{[\RRTenLo{}, \RRTenHi{}]} \\
\bottomrule
\end{tabular}
}
\tabnote{Panel A: within-product estimates with product and week effects, standard errors clustered by product. Re-estimated rows solve the random-coefficients model again with the indicated age controls (nine bins: weeks 0, 1, 2, 3, 4--7, 8--12, 13--25, 26--51, 52 and later; interacted with proprietary ownership in the second row). Rows labeled ``mean utilities at $\hat\sigma$'' regress the inverted mean utilities of the main specification on price, the indicated controls, log speed and log latency. Panel B: stacked event study around the four announced list-price cuts of proprietary models that can be dated from the creators' announcements and OpenRouter's listed prices (Section~\ref{sec:results}.\ref{sec:ident_evidence}), eight weeks either side, event-specific product and week effects, coefficients in units of $\alpha$; the week that straddles an effective date is dropped. $Q$ and $I^2$ test the equality of the four event-level coefficients; the pre-trend test is a Wald test that the seven pre-period event-time coefficients are zero. With the six cuts as Artificial Analysis recorded them, the post mean against the week before was 0.000 (0.106) and the pre-trend test gave $p=0.002$. The interval is an approximation to the relative-magnitudes interval of \citet{RambachanRoth2023}: it bounds post-period departures from parallel trends by $\bar M$ times the largest change between consecutive pre-period coefficients and adds 1.96 standard errors, rather than computing their conditional confidence sets. With four treated products, product-clustered standard errors are fragile.}
\end{table}

The threat to Assumption~\ref{ass:price} that the data reveal is the life cycle. A model's share rises for several months after launch, and creators cut the price of a flagship while its share is still rising. Panel~A of Table~\ref{tab:alpha_v14} controls for the life cycle in three ways. Replacing $\log(1+\text{age})$ with nine age bins and re-estimating the full random-coefficients model gives \RCAgebinsAlpha{} (\RCAgebinsSE{}), and allowing the age profile to differ between proprietary and open-weight models gives \RCAgebinsPropAlpha{} (\RCAgebinsPropSE{}). Holding the random coefficient at its estimate, the mean utilities do not depend on $\alpha$, and a linear regression of them on price and controls reproduces the main estimate (\LcBase{}); adding a linear trend for every product gives \LcTrends{} (\LcTrendsSE{}), and dropping each product's first eight weeks, in which ramp-ups are steepest, gives \LcDropEight{} (\LcDropEightSE{}). The estimate does not depend on how the average life cycle is modeled. It does depend on how product-specific ramp-ups are treated: it falls by about two-fifths when each product is allowed its own trend, which absorbs part of the price variation along with the ramp-up, and rises by about half when the first eight weeks are dropped. Across these two choices every dollar figure in the paper moves by a factor of about 2.4.

The announced list-price cuts of proprietary flagships are the market's most natural experiments: a creator sets the price for its global API, applies it to every channel at once and announces it. Dating them by the week in which Artificial Analysis's recorded price changed yields six cuts with a pre-event share of at least a tenth of a percent. Checked against the creators' announcements and against the prices OpenRouter itself listed (Appendix~\ref{app:orprices}), only four are price cuts that can be dated: Google's cuts to Gemini 1.5 Flash, effective 12 August 2024, and to Gemini 1.5 Pro, effective 1 October 2024; the lower GPT-4o price, which OpenRouter listed from the first week of October 2024; and OpenAI's promotional cut to GPT-5.6 Sol, effective 21 August 2026.\footnote{The recorded June 2024 changes for Gemini 1.5 Pro and Flash match moves between Google's long- and short-context price tiers rather than dated cuts, and the one-event-per-sixteen-weeks rule then excluded Google's announced cuts of August and October 2024, which Artificial Analysis recorded in the weeks of 12 August and 23 September. The recorded November 2024 change for GPT-4o coincides with the release of the November 2024 snapshot; OpenRouter's listed price for \texttt{openai/gpt-4o} had fallen from \$5/\$15 to \$2.50/\$10 between its captures of 1 and 6 October 2024. Claude Sonnet 5 launched on 30 June 2026 at an introductory \$2/\$10, later made permanent, and OpenRouter listed it at that price throughout, so the recorded change from the \$3/\$15 standard rate was not a price change. OpenRouter's listed price for Gemini 1.0 Pro had already fallen by its capture of 26 March 2024, after a gap of 91 days, so that cut cannot be dated. GPT-5.6 Sol's cut took effect ten days before the recorded week. The re-dated events use the creators' list prices blended at three to one, as elsewhere; OpenRouter briefly listed Sol at half of OpenAI's promotional price. Two recorded increases of proprietary prices, for Gemini 2.5 Flash in July 2025 and Gemini 2.0 Flash in February 2026, never appear in OpenRouter's listed prices either and are dropped from the event analyses (Appendix~\ref{app:timing}).} Table~\ref{tab:did} in the appendix lists the four, dated to the week in which each cut took effect. A stacked difference-in-differences that compares the post-cut weeks with the eight pre-cut weeks gives \DiDStackedAlphaPropCuts{} (\DiDStackedAlphaPropCutsSe{}), close to the panel estimate. Panel~B of Table~\ref{tab:alpha_v14} shows why it still cannot confirm it. The event-level coefficients range from $\HomMin{}$ to $\HomMax{}$, far more than sampling error allows ($Q=\HomQ{}$ on three degrees of freedom; $I^2=\HomI{}$ percent): correctly dated, GPT-4o's share did not respond at all, while Gemini 1.5 Flash's rose more than tenfold within a month. Re-dating weakens the pre-trend that the recorded dates produced: a joint test that the pre-period event-time coefficients are zero gives $p=\EvPretrendP{}$, against $p=0.002$ with the recorded dates (Figure~\ref{fig:pretrends} in the appendix). The pre-period coefficients still slope upward, however, and a design that extrapolates each treated product's pre-trend gives a negative estimate (Table~\ref{tab:did_deep}); measured against the week before the cut, the average post-cut response is \EvPostMinusOne{} (\EvPostMinusOneSE{}). Under the recorded dates, GPT-4o's apparent response came from a recovery of its share in the week a new snapshot was released. With four treated products, product-clustered standard errors are fragile, and the placebo distribution of Table~\ref{tab:did_deep} is the more reliable reference. Under an approximation to the relative-magnitudes restriction of \citet{RambachanRoth2023}, in which post-period departures from parallel trends are bounded by a multiple $\bar M$ of the largest pre-period change and 1.96 standard errors are added rather than computing their conditional confidence sets, the 95 percent interval for the average effect already contains zero at $\bar M=0$ and is [\RRTenLo{}, \RRTenHi{}] at $\bar M=0.1$. The experiments neither confirm nor contradict the panel estimate.

Higher-frequency data do not resolve the question. The platform's data interface reports daily volumes for the fifty largest products from January 2025, and Artificial Analysis captured posted prices almost daily during 2025, so a price change can be dated to the day and the jump in a product's daily share separated from its trend. Only \DaEventsRelaxed{} price changes satisfy both conditions, almost all of them on open-weight models, and the pooled estimate is \DaSemi{} (\DaSemiSE{}), consistent with zero and with the panel estimate alike (Appendix~\ref{app:daily}).

Pricing every product at OpenRouter's listed price where one is available (Appendix~\ref{app:orprices}) and re-estimating the full random-coefficients specification gives \AltOrAlpha{} (\AltOrAlphaSE{}); entrants' values are then \AltOrRatio{} times the main ones, with a rank correlation of \AltOrSpear{} and \AltOrOverlap{} of the ten largest entrants in common. The listed prices are closer to the offers users see on the platform and change more often, but they are available for only \OrCoverProd{} percent of paid products, whose remaining prices would have to come from Artificial Analysis; the main specification therefore uses the Artificial Analysis prices, which are defined for every product and week, and the listed prices serve as the principal check. We use \Alpha{} and interpret it conditional on Assumption~\ref{ass:price}, product and week effects, and the life-cycle controls. The available instruments do not provide a credible alternative exclusion restriction, and the event studies do not independently establish causality. At the product-trend estimate every dollar figure is \ScaleTrend{} times larger. The comparisons across demand systems in Section~\ref{sec:valuation} use each system's own price coefficient, estimated from the same within-product variation.

\subsection{Tastes for characteristics}

The lower panel of Table~\ref{tab:estimates} reports the second stage, in which the estimated product fixed effects are regressed on characteristics and creator effects. Its standard errors are conditional on the first-stage product effects; they do not propagate the uncertainty in those generated outcomes. Ten points of the chained intelligence index raise mean utility by \SSIndex{} (\SSIndexSE{}), a willingness to pay of \SSWTPIndexTen{} dollars per million tokens at $\alpha=\Alpha{}$. The gap between the median and the frontier model in 2026 averages about twenty index points, worth some twelve dollars per million tokens to the average token-weighted choice occasion, against a price gap of two to ten dollars. Longer context windows are valued (\SSContext{} per log point), open weights carry a small and imprecise premium (\SSOpen{}, standard error \SSOpenSE{}), and the free tier of a model is valued at \SSWTPFree{} dollars per million tokens relative to its paid tier. A product's share rises with its age on the platform (\Age{} per log week), the adoption dynamics documented by \citet{Fradkin2025}.

The standard deviation of the taste for intelligence is \SigmaIndex{} (standard error \SigmaIndexSE{}) per ten index points, larger than the mean coefficient of \SSIndex{}. Under the normal specification the point estimates therefore put about a quarter of token-weighted choice occasions at a negative taste for measured quality, which motivates the log-normal specification below. A random coefficient on the constant is not identified in this design and is fixed at zero (Appendix~\ref{app:further}). A random coefficient on price gives a mean coefficient of \AlphaRCPRICE{} (\AlphaRCPRICESE{}) and a standard deviation of \SigmaPriceRCPRICE{} (\SigmaPriceRCPRICESE{}) that the data do not separate well. This is a sensitivity analysis; the common coefficient used for baseline welfare preserves the common monetary scale in Theorem~\ref{thm:decomp}. A log-normal taste for the index, under which every user values quality positively, gives the same price coefficient (\LIAlpha{}) (Appendix~\ref{app:further}).

\section{Testing What Determines the Value of New Models}\label{sec:valuation}

Theorems~\ref{thm:decomp} and \ref{thm:tail} reduce the value of an entrant to its spending, its own-price elasticity and two parameters of the distribution of tastes. This section first shows what is at stake in those parameters, by valuing the entrants under demand systems that fix them differently, then estimates them, and then asks where the buyers of departing products go.

\subsection{What is at stake}

\begin{table}[t]
\centering\caption{The value of entrants under alternative demand systems}\label{tab:valuation}\scriptsize
\resizebox{\textwidth}{!}{\begin{tabular}{llrrrrrrrr}
\toprule
 & & & Entrants' & Ratio to & Top-10 & Rank corr. & Top 10 & \multicolumn{2}{c}{Elasticity at events} \\
Demand system & Parameter & $\alpha$ & value (\$ bn) & main & share & with tokens & in common & proprietary & open \\
\midrule
Random-coefficients logit, quality (main) & $\sigma=1.81$ & 0.186 & 11.27 & 1.000 & 0.49 & 1.00 & 10 & $-$0.89 & $-$0.09 \\
Nested logit & $\rho=0.58$ & 0.069 & 13.10 & 1.162 & 0.49 & 1.00 & 10 &  &  \\
\quad $\sigma$ fixed & $\sigma=3$ & 0.220 & 9.41 & 0.835 & 0.49 & 0.98 & 10 & $-$1.05 & $-$0.10 \\
\quad $\sigma$ fixed & $\sigma=5$ & 0.287 & 7.46 & 0.662 & 0.49 & 0.98 & 10 & $-$1.37 & $-$0.13 \\
\quad $\sigma$ fixed & $\sigma=8$ & 0.396 & 5.61 & 0.498 & 0.49 & 0.98 & 10 & $-$1.89 & $-$0.18 \\
\quad $\sigma$ fixed & $\sigma=12$ & 0.548 & 4.20 & 0.373 & 0.49 & 0.98 & 10 & $-$2.61 & $-$0.25 \\
\quad $\sigma$ fixed & $\sigma=20$ & 0.862 & 2.81 & 0.249 & 0.50 & 0.98 & 10 & $-$4.10 & $-$0.39 \\
Random-coefficients logit, quality, open weights, speed & estimated & 0.186 & 10.94 & 0.971 & 0.49 & 0.98 & 10 & $-$0.89 & $-$0.09 \\
\quad all $\sigma$ scaled & $\times 3$ & 0.309 & 6.95 & 0.617 & 0.49 & 0.98 & 10 & $-$1.48 & $-$0.14 \\
\quad all $\sigma$ scaled & $\times 10$ & 0.858 & 2.88 & 0.255 & 0.50 & 0.98 & 10 & $-$4.08 & $-$0.37 \\
Pure characteristics (vertical), normal taste & $\lambda=0$ & 0.044 & 0.13 & 0.012 & 0.72 & 0.92 & 4 & $-$2,004 & $-$401 \\
\quad log-normal taste, dispersion 0.5 & $\lambda=0$ & 0.048 & 0.17 & 0.015 & 0.77 & 0.90 & 3 &  &  \\
\quad log-normal taste, dispersion 1 & $\lambda=0$ & 0.262 & 0.19 & 0.017 & 0.81 & 0.89 & 2 &  &  \\
\midrule
Measured at the repricing events & & & & & & & & \ElMeasProp{} & \ElMeasOpen{} \\
\bottomrule
\end{tabular}
}
\tabnote{Entrants' value is the sum of the \NEntrants{} entrants' lifetime compensating variations, in billions of dollars, OpenRouter traffic only, each system at its own price coefficient $\alpha$ (for the vertical models, the coefficient relative to the scale of the taste for quality). For the vertical models, $\lambda$ is the scale of the logit error relative to the dispersion of tastes; $\lambda=0$ is the pure characteristics case with no idiosyncratic error. Rows marked ``$\sigma$ fixed'' or ``scaled'' re-solve the indicated random-coefficients specification at the stated dispersion with the price coefficient re-estimated from the same within-product variation and the specification's weighting matrix. Top-10 share is the share of the ten largest entrants in the total; rank correlation is Spearman's between entrants' values and their lifetime tokens; top 10 in common counts the main specification's ten largest entrants among the system's ten largest. Elasticities are medians over the \NEventsEl{} repricing events of the own-price elasticity implied for the repriced product in the week before the event; the last row gives the medians estimated at the same events by difference-in-differences. Elasticities at events are not computed for the nested logit and the log-normal vertical models, whose implied elasticities at the events are not comparable without re-solving them product by product.}
\end{table}

Table~\ref{tab:valuation} values entrants under the logit family and a one-dimensional vertical benchmark. Both use the same underlying traffic, but the logit separates free and paid tiers while the vertical model aggregates them. Each price coefficient is estimated from the corresponding within-product price variation. The logit family has $\gamma=\theta=0$. Within it, adding random coefficients on open weights and speed to the one on quality (standard deviations \MultiSigOpen{} and \MultiSigTps{}, against \MultiSigIndex{} for quality), or shrinking the logit error relative to the dispersion of tastes along the path that \citet{BerryPakes2007} propose for computing the pure characteristics limit, lowers the value of entrants from \EntrantsCSLifetime{} dollars to under three billion and leaves the ranking almost unchanged. At every point the rank correlation between entrants' values and their tokens is at least 0.98, and the ten largest entrants are the same ten. The moments that identify the dispersion of tastes reject every point on these paths but the estimates (Appendix~\ref{app:path}).

A pure characteristics benchmark, the one-dimensional vertical model of \citet{Bresnahan1987}, behaves very differently. Its baseline quality coefficient $\nu$ is standard normal and unbounded; adjacent quality alternatives bound the winning margins of interior products. A choice occasion with taste $\nu$ obtains $d_{jt}+\nu x_j$ from model $j$, the shares invert exactly, and the price coefficient relative to the scale of $\nu$ is \VNA{} (\VNASE{}) (Appendix~\ref{app:vertical}). The entrants' individual removal values sum to \VNEntrants{} billion dollars, 1/\VNRatio{} of the logit sum, \VNZeroShare{} percent of entrants are worth less than one percent of their logit value, and the ranking changes. Table~\ref{tab:top_compare} lists the largest entrants under both systems. Claude Opus 5.5, a frontier model at eight dollars per million tokens and twenty-eighth under the logit, is first under the vertical model, three Claude Opus models and GPT-5.4 are among its six largest, and the open-weight share of value falls from \OpenShareEntrantCS{} to \VNOpenShare{} percent. Log-normal tastes give totals of 1/\VLaRatio{} and 1/\VLbRatio{} of the logit and the same pattern. Two standard demand systems thus disagree by two orders of magnitude about the summed removal values of entrants and reverse which entrants rank highest. These sums are not the joint value of the entrants. By Corollary~\ref{cor:index} the two coincide only when entrants rarely compete for the same choice occasions, which fails on a crowded one-dimensional quality ladder: each entrant's removal value is small because a close neighbor, often another entrant, takes its place, while removing every model less than a year old costs \VNFlowFiftyTwo{} percent of the menu's value under the vertical model against \FlowFiftyTwoShare{} percent under the logit (Section~\ref{sec:facts}). The contrast illustrates how much functional form can matter. As Section~\ref{sec:valuation}.\ref{sec:priceresp} shows, the vertical benchmark implies own-price responses roughly three orders of magnitude larger than those measured at repricings, so it is a poor description of this market. Theorem~\ref{thm:decomp} locates the disagreement in own-price slopes and winning margins. The independent-shock limits of Theorem~\ref{thm:tail} provide a separate set of testable restrictions, which do not directly cover this vertical model.

\begin{table}[t]
\centering\caption{The largest entrants under the logit and under the vertical model}\label{tab:top_compare}\scriptsize
\resizebox{0.95\textwidth}{!}{\begin{tabular}{lrrrrrrr}
\toprule
 & & & \multicolumn{3}{c}{Lifetime value (\$ million)} & \multicolumn{2}{c}{Rank} \\
\cmidrule(lr){4-6}\cmidrule(lr){7-8}
Model & Index & Price & logit & $\sigma=20$ & vertical & logit & vertical \\
\midrule
\multicolumn{8}{l}{\emph{Panel A. The ten largest entrants under the logit}} \\
DeepSeek V4 Flash 0731 (Max) & 33.5 & 0.37 & 1,211 & 322 & 19.0 & 1 & 2 \\
DeepSeek V4.1 Flash (Max) & 39.4 & 0.53 & 849 & 222 & 2.8 & 2 & 10 \\
Hy3 & 27.3 & 0.18 & 657 & 162 & 1.7 & 3 & 16 \\
MiMo-V2.5 & 27.6 & 0.17 & 582 & 143 & 2.7 & 4 & 12 \\
GLM-5.3-Flash & 43.9 & 0.24 & 552 & 146 & 11.3 & 5 & 4 \\
GPT-5.6 Luna (Max) & 40.3 & 0.45 & 472 & 119 & 5.1 & 6 & 7 \\
Nemotron 3 Ultra 550B A55B (Reasoning) & 28.2 & 0.00 & 346 & 82 & 1.3 & 7 & 19 \\
MiniMax-M3 & 34.1 & 0.45 & 305 & 72 & 1.2 & 8 & 21 \\
DeepSeek V4 Pro 0813 (Max) & 34.7 & 1.06 & 288 & 67 & 2.8 & 9 & 11 \\
GLM-5.2 (Max) & 39.4 & 2.15 & 247 & 60 & 0.3 & 10 & 39 \\
\midrule
\multicolumn{8}{l}{\emph{Panel B. The ten largest entrants under the vertical model}} \\
Claude Opus 5.5 (Max, Default Fallback) & 57.5 & 8.00 & 89 & 34 & 20.7 & 28 & 1 \\
DeepSeek V4 Flash 0731 (Max) & 33.5 & 0.37 & 1,211 & 322 & 19.0 & 1 & 2 \\
Claude Opus 4.8 (Max) & 42.6 & 10.33 & 100 & 35 & 15.6 & 24 & 3 \\
GLM-5.3-Flash & 43.9 & 0.24 & 552 & 146 & 11.3 & 5 & 4 \\
Claude Opus 5 (Max) & 51.3 & 10.00 & 87 & 29 & 7.7 & 29 & 5 \\
GPT-5.4 (Xhigh) & 36.9 & 5.62 & 42 & 16 & 6.4 & 56 & 6 \\
GPT-5.6 Luna (Max) & 40.3 & 0.45 & 472 & 119 & 5.1 & 6 & 7 \\
Gemini 2.5 Pro Preview (Mar' 25) & 15.4 & 0.95 & 30 & 10 & 3.4 & 68 & 8 \\
Claude Fable 5 (Max, Opus 4.8 Fallback) & 50.2 & 20.00 & 16 & 5 & 3.2 & 88 & 9 \\
DeepSeek V4.1 Flash (Max) & 39.4 & 0.53 & 849 & 222 & 2.8 & 2 & 10 \\
\bottomrule
\end{tabular}
}
\tabnote{Index is the chained Artificial Analysis intelligence index; price is the token-weighted blended price over the model's life, in dollars per million tokens. Lifetime values in millions of dollars, OpenRouter traffic only: random-coefficients logit at the estimated $\sigma$, at $\sigma=20$, and the vertical model with a normal taste for quality. Ranks are among the \NEntrants{} entrants. Names are Artificial Analysis's labels for the evaluated configuration; the terms in parentheses (for example Max or Xhigh, the reasoning-effort setting) describe how the model was evaluated and are not OpenRouter routes. Index and prices are based on data from Artificial Analysis (\url{https://artificialanalysis.ai/}); the chain-linked index is constructed by the authors and is not endorsed by Artificial Analysis.}
\end{table}

\subsection{The tail of tastes in the data}\label{sec:tail}

By equation \eqref{eq:tail}, a product's semi-elasticity of demand varies across products as $s_j^{\gamma}p_j^{-\theta}$. In the within-product regression of the log share on the posted price, with product and week effects, nine age bins, log speed and log latency, the coefficient on price should therefore vary with the product's share and price level. We interact price with the logs of the product's mean share and mean price, centered at their sample means; $\gamma$ and $\theta$ are recovered from the ratios of these interaction coefficients to the main coefficient, with the sign on the price moderator reversed. This is a local linear approximation to the power relationship, identified by how responses to a product's own price changes differ across products. Outside the limits of Theorem~\ref{thm:tail}(ii) the theory motivates the scaling without implying it, so the regression is best read as a test of the logit's common semi-elasticity against a flexible alternative, with $\gamma$ and $\theta$ summarizing how responses vary with share and with price.

Two features of the design deserve comment. First, the regression does not presuppose a logit. The log share relative to the outside good differs from the log share only by a term common to the week, which the week effects absorb, so using relative shares does not impose the logit's substitution pattern. Interpreting the coefficients as own-price responses still requires Assumption~\ref{ass:price} and control of correlated rival-price and choice-set changes. Small aggregate shares alone do not make those effects negligible in an arbitrary demand system. Second, the moderators are outcomes of demand, and a product whose demand is unusually responsive may also have an unusual share. We therefore measure the share moderator in the product's first eight weeks on the platform, before most price changes, and, alternatively, only in weeks more than eight weeks from any change in the product's price.

\begin{table}[p]
\setstretch{1.0}\centering\caption{The tail of tastes: how price sensitivity varies across products}\label{tab:tail}\scriptsize
\resizebox{\textwidth}{!}{\begin{tabular}{lrrrrrr}
\toprule
Specification & $\bar h$ & $\gamma$ & $\theta$ & Wald, $\gamma=\theta=0$ & $p$ (asympt.) & Products \\
\midrule
\multicolumn{7}{l}{\emph{Panel A. Artificial Analysis list prices}} \\
Baseline & 0.404 (0.263) & 0.20 (0.18) & 0.33 (0.19) & 15.6 & 0.0004 & 337 \\
Share in the product's first eight weeks & 0.412 (0.255) & 0.17 (0.14) & 0.32 (0.19) & 15.8 & 0.0004 & 335 \\
Share in weeks far from price changes & 0.457 (0.259) & 0.19 (0.16) & 0.36 (0.16) & 9.9 & 0.0072 & 325 \\
Dependent variable $\ln s_{jt}$ & 0.404 (0.263) & 0.20 (0.18) & 0.33 (0.19) & 15.6 & 0.0004 & 337 \\
Proprietary products only & 0.355 (0.282) & 0.26 (0.25) & 0.39 (0.59) & 12.0 & 0.0025 & 161 \\
Archived weeks only & 0.431 (0.291) & 0.22 (0.20) & 0.35 (0.18) & 14.4 & 0.0007 & 285 \\
Excluding the twenty largest products & 0.440 (0.268) & 0.21 (0.17) & 0.36 (0.16) & 15.5 & 0.0004 & 317 \\
Open-weight price at the minimum across hosts & 0.588 (0.163) & 0.12 (0.06) & 0.37 (0.07) & 19.2 & 0.0001 & 337 \\
Lagged share included (short run) & 0.059 (0.076) & 0.18 (0.35) & 0.21 (0.53) & 1.6 & 0.4432 & 331 \\
Each week truncated to its fifty largest products$^{a}$ & 0.705 (0.222) & $-$0.20 (0.08) & 0.40 (0.06) & 10.4 & 0.0054 & 260 \\
Programming use case only & 0.430 (0.268) & 0.09 (0.09) & 0.28 (0.19) & 1.3 & 0.5109 & 213 \\
\midrule
\multicolumn{7}{l}{\emph{Panel B. OpenRouter listed prices}} \\
Listed price of the variant carrying the traffic$^{b}$ & 0.847 (0.179) & 0.06 (0.02) & 0.41 (0.04) & 20.3 & 0.0000 & 337 \\
Product-weeks with a listed price only & 1.070 (0.164) & 0.07 (0.01) & 0.43 (0.02) & 43.6 & 0.0000 & 335 \\
Listed price, Artificial Analysis price where none is listed & 0.860 (0.150) & 0.06 (0.02) & 0.43 (0.02) & 32.8 & 0.0000 & 337 \\
First row, proprietary products only$^{c}$ & \TpPropA{} (\TpPropASE{}) & \TpPropXi{} (\TpPropXiSE{}) & \TpPropTheta{} (\TpPropThetaSE{}) & \TpPropWald{} & \TpPropP{} & \TpPropN{} \\
First row, archived weeks only & \TpArcA{} (\TpArcASE{}) & \TpArcXi{} (\TpArcXiSE{}) & \TpArcTheta{} (\TpArcThetaSE{}) & \TpArcWald{} & \TpArcP{} & \TpArcN{} \\
First row, log number of hosts as a control & \TpHostA{} (\TpHostASE{}) & \TpHostXi{} (\TpHostXiSE{}) & \TpHostTheta{} (\TpHostThetaSE{}) & \TpHostWald{} & \TpHostP{} & \TpHostN{} \\
First row, shares on native token counts$^{d}$ & \TcCA{} (\TcCASE{}) & \TcCXi{} (\TcCXiSE{}) & \TcCTheta{} (\TcCThetaSE{}) & \TcCWald{} & \TcCP{} & \TcCN{} \\
First row, product effects split at the counting switch$^{d}$ & \TcSwA{} (\TcSwASE{}) & \TcSwXi{} (\TcSwXiSE{}) & \TcSwTheta{} (\TcSwThetaSE{}) & \TcSwWald{} & \TcSwP{} & \TcSwN{} \\
First row, product-by-source effects$^{e}$ & \TpRegA{} (\TpRegASE{}) & \TpRegXi{} (\TpRegXiSE{}) & \TpRegTheta{} (\TpRegThetaSE{}) & \TpRegWald{} & \TpRegP{} & \TpRegN{} \\
\midrule
\multicolumn{7}{l}{\emph{Panel C. Inference}} \\
\multicolumn{7}{l}{Wild cluster bootstrap $p$ for $\gamma=\theta=0$ (999 replications): Panel A baseline 0.08; Panel B first row 0.003} \\
\multicolumn{7}{l}{\quad Panel B: proprietary only \TpPropWild{}; archived weeks only \TpArcWild{}; hosts as a control \TpHostWild{}} \\
\multicolumn{7}{l}{\quad Panel B: native token counts \TcCWild{} (Panel A with them: \TcAAWild{})} \\
\multicolumn{7}{l}{\quad Panel B: product effects split at the switch \TcSwWild{}; product-by-source effects \TpRegWild{} (Panel A with them: \TaRegWild{})} \\
\multicolumn{7}{l}{Pairs bootstrap, Panel A baseline (823 of 999 draws retained): $\gamma$ $-$0.05 to 0.66, $\theta$ $-$0.12 to 0.71} \\
\multicolumn{7}{l}{Pairs bootstrap, Panel B first row (999 of 999 draws retained): $\gamma$ 0.00 to 0.20, $\theta$ 0.32 to 0.60} \\
\midrule
\multicolumn{7}{l}{\emph{Panel D. Values of entrants relative to the logit at the same price coefficient}} \\
\multicolumn{7}{l}{Panel A baseline: 0.32; pairs bootstrap median 0.33, 5th--95th percentiles 0.14--1.12} \\
\multicolumn{7}{l}{Panel B first row: \OrRatio{}; pairs bootstrap median \ObRatioMed{}, 5th--95th percentiles \ObRatioLo{}--\ObRatioHi{}} \\
\multicolumn{7}{l}{Panel B, shares on native token counts: \TcCRatio{}} \\
\multicolumn{7}{l}{Logit's ten largest entrants among the ten largest: Panel A 8, Panel B 7 (bootstrap median 7, 5th percentile 3)} \\
\bottomrule
\end{tabular}
}
\begin{minipage}{\textwidth}\scriptsize\emph{Notes:} Within-product regressions of $\ln(s_{jt}/s_{0t})$ on the price and its interactions with the product's log mean price and log mean share (centered at their sample means), with product and week effects, nine age bins, log speed and log latency; paid product-weeks. The regression uses a local linear approximation to the scaling $s_j^{\gamma}p_j^{-\theta}$ motivated by Theorem~\ref{thm:tail}, so $\gamma$ is the share interaction and $-\theta$ the price interaction, each divided by the mean coefficient $\bar h$, the semi-elasticity at the sample means of the moderators, which is reported in the first column; delta-method standard errors clustered by product in parentheses. Because the moderators are centered at geometric means, $\bar h$ describes a small, cheap product and is not comparable in level with the logit's $\alpha$. Where $\bar h$ is imprecise, as with Artificial Analysis prices and in the lagged-share row, the ratios are poorly determined and the bootstrap distributions of Panel~C are the better guide. The Wald statistic tests $\gamma=\theta=0$, the logit's restriction, with its asymptotic $p$-value. Panel~A uses Artificial Analysis list prices and varies the share moderator, the sample, the price of open-weight models, the dynamics (short-run coefficients with the lagged log share), the coverage and the use case. The row with dependent variable $\ln s_{jt}$ reproduces the baseline exactly because $\ln s_{0t}$ is common within a week and absorbed by the week effects; it is reported as a check. $^{a}$Truncating on current shares selects on the variable whose interaction identifies $\gamma$. Panel~B uses the prices OpenRouter lists (Appendix~\ref{app:orprices}). $^{b}$Each product-week is priced at the listed price of the OpenRouter variant with the most tokens; products listed in fewer than 80 percent of their weeks keep their Artificial Analysis price throughout. $^{c}$Paid proprietary products only, with the moderators centered within that sample; a proprietary model's listed price is its creator's price, so the entry of hosts plays no role. $^{d}$Until the platform's switch to provider-native token counts in the week of \TokSwitchDate{}, its rankings report counts normalized to a common tokenizer. The first row multiplies each product's shares before the switch by a conversion factor measured from the change in its spending per listed-price token at the switch, rescaling each week so that its inside share is unchanged; the second lets each product's effect differ before and after the switch (Appendix~\ref{app:data}). $^{e}$Product effects may differ across the four sources of the token data: the weekly panel (to 27 January 2025), daily tables (to 21 April 2025), weekly tables (to 11 May 2026) and the Data API. Panel~C: wild cluster bootstrap with Rademacher weights by product, imposing the restriction; pairs cluster bootstrap resampling products, re-estimating the tail coefficients and the price coefficient at the estimated $\sigma$; draws in which the mean coefficient $\bar h$ or the price coefficient is not positive, or $\gamma$ lies outside the numerical trimming interval $(-0.95,0.9)$, are discarded. This trimming interval is narrower than the theoretical domain $(-2,1)$; the reported bootstrap ranges are conditional on retaining those draws. With Artificial Analysis prices 18 percent are discarded; with listed prices none are discarded. Panel~D applies Theorem~\ref{thm:decomp} with $\Lambda=\Gamma(2+\gamma)\Gamma(1-\gamma)$ to every product-week of the \NEntrants{} entrants, with semi-elasticities from the power law $\bar h\,(\bar s_j/s_\ast)^{\gamma}(\bar p_j/p_\ast)^{-\theta}$ at the estimated coefficients and each value divided by $1-s_{jt}$; free products are assigned the semi-elasticity of a paid product at the tenth percentile of paid prices; ratios are to the logit value at the same (or each draw's) price coefficient. The tail-based values use the fitted semi-elasticities; $\alpha$, estimated with the same prices, enters only the logit benchmark.\end{minipage}
\end{table}

Table~\ref{tab:tail} reports the estimates. Panel~A uses the Artificial Analysis list prices of Section~\ref{sec:results}. In the baseline, $\gamma=\TvXi{}$ (\TvXiSE{}) and $\theta=\TvTheta{}$ (\TvThetaSE{}). Across the alternative moderators and samples, $\gamma$ lies between \TvXiMin{} and \TvXiMax{} and $\theta$ between \TvThMin{} and \TvThMax{}. Pricing open-weight models at the minimum price across hosts gives $\gamma=\HmXi{}$ (\HmXiSE{}) and $\theta=\HmTheta{}$ (\HmThetaSE{}); within programming traffic alone, $\gamma=\UcProgXi{}$ (\UcProgXiSE{}) and $\theta=\UcProgTheta{}$ (\UcProgThetaSE{}). Truncating every week to its fifty largest products gives $\gamma=\TfXi{}$ (\TfXiSE{}), but it selects products on their current shares, the variable whose interaction identifies $\gamma$.

These estimates rest on few price changes: with Artificial Analysis prices, \AaChanges{} changes on \AaProdChanging{} products identify the regression. Panel~B uses instead the prices OpenRouter lists, which more closely describe the platform's posted offers: for open-weight models the price of the cheapest host, to which the platform routes by default, and for proprietary models the creator's price including temporary launch discounts. We reconstruct them from \OrCaptures{} archived captures of the platform's model list (Appendix~\ref{app:orprices}). They change more often, and with the listed price of the variant that carries each product's traffic, \OrChanges{} changes on \OrProdChanging{} products identify the regression. The estimates are close to those of Panel~A in sign and more precise: $\gamma=\OrXi{}$ (\OrXiSE{}) and $\theta=\OrTheta{}$ (\OrThetaSE{}). The other constructions of the listed price in Panel~B give the same picture.

The additional variation in Panel~B has a cost. For an open-weight model the listed price is the cheapest host's price, which changes when hosts enter, exit or reprice, and Appendix~\ref{app:hostopen} shows that host entry also adds availability and throughput; that is why we do not use the number of hosts as an instrument. To the extent that the additional listed-price changes come from host entry, the steeper responses of cheap open-weight products, and with them $\theta$, may partly reflect availability rather than price. Two checks in Panel~B rule this out. Restricted to proprietary products, whose listed price is the creator's, the listed-price regression rests on \TpPropCh{} changes on \TpPropChProd{} products and gives $\gamma=\TpPropXi{}$ (\TpPropXiSE{}) and $\theta=\TpPropTheta{}$ (\TpPropThetaSE{}), a larger $\theta$ than in the full sample (wild cluster bootstrap $p=\TpPropWild{}$ with these fewer clusters). Controlling for the log number of hosts in the full sample gives $\gamma=\TpHostXi{}$ and $\theta=\TpHostTheta{}$ ($p=\TpHostWild{}$), and entrants are then worth \TpHostRatio{} of the logit value. Cheaper products are more price-sensitive per dollar among proprietary models as well; the pattern is not an artifact of host entry.

How firmly the data reject the logit depends on the price measure, because inference with few effective clusters is demanding. With Artificial Analysis prices, standard errors clustered by product reject $\gamma=\theta=0$ with $p=\InAsyP{}$, but a wild cluster bootstrap of the same test, which is more reliable with few effective clusters, gives $p=\InWildP{}$, and a pairs bootstrap over products puts $\gamma$ between \InXiLo{} and \InXiHi{} and $\theta$ between \InThetaLo{} and \InThetaHi{} at the 5th and 95th percentiles. With OpenRouter's listed prices the wild cluster bootstrap rejects the restriction ($p\OrWildPLt{}$), and across \ObDraws{} pairs-bootstrap draws $\gamma$ lies between \ObXiLo{} and \ObXiHi{} and $\theta$ between \ObThetaLo{} and \ObThetaHi{}. The rejection comes mainly from $\theta$. Cheaper products are more price-sensitive per dollar, and dearer products less, than the logit's common semi-elasticity allows. The platform's switch from normalized to provider-native token counts in July 2025 (Section~\ref{sec:data}) does not produce the result. With every week's shares put on native counts, using conversion factors measured at the switch, $\gamma=\TcCXi{}$ and $\theta=\TcCTheta{}$, and the wild cluster bootstrap still rejects ($p=\TcCWild{}$; \TcAAWild{} with Artificial Analysis prices). The rejection is less robust than the estimates to more demanding fixed effects, however. Letting each product's effect differ freely before and after the switch leaves the estimates almost unchanged ($\gamma=\TcSwXi{}$, $\theta=\TcSwTheta{}$) but raises the bootstrap $p$-value to \TcSwWild{}, and letting it differ across the four sources of the token data raises it to \TpRegWild{} (\TaRegWild{} with Artificial Analysis prices). Such effects absorb any shift the measured factors miss, but also the within-product price variation that spans the dates at which they split each product's history. Both sets of point estimates are far from strongly negative tail indices and from the constant-elasticity restriction $\theta=1$. The Artificial Analysis pairs-bootstrap interval includes mildly negative $\gamma$, so the evidence does not rule out every bounded-shock tail.

Theorem~\ref{thm:decomp} converts the estimates into values. Using the symmetric crowded-market benchmark of Theorem~\ref{thm:tail} as a welfare calibration gives $\Lambda=\Gamma(2+\gamma)\Gamma(1-\gamma)$, \TvLamTyp{} at the estimate of Panel~A against \TvLamFr{} for a product at the fringe. Applying it with each product-week's semi-elasticity, and assigning free products the semi-elasticity of a paid product at the tenth percentile of prices, entrants are worth \TvRatio{} of the logit value with Artificial Analysis prices. Free tiers carry only \FtAaFreeShare{} percent of that value, and assigning them the semi-elasticity at the 1st or the 25th percentile instead gives ratios of \FtAaOne{} and \FtAaTwentyFive{} (\FtOrOne{} and \FtOrTwentyFive{} with listed prices); the pairs bootstrap, which re-estimates the price coefficient of the logit and the tail coefficients on the same resampled products, puts the ratio between \InRatioLo{} and \InRatioHi{}, and long-run semi-elasticities from a specification with the lagged share ($\phi=\DyRho{}$) give \DyRatio{}. With OpenRouter's listed prices, whose price coefficient is \OrAlpha{} (\OrAlphaSE{}) at the main specification's $\sigma$ (and \AltOrAlpha{} when $\sigma$ is re-estimated, Section~\ref{sec:results}.\ref{sec:ident_evidence}), valuing entrants with the fitted semi-elasticities gives \OrRatio{} of their logit value at that coefficient, with a bootstrap range of \ObRatioLo{} to \ObRatioHi{} (median \ObRatioMed{}). The ranking stays close to the ranking by tokens: with listed prices the rank correlation with the logit's ranking is \OrSpear{}, \OrOverlap{} of the logit's ten largest entrants remain among the ten largest, and open-weight entrants hold \OrOpen{} percent of the value, though in some bootstrap draws the overlap falls to \ObOvLo{}. With listed prices the five largest entrants are \OrTopFive{}; with Artificial Analysis prices \TopFiveSwap{}. We treat the listed-price specification as the preferred estimate of the tail parameters, because it uses more price variation and prices closer to the platform's offers, while the demand system of Section~\ref{sec:results} keeps the Artificial Analysis prices, which are defined for every product-week.

The estimate $\gamma=\OrXi{}$ describes how the excess scale varies with share; $\theta=\OrTheta{}$ describes how it varies with the reference price. Neither is the common level of price sensitivity. Let $h_{jt}$ denote the fitted own-price semi-elasticity and let $s_\ast,p_\ast$ be the geometric reference means used to center the moderators. The regression estimates the local linear form
\[
h_{jt}\simeq \bar h\left[1+\gamma\ln(\bar s_j/s_\ast)-\theta\ln(\bar p_j/p_\ast)\right],
\]
and the valuation applies the corresponding power law, $h_{jt}=\bar h\,(\bar s_j/s_\ast)^{\gamma}(\bar p_j/p_\ast)^{-\theta}$, which coincides with the linear form at the reference point and is positive everywhere. Here $\bar h$ is the semi-elasticity at the reference point, reported in the first column of Table~\ref{tab:tail}, and is distinct from the logit's price coefficient $\alpha$. Each product-week is valued at $\Lambda(\gamma)\,q_{jt}/[h_{jt}(1-s_{jt})]$. For entrant product-weeks $\mathcal E$, the small-share valuation ratio is
\[
R\simeq\Lambda(\gamma)\alpha\,
\frac{\sum_{(j,t)\in\mathcal E}q_{jt}/h_{jt}}
     {\sum_{(j,t)\in\mathcal E}q_{jt}}.
\]
Three features of this calculation govern how the ratio should be read. First, the tail-based value does not use $\alpha$: it divides quantities by the fitted semi-elasticities, and $\alpha$ enters only the logit benchmark. ``At the same price coefficient'' therefore means only that the benchmark logit is estimated with the same prices. Second, at $\gamma=\OrXi{}$ the margin correction is small, $\Lambda\simeq1.07$, so the ratio is governed by the fitted semi-elasticities, chiefly through $\theta$. The reference point is a product with the geometric-mean share and price, small and cheap relative to the token-weighted entrant, so $\bar h$ exceeds $\alpha$ partly because of where the moderators are centered; the gap between $\bar h$ and $\alpha$ is not by itself a difference in levels. Without the interactions, the same regression with Artificial Analysis prices gives a price coefficient of \SlLevel{} (\SlLevelSE{}), close to $\alpha$ (Appendix~\ref{app:corners}). Third, posted prices span three orders of magnitude, so the schedule is extrapolated far from the reference point. The linear form that the regression estimates and the power law used for valuation agree near the reference point but diverge away from it: with $\theta=\OrTheta{}$, at about eleven times the reference price the linear form would reach zero, whereas the power law gives about 0.37 times the reference semi-elasticity. The values of the most expensive and the cheapest entrants therefore depend on a functional form that the regression identifies only locally. Appendix~\ref{app:attrib} attributes the ratio to its sources: rescaled so that their average, at the weights with which a single slope is identified, equals $\alpha$, the fitted semi-elasticities give \AtShape{} of the logit value, most of the move from one owing to $\theta$; the rest of the gap to \OrRatio{} comes from the level of the power-law schedule, whose average at those weights is about twice that of the linear form the regression estimates. About half of the departure from the logit is therefore the pattern across products itself and about half its extrapolation.

The calibration also treats the dollar scale of tastes as common among a product's buyers. Section~\ref{sec:identity}.\ref{sec:tailtheory} shows that heterogeneity in that scale among the occasions that choose a product raises $\Lambda$ above the homogeneous-scale constant. A positive $\theta$ is the cross-product pattern that sorting on price sensitivity would produce, and such sorting is unlikely to be complete within products. The random-coefficients specification with a log-normal price coefficient indicates the order of magnitude: its dispersion parameter of \LogPriceSigma{} (standard error \LogPriceSigmaSE{}) implies $\E[\alpha_i]\E[1/\alpha_i]=e^{\sigma^2}\approx2.7$ for a product whose buyers span the whole distribution, and that specification values entrants at \EntrantsLogPrice{} dollars, 0.88 of the main specification (Table~\ref{tab:robustness}). The tail-based ratios are therefore conditional on homogeneous dollar scales within products and understate value to the extent that this condition fails. Pairwise choices without prices provide complementary evidence on preference heterogeneity, with a different weighting of prompts (Appendix~\ref{app:arena}).

\subsection{Where the traffic of a departing product goes}\label{sec:exits}

The demand systems of Table~\ref{tab:valuation} differ in how sensitive each product is to its own price, and also in where its buyers go when it disappears. For a complete model exit, the fitted one-dimensional vertical model reallocates its buyers to the adjacent alternatives on the utility envelope; the logit reallocates traffic in proportion to surviving shares, including the outside option. The platform's menu changes often enough to observe this directly. We identify \ExEvents{} exits of products with at least 0.02 percent of a week's tokens whose traffic, summed over every OpenRouter identifier mapped to them, falls below 5 percent of that level for four weeks, all of them fully archived. Of these, \ExFreeEnd{} are the end of a model's free tier while its paid tier remains, and \ExConfirmed{} coincide with the removal of the variant from OpenRouter's model list. For every product that remains, we compare its log share in the week after the exit with the week before, controlling for event effects, the product's growth in the two preceding weeks and its age. The event effects absorb a common proportional gain; the remaining coefficients describe differential growth around the disappearance. The \ExFreeEnd{} free-tier discontinuations do not remove a model from the vertical choice set, which aggregates its tiers. Nor does a variant's confirmed removal establish that the entire model is unavailable. A comparable structural exit test therefore requires separate complete-model and tier-discontinuation samples.

\begin{table}[tbp]
\centering\caption{Where the traffic of a departing product goes}\label{tab:exits}\footnotesize
\resizebox{\textwidth}{!}{\begin{tabular}{lccccc}
\toprule
 & \multicolumn{2}{c}{Observed} & Random-coefficients & Four-neighbor & Placebo \\
Excess growth of & All events & Confirmed & logit & allocation & pseudo-exits \\
\midrule
The other tier of the same model & 0.26 (0.13) & 0.22 (0.13) & 0.07 & $-$0.03 & $-$0.12 (0.20) \\
Neighbors on the quality ladder & 0.12 (0.10) & 0.01 (0.09) & 0.00 & 0.52 & 0.04 (0.05) \\
Other models of the same creator & $-$0.04 (0.08) & 0.02 (0.10) & 0.00 & $-$0.01 & $-$0.01 (0.03) \\
\midrule
Exits (events) & 35 & 26 & 35 & 35 & 105 \\
Product-event observations & 5,319 & 4,248 & 5,319 & 5,319 & 14,964 \\
\bottomrule
\end{tabular}
}
\tabnote{Each column regresses the change in a remaining product's log share between the week before and the week after an exit on indicators for the groups shown, the absolute difference in the intelligence index, indicators for the same open-weight status and the same free or paid status, the product's log-share growth over the two preceding weeks, log age and event effects; weights are the square root of the product's share; standard errors clustered by event. An exit is a product with at least 0.02 percent of the week's tokens whose traffic, summed over every OpenRouter identifier mapped to it, falls below 5 percent of that level for four weeks, all of them fully archived. ``Confirmed'' keeps exits that coincide, within three weeks, with the removal of the variant from OpenRouter's model list. Neighbors are the two paid products above and the two below on the quality ladder in the week before. Random-coefficients logit: the same regression on the change in log shares the estimated model predicts when the departing product is removed. Four-neighbor allocation: the departing product's share spread evenly over these four neighbors. The allocation is a descriptive benchmark. Of the \ExEvents{} events, \ExFreeEnd{} end only a free tier while the paid tier survives; the vertical model aggregates tiers. The confirmed subset identifies variant removals, which need not be complete model exits. Placebo: products that did not leave, drawn at random among those with comparable shares, treated as if they had.}
\end{table}

Table~\ref{tab:exits} preserves the observed excess-growth estimates and two substitution calculations. The four-neighbor allocation column spreads a departing product's tokens evenly over two paid neighbors on each side of the quality ladder, yielding excess growth of \ExVertNb{}. The rule is illustrative, because the fitted vertical model's counterfactual uses adjacent envelope segments and taste cutoffs, and a surviving paid tier remains available when its free tier ends. Observed neighbor growth is \ExObsNb{} (\ExObsNbSE{}), or \ExConfNb{} (\ExConfNbSE{}) for confirmed variant removals, against \ExRCNb{} under the random-coefficients logit and \ExPlacNb{} (\ExPlacNbSE{}) at placebo dates. The other tier of the same model grows by \ExObsOwn{} (\ExObsOwnSE{}), against \ExRCOwn{} under the logit and \ExPlacOwn{} (\ExPlacOwnSE{}) at placebo dates. These patterns suggest stronger within-model substitution than in the fitted logit. Because \ExFreeEnd{} of the \ExEvents{} exits end only a free tier while the vertical model aggregates tiers, the table is descriptive evidence on within-model substitution and cannot test the vertical benchmark on its own.

\subsection{Price responses at the repricings}\label{sec:priceresp}

The event studies of Section~\ref{sec:results} give a second, cruder look at the same question. At each of the \NEventsEl{} repricings, with the proprietary cuts re-dated as in Section~\ref{sec:results}.\ref{sec:ident_evidence} and the two recorded proprietary increases that never appeared in the listed prices dropped, we compare the elasticity estimated by difference-in-differences with the elasticity each demand system implies for the same product in the week before the event. The measured medians are \ElMeasProp{} for proprietary models and \ElMeasOpen{} for open-weight models. The random-coefficients logit implies \ElRCProp{} and \ElRCOpen{}, less elastic than measured for proprietary models and about as elastic as measured for open-weight models; the vertical model implies \ElVertProp{} and \ElVertOpen{}. A product's neighbors in quality are near-perfect substitutes in the vertical model, so a price change of a few percent should move most of its traffic; at the products whose prices changed, traffic moved by about one and a half percent per percent at the proprietary cuts and by a fraction of a percent at the open-weight changes. Along the paths of Table~\ref{tab:valuation} the implied elasticities rise toward the measured medians, which are matched at points where entrants are worth between \RatioAtMatchProp{} (proprietary) and \RatioAtMatchOpen{} (open-weight) of the logit value (Figure~\ref{fig:path} in the appendix). A minimum-distance estimator that weights the events by their precision gives a similar valuation. Its minimum is at $\sigma=\MDSigma{}$, where entrants are worth \MDRatioHat{} of the logit value, and its 95 percent set runs from the main estimate to $\sigma=\MDCIHi{}$, where they are worth \MDRatioCIHi{} of it; its overidentification statistic is \MDJ{} on \MDDF{} degrees of freedom (Appendix~\ref{app:corners}), so no single point on the path fits all the events. The event estimates are noisy; the open-weight events are host-driven changes in the median price across hosts, dated by Artificial Analysis's weekly records, and the proprietary cuts disagree far more than sampling error allows. The fitted vertical model's elasticities are roughly three orders of magnitude larger than the measured medians. This is a substantial discrepancy for this specification, although the noise in the event estimates prevents treating it as a clean causal rejection. Both the median-matching range and the precision-weighted range overlap the tail-based interval with Artificial Analysis prices but lie above the interval with listed prices.

\subsection{What is identified}\label{sec:identified}

\begin{table}[tbp]
\centering\caption{The value of entrants relative to the logit: every approach}\label{tab:synthesis}\scriptsize
\resizebox{\textwidth}{!}{\begin{tabular}{llcc}
\toprule
Approach & What disciplines the slope or margin & Ratio to logit & Range \\
\midrule
\multicolumn{4}{l}{\emph{Panel A. Logit family}} \\
Random-coefficients logit, quality (main) & within-product price changes & 1.00 & --- \\
Random coefficients on quality, open weights and speed & within-product price changes & 0.97 & --- \\
Nested logit ($\rho=\NestedRho{}$) & within-product price changes & 1.16 & --- \\
Log-normal price coefficient & within-product price changes, heterogeneous $\alpha_i$ & 0.88 & --- \\
\midrule
\multicolumn{4}{l}{\emph{Panel B. Price responses at the \NEventsEl{} repricing events (path toward pure characteristics)}} \\
Median event elasticities matched & difference-in-differences elasticities & --- & \RatioAtMatchProp{}--\RatioAtMatchOpen{} \\
Precision-weighted minimum distance & difference-in-differences elasticities & \MDRatioHat{} & \MDRatioCIHi{}--1.00 \\
\midrule
\multicolumn{4}{l}{\emph{Panel C. Slope models with the curvature bounds of Proposition~\ref{prop:bounds}}} \\
Logit slopes & main specification's elasticities & --- & 0.52--1.04 \\
Constant elasticity by ownership & within-product log-price regressions & --- & 0.40--0.79 \\
Constant elasticity by price tercile & within-product log-price regressions & --- & 0.35--0.69 \\
\midrule
\multicolumn{4}{l}{\emph{Panel D. Tail of tastes (Theorem~\ref{thm:decomp} with the crowded-market $\Lambda$)}} \\
Artificial Analysis prices & price interactions with share and price & \TvRatio{} & \InRatioLo{}--\InRatioHi{} \\
Artificial Analysis prices, long run (lagged share) & price interactions with share and price & \DyRatio{} & --- \\
OpenRouter listed prices & price interactions with share and price & \OrRatio{} & \ObRatioLo{}--\ObRatioHi{} \\
\midrule
\multicolumn{4}{l}{\emph{Panel E. Pure characteristics benchmark}} \\
Vertical model (normal; log-normal tastes) & exact share inversion, within-product price changes & 0.012 & 0.012--0.017 \\
\bottomrule
\end{tabular}
}
\tabnote{Every entry is computed from estimates reported elsewhere in the paper; no new estimation is involved. Ratios are entrants' summed lifetime values divided by the value under the main random-coefficients logit (\EntrantsCSLifetime{} dollars), except in Panel~D, where the benchmark is the logit at the price coefficient estimated with the same prices. Ranges are: for the path, the values at which the median measured elasticities of open-weight and proprietary events are matched; for minimum distance, the 95 percent set for $\sigma$ (whose grid starts at the estimate); for the slope models, the lower and upper bounds of Proposition~\ref{prop:bounds}; for the tail rows, 5th--95th percentiles of the pairs bootstrap. Sources: Tables~\ref{tab:valuation}, \ref{tab:robustness}, \ref{tab:bounds} and \ref{tab:tail}, Section~\ref{sec:valuation}.\ref{sec:priceresp} and Appendix~\ref{app:corners}.}
\end{table}

Table~\ref{tab:synthesis} collects the value of entrants relative to the logit benchmark from every approach in the paper. Leaving aside the vertical benchmark, the point estimates of the approaches disciplined by price variation run from about a quarter of the logit value to slightly above it, and four conclusions follow. First, the fitted vertical benchmark implies price responses far steeper than those measured at repricings. Its shared taste coefficient lies outside the tail theorem and the pooled exits cannot test it directly, so the evidence against it comes from the repricings. Second, OpenRouter's listed prices reject the logit's restriction $\gamma=\theta=0$, chiefly because cheaper products are more price-sensitive per dollar, and the pattern holds among proprietary products alone. With Artificial Analysis prices the estimates point the same way but the wild cluster bootstrap rejects only at the 10 percent level, and with listed prices the rejection does not survive product effects that shift freely at the reporting changes (Section~\ref{sec:valuation}.\ref{sec:tail}). Third, valuing entrants with the fitted semi-elasticities gives \OrRatio{} of the logit benchmark with listed prices (5th--95th percentile bootstrap range \ObRatioLo{}--\ObRatioHi{}) and \TvRatio{} with Artificial Analysis prices, whose range of \InRatioLo{}--\InRatioHi{} includes one. These figures rest on the price-identification assumptions, the crowded-market calibration, a common dollar scale within products and the extrapolation of the fitted schedule, which accounts for about half of the departure from the logit (Appendix~\ref{app:attrib}). The fits to the repricing events and the log-normal price coefficient give between \RatioAtMatchProp{} and 0.88 (\MDRatioHat{} at the minimum-distance fit). We read the two sets of numbers as the ends of one correction. The tail-based value attributes the greater price sensitivity of cheaper products entirely to sorting of price-sensitive users across products, with all of a product's buyers sharing one dollar scale, and so marks the tight end: by Theorem~\ref{thm:tail}(iii) and the argument that follows it, heterogeneity in the dollar scale among a product's buyers multiplies $\Lambda_j$ by a factor of at least one in the concentrating-threshold limit. The logit-family fits keep a single price coefficient, common or log-normally distributed, and match the same responses through dispersion in tastes. A product's buyers then sit at different distances from switching and the inframarginal ones keep more surplus, which makes these fits the loose end. Every point estimate in Panels~B and~D, and the log-normal coefficient, lies below the logit benchmark, and together they put the correction between about a quarter and nine-tenths of the logit value, although neither end is a formal bound. Fourth, entrant rankings stay close to token rankings, even though the overlap among leading entrants varies across bootstrap draws. Usage therefore shows which products matter most in this market, while the price response and the distribution of winning margins are what turn it into welfare.

\section{What the Market Shows}\label{sec:facts}\label{sec:welfare}

Section~\ref{sec:valuation} establishes what the demand estimates can and cannot say about the value of entry. This section reports the facts about the market that survive, stating for each whether it is a fact about quantities or about value, and if about value, under which estimates.

\subsection{Which entrants mattered}

Ten of the \NEntrants{} entrants carry \IdTopTenTok{} percent of entrants' tokens, and under every slope model in Table~\ref{tab:bounds} the ten most valuable entrants hold between \BdTypeTopTen{} and \BdLogitTopTen{} percent of entrants' value; the median entrant is worth \EntrantCSMedianFirstThirteen{} dollars in its first quarter at the main estimate. Panel~A of Table~\ref{tab:top_compare} lists the ten largest entrants by tokens: \TopModel{}, DeepSeek's low-priced model, previewed in April 2026 and released in final form on 31 July 2026, its successor V4.1 Flash, Tencent's Hy3, Xiaomi's MiMo V2.5, Z.ai's GLM 5.3 Flash and GLM 5.2, OpenAI's GPT-5.6 Luna, NVIDIA's Nemotron 3 Ultra, MiniMax M3 and DeepSeek V4 Pro, all but two at less than a dollar per million tokens, against eight to twenty dollars for the frontier models of 2026. Open-weight models are \OpenEntrants{} of the \NEntrants{} entrants and carry \IdOpenShareTok{} percent of entrants' tokens and \OpenShareSpend{} percent of their spending. In earlier years the same kind of model carried the traffic: Gemini 2.5 Flash, Gemini 3 Flash and Grok Code Fast 1.

Measured in tokens, the platform's users chose near-frontier quality at a fraction of the frontier price, and with the tail of tastes estimated (Section~\ref{sec:valuation}.\ref{sec:tail}) those choices also account for most of the value of entry: the ranking of entrants by value is close to their ranking by tokens. With listed prices, \OrOverlap{} of the ten largest entrants by tokens remain among the ten most valuable (\ObOvMed{} at the median bootstrap draw and \ObOvLo{} at the 5th percentile), and open-weight entrants hold \OrOpen{} percent of the value. With Artificial Analysis prices the corresponding figures are \TvOverlap{} and \TvOpen{} percent, the latter between \InOpenLo{} and \InOpenHi{} percent across the bootstrap draws. Under the tail specification, each of their tokens is worth less than the logit says, because the high-volume cheap models appear more price-sensitive than the logit allows; Section~\ref{sec:valuation}.\ref{sec:identified} sets out the conditions under which that conclusion holds. The corners of Table~\ref{tab:bounds} show what is at stake: with a constant elasticity by ownership, five of Anthropic's Claude Opus and Sonnet models, priced at six to eleven dollars per million tokens and ranked between 13th and 31st under the logit, would enter the top ten, and with the pure characteristics model the frontier models would lead by a wide margin. The price-response evidence is inconsistent with the constant-elasticity restriction and with the very steep slopes of this vertical benchmark.

\subsection{How quickly value decays}

\FigLifecycle

Figure~\ref{fig:lifecycle} plots the weekly value of entrants against weeks since entry. The mean contribution peaks in the second week, holds for about six weeks and then decays. Regressing the log of an entrant's weekly contribution, as a share of that week's total, on its age with product effects gives a decay rate of \DecayLambda{} per week, a half-life of \DecayHalfLife{} weeks. The half-life refers to the entrant's share of total weekly welfare contributions, which in the logit approximation tracks its share of traffic as newer models arrive. The value of the menu therefore comes from recent entry. Define the flow value of entry $F_t(h)$ as the surplus that would be lost in week $t$ if every model that entered in the preceding $h$ weeks disappeared. Averaged over the last quarter of the sample, models less than a quarter old account for \FlowThirteenShare{} percent of the value of the menu and models less than a year old for \FlowFiftyTwoShare{} percent. The vertical model, which values products by their distance from neighbors, puts the half-life at \VNHalfLife{} weeks and the share of models less than a year old at \VNFlowFiftyTwo{} percent. Lifetime contributions are truncated at the end of the sample for the entrants of 2026; extrapolating each at the estimated decay gives \SteadyStateSum{} dollars for all entrants, twice the within-sample sum, with a rank correlation of \SteadyRankCorr{}.

\subsection{Incumbents barely respond}

The values hold rivals' prices fixed. Entry of a cheap model may lead incumbents to cut prices, a channel that \citet{Petrin2002} found to be a large part of the minivan's value. Appendix~\ref{app:inc} shows that it is small here. In the eight weeks after the four weeks in which the ten largest entrants arrived, incumbents' posted prices fell by \IncRegAbs{} log points relative to other weeks (standard error \IncRegSE{}), a fall that is marginal against a placebo distribution and absent across the \IncEventsShare{} entry weeks of all \IncEntrantsShare{} entrants that reached two percent of the market (\IncRegShare{}, standard error \IncRegSEShare{}). The value of the net cuts that did occur was \IncRatioPct{} percent of the ten largest entrants' own surplus over the same weeks. The static Bertrand model that would generate a price response is rejected by the data (Appendix~\ref{app:supply}): list prices are set for a market far larger than the platform.

\FloatBarrier
\subsection{Who benefits: demand and welfare by use case}\label{sec:bytype}

The marketplace classifies a sample of prompts by use case and publishes weekly tokens by model within each category, micro data on who routes to what of the kind \citet{Petrin2002} used to discipline heterogeneity. We estimate the main specification separately within each of the five largest use cases, treating each category-week as a market with its own shares. The category data are a scaled-up sample of prompts, the classification is the platform's and cannot be audited, the datasets cover the fifty largest models per week, and they begin in April 2025. Characteristics, prices and the crosswalk are the same as in the main sample. The estimates describe heterogeneity within the platform's classified token traffic.

\begin{table}[t]\centering\caption{Demand and welfare by use case}\label{tab:bytype}\footnotesize
\setlength{\tabcolsep}{1.9pt}\begin{tabular}{@{}lrrrrrr>{\raggedright\arraybackslash}p{3.3cm}@{}}\toprule
Use case & $\alpha$ & $\sigma$ & WTP (\$) & Elasticity & CS/M tok. (\$) & Entrants (\$ bn) & Largest entrants \\ \midrule
Programming & 0.214 (0.080) & 2.31 & 1.96 & $-$0.21 & 15.46 & 4.68 & MiMo-V2.5; DeepSeek V4.1 Flash (Max); Nemotron 3 Ultra 550B A55B (Reasoning) \\
Roleplay & 0.470 (0.155) & 1.01 & 0.28 & $-$0.29 & 2.04 & 0.34 & DeepSeek V4 Flash 0731 (Max); DeepSeek V3.2 (Non-reasoning); DeepSeek V4 Pro 0813 (Max) \\
Technology & 0.122 (0.050) & 1.09 & 6.24 & $-$0.10 & 12.16 & 3.21 & DeepSeek V4 Flash 0731 (Max); Hy3; DeepSeek V4.1 Flash (Max) \\
Science & 0.338 (0.129) & 1.05 & 2.35 & $-$0.28 & 4.52 & 0.53 & DeepSeek V4 Flash 0731 (Max); GLM-5.3-Flash; Hy3 \\
Translation & 0.289 (0.116) & 0.64 & 1.53 & $-$0.17 & 2.46 & 0.04 & DeepSeek V4 Flash 0731 (Max); GPT-5.6 Luna (Max); gpt-oss-120b (High) \\
\bottomrule\end{tabular}
\begin{minipage}{\textwidth}\footnotesize\emph{Notes:} Each row estimates the main specification (product and week effects, random coefficient on the intelligence index, posted price predetermined) on the weekly token shares within the use-case category, from the Data API's sampled classification of prompts (April 2025 to October 2026, top fifty models per week; the remainder is in the outside option). Standard errors in parentheses. WTP is the willingness to pay for ten index points, in dollars per million tokens: the second-stage index coefficient divided by $\alpha$. $\sigma$ is the standard deviation of the taste for ten index points. Elasticity is the median own-price elasticity across paid product-weeks. CS/M tok.\ is consumer surplus per million tokens in the last sample week. Entrants is the sum of entrants' lifetime contributions within the category, in billions of dollars.\end{minipage}
\end{table}

Table~\ref{tab:bytype} reports the results. The use cases differ in the way the heterogeneity in the pooled model suggests, and more sharply. Programming traffic, the largest category, has the most dispersed taste for quality (a standard deviation of \SigmaIndexProgramming{} per ten index points), a moderate price coefficient (\AlphaProgramming{}), and the highest surplus per token (\CSLastProgramming{} dollars per million in the last week, against \CSLastTechnology{} for technology). Among the platform's users, coding agents are those for whom the estimated value of model quality is largest and least uniform. Technology and science traffic value measured quality most in dollar terms (willingness to pay of \WTPTechnology{} and \WTPScience{} dollars per million tokens for ten index points) with price coefficients of \AlphaTechnology{} and \AlphaScience{}, respectively; technology is the least price-sensitive category. Role-play traffic is the most price-sensitive category (\AlphaRoleplay{}, a median elasticity of \ElastRoleplay{}), with almost no willingness to pay for benchmark quality (\WTPRoleplay{} dollars for ten index points) and a surplus per token about one-eighth of programming's, and translation lies in between. The same data can also serve as micro moments in a single demand system with typed agents \citep{BLP2004,ConlonGortmaker2025}. Appendix~\ref{app:micro} reports that estimation: it matches the five quality moments and leaves the price coefficient unchanged, but the type-specific shifts in the taste for quality are too imprecise to distinguish the types from one another, so we rely on the separate estimates.

Two implications follow. First, the welfare created by entry is concentrated where the taste for quality is. Programming traffic accounts for \CSTotalProgramming{} dollars of surplus over the category sample and \EntrantsProgrammingShare{} percent of entrants' contributions across the five categories, above its share of tokens; its price coefficient is lower than that of every use case except technology, so each of its tokens converts into more dollars. Within each use case, Proposition~\ref{prop:logit} applies again: an entrant's value is approximately its tokens in that use case divided by that use case's price coefficient. Each use case ranks entrants approximately by its own token volumes, which can differ across use cases. The cheap near-frontier models at the top of Table~\ref{tab:top_compare} owe the size of their contribution to programming traffic, which routes most of the tokens. Under the logit's slopes their kind of model leads in every use case: the last column of Table~\ref{tab:bytype} shows that the largest entrants within role-play, technology, science and translation are the same cheap near-frontier models, and the higher-priced GPT-5.6 Luna appears among the top three in translation. Second, the heterogeneity indicates the direction for extrapolating beyond the platform. Extrapolation to enterprise or consumer-chat populations would require their use-case weights and evidence that the within-category demand estimates transfer. Moreover, programming's weight rises substantially during our sample. Appendix~\ref{app:micro} uses the observed weekly weights, and the alternative aggregate mix in Appendix~\ref{app:more} reweights estimated values; neither holds use-case composition fixed while re-estimating pooled demand.

\subsection{The unit of demand}

Because a logit-family model values entrants by their quantities, the unit in which quantity is counted carries the ranking with it. Our unit is the token, whereas requests would weight models that answer in few tokens more heavily and tasks, tokens divided by the tokens a model uses per task, would weight efficient models more heavily; reasoning models use a median of \UnTPTReas{} thousand tokens per task on Artificial Analysis's evaluations against \UnTPTNon{} thousand for other models. Table~\ref{tab:units} compares the three units over the archived weeks, the only weeks in which requests are reported. Models with measured tokens per task carry \UnCover{} percent of sample tokens; the rest use the median within reasoning-status and quality groups. The task rankings therefore include imputation. The rank correlation of entrants' quantities with their tokens is \UnTaskSpear{} for tasks and \UnReqSpear{} for requests, and \UnTaskOverlap{} and \UnReqOverlap{} of the ten largest entrants by tokens remain among the ten largest. Without imputation, among the \UnObsN{} entrants whose tokens per task are measured, which carry \UnObsShare{} percent of entrants' tokens in the archived weeks, the rank correlation of tasks with tokens is \UnObsSpear{} and \UnObsOverlap{} of their ten largest by tokens are among their ten largest by tasks. Reasoning models carry \UnReasTok{} percent of entrants' tokens, \UnReasTask{} percent of their tasks and \UnReasReq{} percent of their requests. A logit estimated in task units, with the price per task, gives a price coefficient of \UnAlphaTask{} (\UnAlphaTaskSE{}) per dollar per task. Which unit is right is a question about what users choose, a request or an amount of work, that the demand system cannot answer; the choice moves individual entrants' ranks and the reasoning models' share of value by a factor of two, while in every unit Google's Flash models are among the three largest entrants of the archived period.

\begin{table}[t]
\centering\caption{Entrants ranked by three units of demand}\label{tab:units}\footnotesize
\begin{tabular}{@{}lrrr>{\raggedright\arraybackslash}p{5.2cm}@{}}
\toprule
Unit & Rank corr. & Top 10 in common & Reasoning (\%) & Largest three \\
\midrule
Tokens & 1.00 & 10 & 35 & Grok Code Fast 1; Gemini 2.5 Flash (Non-reasoning); DeepSeek V3.2 (Non-reasoning) \\
Tasks & 0.97 & 5 & 28 & DeepSeek V3 0324; Gemini 2.0 Flash (Feb '25); Gemini 2.5 Flash-Lite (Non-reasoning) \\
Tasks, measured$^{a}$ & 0.87 & 8 & 59 & DeepSeek V3 0324; Gemini 2.5 Pro; GPT-5 mini (High) \\
Requests & 0.90 & 5 & 15 & Gemini 2.0 Flash (Feb '25); Gemini 2.5 Flash (Non-reasoning); Gemini 2.5 Flash-Lite (Non-reasoning) \\
\bottomrule
\end{tabular}

\tabnote{Lifetime quantities of the \UnN{} entrants observed in the \UnWeeks{} archived weeks (requests are not reported in the Data API weeks). Tasks are tokens divided by the model's tokens per task, Artificial Analysis's cost of running its intelligence index per task divided by the model's blended price; models without that field (\UnCover{} percent of tokens have it) are assigned the median of models with the same reasoning status and index tercile. Under the small-conditional-share approximation, logit-family removal values are proportional to quantities in the unit used for estimation. The tasks row includes imputed tokens per task. $^{a}$Only the \UnObsN{} entrants with a measured field, which carry \UnObsShare{} percent of entrants' tokens in these weeks; the rank correlation and the top-ten overlap are against these entrants' own token ranking, and the reasoning share is of their tasks.}
\end{table}

\subsection{Levels}

At the main estimate, surplus on the platform was \CSTotalSample{} dollars over the sample and \CSTotalLastWeek{} dollars in the last week, against spending on paid tokens of \SpendLastWeek{} dollars that week, a ratio of \CSoverSpendLastWeek{}. These levels compound every uncertainty in the paper. They scale with $1/\alpha$; they fall by a factor of up to three under the substitution patterns that the event elasticities favor; they depend on the size of the outside option and on the convention for blending input and output prices, which alone moves them by \BlendScalePct{} percent (Appendix~\ref{sec:robust}); \CSShareApiWeeks{} percent of the total accrues in the \NApiWeeks{} weeks observed through the Data API, when the platform's weekly volume grew from about \ORVolumeMayTwentySixT{} to \ORVolumeOctT{} trillion tokens; and they are for one platform, whose traffic is dominated by coding agents. The sampling interval for entrants' lifetime value alone runs from \EntrantsCSCI{} dollars. For these reasons the rest of the paper works with ratios and rankings, which do not depend on the dollar scale.

\section{Implications for Measurement}\label{sec:measurement}

The results bear on three measurement practices.

\textit{New goods in price indices.} The CES correction for new varieties \citep{Feenstra1994,Broda2006,Redding2020} computes the gain from entry from the expenditure share of new varieties and one elasticity of substitution, and is often contrasted with demand-system approaches that use characteristics to say which varieties are close substitutes \citep{Hausman1997,Nevo2003,Petrin2002}. Corollary~\ref{cor:index} places both in one family. When the corollary's overlap condition holds, the first-order gain is the sum of expenditure shares divided by own-price elasticity magnitudes, multiplied by $\Lambda$; CES fixes $\Lambda$ at $\eta/(\eta-1)$ and every elasticity at $\eta$, while the small-share logit has $\Lambda\simeq1$ and elasticities proportional to price. Without that condition, the sum measures individual removal contributions rather than the joint value of the entrants. Neither the characteristics nor the random coefficients of a logit-family demand system enter except through these two objects. Under the logit estimates the CES version would be unavailable: the token-weighted own-price elasticity is \ElastWeighted{}, and only \ShareElasticAboveOne{} percent of paid product-weeks have an implied elasticity above one. The general version is available, and the steeper own-price responses of Section~\ref{sec:valuation}.\ref{sec:tail} change the picture. Per dollar spent on entrants, the gain from their availability is \GainLogit{} dollars under the logit and \GainOr{} dollars with the tail estimated from listed prices (between \GainOrLo{} and \GainOrHi{} across the pairs bootstrap of Table~\ref{tab:tail}, Panel~B); with Artificial Analysis prices, whose estimates are less precise, it is \TvGain{} dollars (between \GainPairsLo{} and \GainPairsHi{}). Because the gain per dollar is at least the spending-weighted mean of $\Lambda_j/|\epsilon_{jj}|$ over paid entrants, and $\Lambda\simeq1.07$ at the listed-price estimates, a gain below one implies that the spending-weighted harmonic mean of entrants' own-price elasticities exceeds one in magnitude. Whether a CES-type correction is even available thus depends on which estimates of own-price responses are used. For an agency valuing new digital products, the most useful measurements are therefore the own-price responses of new goods, how they vary with share and price across products, and the expenditure shares.

\textit{The value of individual AI models.} Revealed-preference values of language models are now being computed from marketplace data \citep{Wang2026Deflation}, and decompositions of the growth of consumer surplus into the contributions of entry and price follow. For individual removal values, a common price coefficient and small conditional shares imply approximate proportionality to tokens. This need not describe a sequential or joint decomposition of aggregate surplus growth. Under that approximation, a model's removal value is its volume divided by the price coefficient; the estimates of Section~\ref{sec:valuation}.\ref{sec:tail} suggest that the ranking by volume is roughly right in this market, but that the value of each unit of volume may be overstated for the cheap high-volume models: by a factor of about three to four at the tail-based point estimates and of roughly two to seven across the listed-price bootstrap, though by much less under the other approaches in Table~\ref{tab:synthesis}.

\textit{Aggregate AI output.} Estimates of the size and growth of AI production \citep{KorinekMcKelvey2026} and quality-adjusted price indices for inference \citep{Zhu2026PriceIndex,Gundlach2025PriceProgress} need a deflator. The demand system's per-token value of the whole menu is not one. Under the usual market-size convention it is driven by the coverage of the matched sample (Section~\ref{sec:data}), and in the logit family the value of the menu grows with tokens at a nearly constant rate per token. Hedonic indices built from posted prices and benchmark scores measure quality-adjusted price changes; a cost-of-living interpretation requires additional assumptions about preferences and new goods. Our removal values measure the consumer surplus from the availability of products, which is distinct from providers' revenue, from value added and from AI's contribution to GDP.

\section{Conclusion}\label{sec:conclusion}

The value of a new good is its spending divided by its own-price elasticity, multiplied by a factor that depends on the tail of the distribution of tastes. In markets with many products the tail index also determines how price sensitivity and the value of a unit of quantity vary with a product's market share, and the dollar scale of tastes determines how they vary with its price. The demand systems used to value new goods fix these objects by assumption. With a common price coefficient and small conditional shares, logit-family removal values are approximately proportional to quantity. In the fitted vertical benchmark, quality neighbors instead bound interior products' winning margins and imply steep demand, and the CES correction uses a Pareto conditional excess law with an elasticity above one. On \NEntrants{} new language models, these assumptions change the sum of entrants' individual removal values by two orders of magnitude and change which entrants rank highest.

The price-response estimates reject the constant-elasticity restriction and, when prices are measured as OpenRouter lists them, the logit's common semi-elasticity, also among proprietary products alone, although not once each product's effect may shift freely where the platform changed how it reported tokens. The fitted vertical model implies responses much larger than the event estimates. Those estimates are noisy, and the exits we observe mix tier discontinuations with model exits, so neither settles the comparison on its own. The estimated tail is close to exponential, and the main departure from the logit is that cheaper products are more price-sensitive per dollar. Valued with the fitted semi-elasticities of the listed-price specification, entrants' token-weighted removal values are \OrRatio{} of their logit value (5th--95th percentile bootstrap range \ObRatioLo{}--\ObRatioHi{}), and Artificial Analysis prices give \TvRatio{}, with a wider range of \InRatioLo{}--\InRatioHi{}. Logit-family models fitted to the same price responses, with a common or log-normally distributed price coefficient, give \RatioAtMatchProp{} to 0.88. The two sets of estimates differ in where heterogeneity in price sensitivity sits, entirely across products or partly among each product's buyers, which raises the margin factor $\Lambda$ (Theorem~\ref{thm:tail}(iii)), and between them they put entrants at about a quarter to nine-tenths of their logit value. Entrant rankings stay close to token rankings, so usage helps identify which products matter most, while price sensitivity and winning margins determine how much welfare they create. Value is concentrated in a few entrants, whose share of weekly contributions halves within about \DecayHalfLife{} weeks, and incumbents' prices change little after entry.

\textit{Scope and limitations.} Several conditions qualify these conclusions. First, the estimand is token-weighted demand on one marketplace whose traffic is dominated by developers and coding agents, so the values do not extend directly to person-level welfare or to the inference market as a whole. Second, the price coefficient is identified from a small number of proprietary repricings under the predetermined-price assumption. A wild cluster bootstrap puts it between \AlphaWildInvLo{} and \AlphaWildInvHi{}, no single product moves it by much, and the recorded changes that carry most of its variation are correctly dated, but the treatment of product-specific ramp-ups alone moves every dollar figure by a factor of about 2.4. Of the six announced cuts that Artificial Analysis's records suggest, only four can be dated from the creators' announcements and the platform's listed prices, and those four disagree far more than sampling error allows. Third, the tail-based valuations rest on a calibration of $\Lambda$, on a common dollar scale among each product's buyers and on an extrapolation of the fitted semi-elasticity schedule across three orders of magnitude in price. Fourth, the quantity data have two breaks: the platform's switch to provider-native token counts in July 2025, which measured conversion factors correct without changing the estimates, and the Data API's top-fifty coverage in the final \NApiWeeks{} weeks, in which \CSShareApiWeeks{} percent of total surplus accrues. Fifth, the exit evidence mixes tier discontinuations with model exits and is descriptive. Finally, all values hold rivals' prices fixed.

The decomposition suggests what to measure when valuing new goods in other markets: expenditure shares, own-price responses, and how those responses vary with share and price across products. In this market the test became much sharper when prices were measured as the platform lists them, although part of that additional variation comes from changes in the cheapest host's price. Frequent price variation that is plausibly exogenous, such as the time-of-day discounts some creators offer, would sharpen it further, and data on which applications send traffic to which models, which the platform does not archive, would show the unit in which choices are made. The panel of prices, characteristics and quantities assembled here can be kept current through the platform's data interface.

\clearpage
\bibliography{references}

\clearpage
\appendix
\renewcommand{\thesubsection}{\thesection.\arabic{subsection}}
\section{Data}\label{app:data}

\subsection{Reconstructing the OpenRouter panel from archived pages}

OpenRouter's rankings page is a server-rendered React application. The HTML that the Internet Archive stores for each capture contains, in addition to the rendered table, the serialized data payload from which the page is drawn. We parse the payload rather than the table, because the payload contains every model with traffic, typically 250 to 400 variants per week, while the table shows only the top entries. Four generations of the page exist in the archive.
\begin{enumerate}[nosep]
\item November 2023 to January 2024: the payload contains the current week's table only.
\item February 2024 to January 2025: the payload contains a complete weekly panel of tokens, requests and dollar volume for every model, covering the preceding 45 to 88 weeks. Successive captures overlap, and overlapping captures report identical figures for completed weeks; we use the first capture that reports a completed week. This generation gives the panel from May 2023.
\item February 2025 to May 2026: the payload contains the trailing-window totals for every model variant (free, standard, thinking) and, from May 2025, the 52-week series for the ten largest models. Whether the window is a day, a week or a month depends on the view that was active when the capture was made. We classify it by comparing the five largest models' table totals with their chart values for the last completed week; a ratio near one indicates a weekly window and a ratio near one-seventh a daily one. Token counts are normalized to a common tokenizer until mid-July 2025 and provider-native from the week of \TokSwitchDate{} (see below).
\item From mid-May 2026 the page loads its data after rendering and the captures contain no usage data. The archived panel therefore ends with the week of 11 May 2026.
\end{enumerate}
\textit{Changes of source.} The weekly series comes from four sources: the weekly panel of the second generation up to the week of 27 January 2025; daily tables scaled to weeks from 3 February 2025; weekly tables from 28 April 2025; and the Data API from 18 May 2026. A change of source could shift individual products' measured shares, which product fixed effects do not absorb. Three checks bound the consequence for the price coefficient, estimated by the regression of the mean utilities on price at the estimated $\sigma$ (\AlphaRegBase{}). Product effects that differ before and after 3 February 2025 give \AlphaProdTok{} (\AlphaProdTokSE{}); product effects that differ across all four sources give \AlphaProdRegime{} (\AlphaProdRegimeSE{}); and dropping the eight weeks on either side of 3 February 2025 gives \AlphaDropBreak{} (\AlphaDropBreakSE{}). The cross-product standard deviation of the change in a product's residual log share over the four weeks after a date, against the four weeks before, is \ShiftBreakSD{} at 3 February 2025, against a median of \ShiftMedianSD{} over all weeks (the \ShiftBreakPct{} percentile).

\textit{Token counting.} OpenRouter bills each request in the serving provider's native tokens, but for most of the sample its rankings report token counts normalized to a common tokenizer. The dollar volume in the payload tells the two apart. For a paid product-week, the ratio of spending to the value of the reported prompt and completion tokens at the product's input and output list prices equals the ratio of native to reported tokens times the ratio of the effective to the list price. In every month of 2024 with data the ratio is between 0.97 and 1.02 for GPT-4, GPT-4 Turbo and GPT-3.5 Turbo, which use the GPT-4 tokenizer; for Claude 3 Haiku, Sonnet and Opus and for Mistral's models it is above one, mostly between 1.05 and 1.25, until July 2025, and close to one for most of them afterwards. Across products, we compare the median log ratio over the five weeks after each date with that over the five weeks before it, skipping the week before. The median fall is between 0.10 and 0.15 for the four dates whose windows straddle mid-July 2025 (\TokSwitchMed{} for the week of \TokSwitchDate{}) and at most 0.03 at every other date, of \TokNDates{} in all; it is \TokOtherMed{} at the median date and \TokFebMed{} at the change of source on 3 February 2025. We read this as the switch from normalized to native counts, complete by the week of \TokSwitchDate{}. It occurs within a single source, the weekly tables, so the checks of the previous paragraph do not address it. Because tokenizers differ across models, the switch moves products' measured shares by different amounts.

We measure each product's conversion factor as the fall in its log ratio across the switch, comparing medians over six weeks on each side and skipping the week before. \TokNPrecise{} estimates are precise, with at least three weeks on each side, no change in the list price within the window and a standard error below 0.15. Their median is \TokMedPrecise{} (interquartile range \TokIQRLo{} to \TokIQRHi{}). They are largest for models that can reason before answering (0.64 for o1, 0.70 for o4-mini, 0.37 to 0.56 for Claude 3.7 Sonnet and the Claude 4 models), consistent with normalized counts that omit hidden reasoning tokens; among the other models they are 0.21 to 0.26 for the Claude 3 generation, with medians of \TokFacMist{} for Mistral's models, \TokFacGoog{} for Google's, \TokFacOAI{} for OpenAI's and \TokFacCoh{} for Cohere's. A free tier takes the factor of its paid product. Other products take the median of the precise estimates for their creator and reasoning class, or failing that for their creator, or over all products; products with their own or their paid tier's estimate carry \TokShareOwn{} percent of the tokens before the switch. Because requests do not depend on the tokenizer, a product's tokens per request should rise across the switch by its factor, and its dollars per request should not. Regressing the change in each across the switch (medians over three weeks on each side) on the product's own factor, weighting by the square root of its dollar volume, gives slopes of \TokReqSlope{} (\TokReqSlopeSE{}) and \TokUsdSlope{} (\TokUsdSlopeSE{}) across the \TokReqN{} products. The shifts are small relative to the usual movement of products' shares: the cross-product standard deviation of the change in residual log shares at the switch is at the \TokShiftPct{} percentile of all weeks.

Our estimates use the reported counts, and to put the whole sample on native counts we multiply each product's share in every week before the switch by its factor and rescale the week so that its inside share is unchanged. With corrected shares, the price coefficient from mean utilities inverted at the estimated $\sigma$ is \TokAlphaC{} (\TokAlphaCSE{}), against \TokAlphaB{} from the same inversion with the reported shares;\footnote{The inversion uses its own 300 Halton draws and reproduces the estimated price coefficient (\AlphaRegBase{}) to within 0.002; both figures in the text use the same draws.} with listed prices it is \TokAlphaCL{} (\TokAlphaCLSE{}). Letting each product's effect differ before and after the switch, which absorbs any product-specific shift whether or not the factors measure it, gives \TokAlphaSw{} (\TokAlphaSwSE{}). The tail regressions with corrected shares, with product effects split at the switch and with product-by-source effects are in Table~\ref{tab:tail}; using creator-level factors for every product instead gives $\gamma=\TcCrXi{}$, $\theta=\TcCrTheta{}$ and a wild bootstrap $p$-value of \TcCrWild{}.

Two checks validate the reconstruction. First, the weekly-panel captures overlap heavily, so the same model-week cell appears in several captures. Across \OverlapPairs{} such pairs, \OverlapIdentical{} percent of cells are identical and \OverlapWithinTen{} percent agree within ten percent; the remainder are cells at the edge of a capture's window, where the platform's own aggregation had not yet settled. Second, for the trailing-week tables, the ratio of the table total to the chart value of the last completed week for the five largest models has a median of \TableChartRatio{} in the captures we classify as weekly and \DayRatio{} in those we classify as daily, with no captures in between.

Captures from mid-May 2026 onward either contain no usage data or, from August 2026, only the twenty largest models, and we do not use them. For the weeks after 11 May 2026 we use the official Data API (\texttt{/api/v1/datasets/rankings-daily}), which reports, for every day from 1 January 2025, the fifty largest model variants by tokens and one aggregate row for all others, under a CC~BY~4.0 license. We sum days to calendar weeks and keep complete weeks. The API and the archive overlap for \ApiWeeksOverlap{} weeks. Across \ApiOverlapCells{} model-week cells present in both, \ApiWithinTwenty{} percent agree within twenty percent, and the discrepancies are concentrated in weeks where the archived table's trailing window straddles two calendar weeks. Because the API covers only the top fifty, the weeks after May 2026 have a larger outside option; Section~\ref{sec:data} reports the matched share by year (\MatchedTwentyFour{} percent in 2024, \MatchedTwentyFive{} in 2025, \MatchedTwentySix{} in 2026). Appendix~\ref{app:top50} examines the consequences, and the robustness table reports the estimates on the archived weeks alone.

Data sources, licensing and replication materials are described in Appendix~\ref{app:availability}.

\subsection{Chain-linking the intelligence index}

Let $q_{jc}$ be the index of model $j$ reported in capture $c$. We estimate $\ln q_{jc} = \mu_j + \lambda_c + e_{jc}$ by alternating projections on the \AASnapshots{} captures and \AAModels{} models, normalize $\lambda_c=0$ for the final capture, and define the chained index as $\exp(\ln q_{jc} - \lambda_c)$. The capture effects are flat within a methodology regime and jump at each revision; Table~\ref{tab:regimes} lists the regimes we detect and the average chain factor in each. Chaining removes the rescaling but not any reordering of models that a revision introduces. The rank correlation of models' indices between the last capture of one regime and the first capture of the next is above 0.96 for eight of the ten transitions, but the July 2024 revision reordered the \RegimeJulyN{} models scored under both (rank correlation \RegimeJulyCorr{}) and the February 2025 revision, which added coding and agentic components, reordered the \RegimeFebN{} models scored under both (\RegimeFebCorr{}). A model's time-averaged chained index therefore mixes the definitions under which it was scored. Appendix~\ref{sec:robust} re-estimates the model with each model's index taken from the last regime in which it was scored. The index enters the demand model only through the random coefficient and the second-stage decomposition of the product fixed effects, so the error affects the interpretation of the quality coefficient and the scale of the random coefficient, while the estimated contribution of each model depends on the product effects and is unaffected.

\subsection{Crosswalk}

Table~\ref{tab:unmatched} lists the largest OpenRouter models that we do not match to an AA entry. They are community fine-tunes and merges of open models (the ``Chimera'' merges of DeepSeek R1, role-play fine-tunes), embedding and reranking models, and stealth models whose identity was never disclosed. Together they are \UnmatchedShare{} percent of tokens over the sample and are treated as part of the outside option. Stealth models whose identity was disclosed are matched to the released model as its free tier. The largest such episode is the five weeks of April 2025 in which two pre-release previews of GPT-4.1, listed free of charge under OpenRouter's own name, absorbed two-thirds of platform traffic; Table~\ref{tab:robustness} drops these weeks.

The same exercise exposed errors in the crosswalk. The automatic matcher had pooled under a single Artificial Analysis entry some OpenRouter identifiers that are different products: vision-language, image, audio, search and ``pro'' versions, base rather than instruction-tuned models, older generations (Qwen~1.5 under Qwen3, Claude~1 under Claude~2.1, Llama~3 under Llama~3.3) and, in two cases, unrelated models (an image model released in 2026 under GPT-4.5, and a 2026 ChatGPT alias under GPT-4). We re-pointed \CwRemap{} identifiers to the Artificial Analysis entry of the right model and dropped \CwDrop{} for which Artificial Analysis has no entry; their traffic then belongs to the outside option, like any unmatched model. Together they carried \CwShare{} percent of matched tokens. Every estimate in the paper uses the corrected crosswalk.

\begin{table}[H]\centering\caption{Methodology regimes of the Artificial Analysis index and chain factors}\label{tab:regimes}\small
\resizebox{\textwidth}{!}{\begin{tabular}{llllr}\toprule Regime & First capture & Last capture & Index field & Factor to Oct-2026 scale \\ \midrule
0 & 2024-01-16 & 2024-04-07 & \texttt{quality\_index} & 0.060 \\
1 & 2024-04-11 & 2024-07-18 & \texttt{quality\_index} & 0.051 \\
2 & 2024-07-19 & 2025-02-10 & \texttt{quality\_index\_aa} & 0.075 \\
3 & 2025-02-16 & 2025-08-04 & \texttt{intelligence\_index} & 0.157 \\
4 & 2025-08-05 & 2025-09-02 & \texttt{intelligence\_index} & 0.278 \\
5 & 2025-09-04 & 2026-01-01 & \texttt{intelligence\_index} & 0.313 \\
6 & 2026-02-05 & 2026-03-02 & \texttt{intelligence\_index} & 0.500 \\
7 & 2026-04-01 & 2026-06-01 & \texttt{intelligenceIndex} & 0.507 \\
8 & 2026-07-01 & 2026-09-01 & \texttt{intelligenceIndex} & 0.836 \\
9 & 2026-10-02 & 2026-10-02 & \texttt{intelligenceIndex} & 0.997 \\
10 & 2026-10-24 & 2026-10-24 & \texttt{artificial\_analysis\_intelligence\_index} & 1.000 \\
\bottomrule\end{tabular}}
\tabnote{Methodology regimes and chain factors constructed by the authors from Artificial Analysis leaderboard records (\url{https://artificialanalysis.ai/}). The chain-linked scale is constructed by the authors and is not endorsed by Artificial Analysis.}\end{table}

\begin{table}[H]\centering\caption{Largest OpenRouter models without an Artificial Analysis match}\label{tab:unmatched}\small
\begin{tabular}{lr}\toprule OpenRouter model & Tokens over sample (trillions) \\ \midrule
\texttt{openrouter/other-long-tail} & 120.06 \\
\texttt{tencent/hy4-preview-20260827} & 79.06 \\
\texttt{stealth/space-bunny-alpha} & 56.72 \\
\texttt{stealth/ox-alpha} & 27.24 \\
\texttt{poolside/laguna-s-2.1-20260720} & 15.36 \\
\texttt{openrouter/owl-alpha} & 15.04 \\
\texttt{typesafe/jev-1.13-20260917} & 12.52 \\
\texttt{poolside/laguna-m.1-20260312} & 5.62 \\
\texttt{dots-studio/dots-3-note-preview-20260813} & 3.81 \\
\texttt{openai/gpt-5.6-luna-pro-20260709} & 3.19 \\
\texttt{qwen/qwen3-embedding-8b} & 2.16 \\
\texttt{qwen/qwen3.7-flash-20260727} & 2.13 \\
\texttt{tngtech/deepseek-r1t2-chimera} & 1.94 \\
\texttt{openrouter/hunter-alpha} & 1.73 \\
\texttt{openai/text-embedding-3-small} & 1.51 \\
\texttt{thinkingmachines/inkling-20260715} & 1.07 \\
\texttt{stealth/union-alpha} & 0.98 \\
\texttt{gryphe/mythomax-l2-13b} & 0.69 \\
\texttt{poolside/laguna-xs-2.1-20260625} & 0.61 \\
\texttt{typesafe/jev-1.14-20261014} & 0.60 \\
\bottomrule\end{tabular}\end{table}

\begin{table}[H]\centering\caption{Composition of OpenRouter traffic by use case and application type}\label{tab:composition}\footnotesize
\resizebox{\textwidth}{!}{\begin{tabular}{lrrrrrrrrrrr}\toprule
Quarter & Programming & Technology & Science & Roleplay & Translation & Finance & Academia & Marketing & Legal & Health & Trivia \\ \midrule
2025Q2 & 31 & 16 & 17 & 23 & 4 & 2 & 2 & 1 & 1 & 1 & 1 \\
2025Q3 & 45 & 11 & 7 & 26 & 3 & 2 & 2 & 1 & 1 & 1 & 0 \\
2025Q4 & 44 & 14 & 7 & 22 & 3 & 3 & 3 & 1 & 2 & 1 & 0 \\
2026Q1 & 41 & 26 & 6 & 17 & 1 & 3 & 2 & 1 & 1 & 1 & 0 \\
2026Q2 & 43 & 26 & 9 & 13 & 1 & 3 & 2 & 1 & 1 & 1 & 0 \\
2026Q3 & 55 & 21 & 12 & 7 & 1 & 2 & 1 & 1 & 1 & 1 & 0 \\
2026Q4 & 62 & 17 & 9 & 6 & 1 & 2 & 1 & 1 & 1 & 1 & 0 \\
\midrule
\multicolumn{12}{l}{\emph{Share of tokens of the twenty largest applications, by application type}} \\
Quarter & coding & agent other & chat & gateway & media & other labeled & roleplay creative & unlabeled &  &  &  \\
2025Q3 & 73 & 2 & 2 & 11 & 0 & 0 & 13 & 1 &  &  &  \\
2025Q4 & 69 & 1 & 1 & 10 & 0 & 0 & 17 & 3 &  &  &  \\
2026Q1 & 45 & 29 & 0 & 11 & 3 & 0 & 16 & 2 &  &  &  \\
2026Q2 & 35 & 53 & 1 & 1 & 4 & 1 & 6 & 1 &  &  &  \\
2026Q3 & 59 & 33 & 1 & 0 & 0 & 0 & 2 & 5 &  &  &  \\
2026Q4 & 65 & 26 & 1 & 1 & 0 & 0 & 2 & 7 &  &  &  \\
\bottomrule\end{tabular}}
\begin{minipage}{\textwidth}\footnotesize\emph{Notes:} Upper panel: share of tokens in the Data API's sampled use-case classification (percent of classified tokens, by quarter; categories are assigned to prompts by the platform). Lower panel: share of tokens of the twenty largest applications on the platform by application type, from archived application rankings (available from July 2025). Source: OpenRouter (openrouter.ai/rankings).\end{minipage}
\end{table}

\subsection{The size of the potential market}\label{app:kappa}

The potential market is $\kappa$ times the platform's weekly volume, with $\kappa=2$ in the main specification. Public statements by the largest creators indicate what a market-wide $\kappa$ would be and how the market grew. Google reported processing about 9.7 trillion tokens a month across its products in April 2024, 480 trillion in May 2025, 980 trillion by its second-quarter 2025 earnings call and 1.3 quadrillion by its third-quarter call in October 2025; Microsoft reported over 100 trillion tokens in the quarter ending March 2025.\footnote{The first two Google figures are from Sundar Pichai's keynote at Google I/O on 20 May 2025, the third and fourth from Alphabet's earnings calls of 23 July and 29 October 2025, and the Microsoft figure from Microsoft's earnings call of 30 April 2025. The companies do not say how they count tokens across models or whether input and output tokens are counted alike, so the comparison with the platform's volume is indicative only.} OpenRouter's volume in mid-2025 was about \ORVolumeMidTwentyFiveT{} trillion tokens a week, roughly ten trillion a month, so the platform carried about one percent of the volume of the largest creator alone. Over the same periods the platform grew by a factor of \PlatGrowthAprToMay{} from April 2024 to May 2025 and by \PlatGrowthMayToOct{} from May to October 2025, against factors of about fifty and 2.7 for Google; the platform's share of the market did not rise. A market-wide volume comparison would imply a $\kappa$ in the hundreds, but changing $\kappa$ alone does not create a market-wide welfare estimate. Holding observed quantities fixed, a larger $\kappa$ raises the outside share and lowers per-occasion logit surplus $\ln(1/s_{0t})/\alpha$; aggregate surplus also multiplies by $M_t$. Valuing the disappearance of the entire inference market would require that market's quantities and choice set. For the latter, the relevant outside option is not routing the request through the platform, and $\kappa=2$ says that for every token routed there is one that could have been. Appendix~\ref{sec:robust} shows that the contributions of entrants do not depend on the choice within a wide range.

\subsection{Coverage of the Data API weeks}\label{app:top50}

From mid-May 2026 the panel comes from the platform's Data API, which reports the fifty largest model variants in each week and one aggregate row for the rest. In those \NApiWeeks{} weeks the products outside the top fifty are not in the choice set; their tokens remain in the platform total, so the potential market $\kappa Q_t$ is unchanged and they enter the outside option. The switch therefore removes a tail of small products from the menu at the transition, and the largest entrants of 2026 are measured on a menu that is coarser than the archived menu. Two checks assess the consequence. First, in the \ApiWeeksOverlap{} weeks in which the archive and the API overlap, the fifty largest variants carry \ApiMatchedShare{} percent of platform tokens against about 95 percent for the full matched menu, so the products that leave the choice set carry a few percent of tokens between them. Second, the ``fifty largest products per week'' row of Table~\ref{tab:robustness} applies the API's truncation to every week of the sample, so that the choice set is defined in the same way throughout. The price coefficient is \TruncAlpha{} (standard error \TruncAlphaSE{}), the entrants' lifetime contributions sum to \TruncEntrants{} dollars against \EntrantsCSLifetime{}; the ranking of entrants has a rank correlation of \TruncRankCorr{} with the main ranking and \TruncTopTen{} of the ten largest entrants in common. The price coefficient rises, by about one standard error, because the truncation removes the cheap open-weight products that make up most of the tail: within a product, the covariance between price and share is then measured on a menu of larger and more expensive products, whose repricings are the proprietary list-price changes, and the coefficient moves toward the value those changes identify on their own (Appendix~\ref{app:pricevar}). The fall in entrants' contributions, to \TruncEntrants{} dollars, is the conversion of the same utility differences at the larger coefficient: the ratio of the two totals is within a few percent of the ratio of the two coefficients. Within this logit-family exercise, truncation changes dollar levels substantially while leaving entrant rankings close. It need not leave the estimated tail unchanged: the top-fifty row of Table~\ref{tab:tail} gives $\gamma=\TfXi{}$. On a consistent menu and price basis, the OpenRouter-price tail specification estimated on the archived weeks alone gives $\gamma=\TpArcXi{}$ (\TpArcXiSE{}) and $\theta=\TpArcTheta{}$ (\TpArcThetaSE{}), against \OrXi{} and \OrTheta{} on all weeks, with a wild cluster bootstrap $p$-value of \TpArcWild{} for the logit's restriction (Table~\ref{tab:tail}, Panel~B), so the Data API weeks do not drive the listed-price estimates.

\subsection{OpenRouter's listed prices}\label{app:orprices}

OpenRouter publishes the list of models it sells, with the price it charges for each, through a public endpoint that the Internet Archive has captured on \OrCaptures{} days between \OrFirstCapture{} and \OrLastCapture{}, with a median gap of two days between captures. The captures list \OrVariants{} model variants and record \OrPriceChangesAll{} changes in a variant's listed input or output price. For proprietary models the listed price is the creator's posted price, including the temporary discounts some creators offer at launch. For open-weight models it is the price of the cheapest host serving the model, which is where the platform routes requests by default.

We price a product in a week at the blended (three-to-one) listed price of the OpenRouter variant that carries most of its paid tokens that week, taken from the latest capture within the fourteen days before the week ends. Variants with a suffix (extended context, faster serving, batch) are separate entries and are not used. A product is priced this way in every week if a listed price is available in at least 80 percent of its paid weeks, with gaps filled from the nearest capture of the same variant; otherwise it keeps its Artificial Analysis price throughout, so that no product switches price source over its life. The listed prices cover \OrCoverProd{} percent of paid products and \OrCoverTok{} percent of their tokens, and their logarithm has a correlation of \OrCorrAA{} with that of the Artificial Analysis price. They change more often: \OrChanges{} within-product price changes on \OrProdChanging{} products, against \AaChanges{} on \AaProdChanging{} products with Artificial Analysis prices.

Taking instead the median listed price across all the variants mapped to a product would pool versions sold at different prices (a long-context or faster version alongside the standard one) and produce spurious price changes whenever a variant is added or removed. With that construction $\gamma=\OrMedXi{}$ and $\theta=\OrMedTheta{}$, and the price coefficient at the estimated $\sigma$ falls to \OrMedAlpha{}, the attenuation one expects from such measurement error.

\subsection{Sources of within-product price variation}\label{app:pricevar}

Under Assumption~\ref{ass:price} the price coefficient is identified from within-product changes in posted prices. Table~\ref{tab:pricevar} shows where that variation comes from. Of the \PVEvents{} repricing events among paid products, \PVPropEvents{} are changes in the list price of a proprietary model (\PVPropCuts{} cuts and \PVPropInc{} increases, on \PVPropProducts{} products, with a median absolute change of \PVPropMedian{} log points) and \PVOpenEvents{} are changes in the median price across the hosts serving an open-weight model (on \PVOpenProducts{} products, median change \PVOpenMedian{} log points). The open-weight changes are more numerous but smaller, and they occur on cheaper products, so in dollar terms the proprietary changes dominate: they account for \PVPropVarShare{} percent of the within-product variance of the price across paid product-weeks, and \PVPropVarShareTok{} percent when product-weeks are weighted by tokens. Free tiers, which are separate products with a constant price of zero, appear alongside the paid tier in \PVFreeWeeks{} product-weeks from \PVFreeModels{} models; they contribute no within-product price variation.

\begin{table}[t]
\centering\caption{Sources of within-product variation in posted prices}\label{tab:pricevar}\small
\resizebox{0.95\textwidth}{!}{\begin{tabular}{lrrrrrr}\toprule Group & Events & Cuts & Increases & $>$25\% & Products & Median $|\Delta \ln p|$ \\ \midrule
Proprietary (creator list price) & 36 & 25 & 11 & 21 & 27 & 0.35 \\
Open-weight (median across hosts) & 263 & 144 & 119 & 121 & 67 & 0.18 \\
All paid products & 299 & 169 & 130 & 142 & 93 & 0.20 \\
\midrule
Share of within-product price variance & \multicolumn{6}{l}{proprietary 89\%, open-weight 11\% (token-weighted: 57\%, 43\%)} \\
Free tiers alongside a paid tier & \multicolumn{6}{l}{2037 product-weeks of 86 models} \\
\bottomrule\end{tabular}
}
\tabnote{A repricing event is a week-to-week change of more than five percent in a paid product's posted blended price. Proprietary prices are the creator's list prices; open-weight prices are the median across the inference hosts serving the model. The share of within-product price variance is the share of the sum of squared two-way demeaned (product and week) prices across paid product-weeks, unweighted and weighted by tokens. Free tiers alongside a paid tier are the product-weeks in which a model's free tier and paid tier are both in the choice set.}
\end{table}

The distinction matters because the host-median price of an open-weight model moves when hosts enter and exit, which Appendix~\ref{app:hostopen} shows to be confounded with the availability and throughput that additional hosts bring. The ``open-weight prices held at first posted value'' row of Table~\ref{tab:robustness} therefore re-estimates the main specification with the price of every open-weight paid product fixed at its first posted value, so that the within-product price variation comes from proprietary repricings alone; the \PVOpenHeldWeeks{} open-weight product-weeks whose price differs from the first are the variation removed. The price coefficient is \PropPriceAlpha{} (standard error \PropPriceAlphaSE{}), the median own-price elasticity \PropPriceElastMedian{}, and the ranking of entrants has a rank correlation of \PropPriceRankCorr{} with the main ranking, with \PropPriceTopTen{} of the ten largest entrants in common. The stacked difference-in-differences around the proprietary list-price cuts (Section~\ref{sec:results}.\ref{sec:ident_evidence}) gives \DiDStackedAlphaPropCuts{} once the cuts are dated from the creators' announcements and OpenRouter's listed prices, but Section~\ref{sec:results}.\ref{sec:ident_evidence} shows that the individual cuts disagree far more than sampling error allows.

\textit{Counts of price changes.} The exercises in the paper use different subsets of the within-product price changes. The panel estimate uses all of them: Artificial Analysis prices change by more than five percent \PVEvents{} times on \PVProducts{} of the \PVPaidProducts{} paid products. The proprietary and open-weight counts (\PVPropProducts{} and \PVOpenProducts{} products) sum to one more than the total because Artificial Analysis changed the open-weights flag of a few models during the sample, and one of them was repriced under both. The tail regressions of Table~\ref{tab:tail} count every change in a product's price of more than two percent among the product-weeks they use: \AaChanges{} changes on \AaProdChanging{} products with Artificial Analysis prices and \OrChanges{} on \OrProdChanging{} products with OpenRouter's listed prices. The event studies keep large, isolated changes on products with non-trivial traffic: the events of Table~\ref{tab:did} are changes of more than 25 percent in consecutive weeks, on products with a mean share of at least 0.1 percent in the eight weeks before, at most one per product in sixteen weeks; among them, the six cuts on proprietary flagships that this rule selects from Artificial Analysis's records are replaced by the four cuts that can be dated from the creators' announcements and OpenRouter's listed prices (Section~\ref{sec:results}.\ref{sec:ident_evidence}), and the two proprietary increases it selects, which never appear in the listed prices, are dropped, leaving \NEventsEl{} events; Figure~\ref{fig:event_study} uses changes of more than 20 percent with the same spacing; and the daily study of Appendix~\ref{app:daily} uses the changes that can be dated to within ten days in 2025.

\textit{Timing of the recorded proprietary changes.}\label{app:timing} Artificial Analysis records a price in the week of its capture, which can lag the change a creator makes. We match each of the \TimingN{} week-to-week changes of more than five percent in the recorded price of a proprietary paid product (on \TimingProducts{} products) to the nearest change of the same sign, within six months, in the price OpenRouter listed for the variant that carries the product's traffic. OpenRouter's listed price is observed only in weeks with an archived capture, so a listed change is known to lie between the last capture with the old price and the first with the new one; a recorded change counts as correctly dated if its week falls in that interval, give or take a week. On this definition \TimingWeek{} changes are correctly dated, \TimingLate{} were recorded later than the listed change, \TimingEarly{} earlier, \TimingNone{} never appear in the listed price although it is observed around the date, and \TimingUnobs{} cannot be checked. The correctly dated changes carry \TimingWeekVar{} percent of the squared dollar changes, those recorded late \TimingLateVar{} percent, those recorded early \TimingEarlyVar{} percent, and those the platform never showed \TimingNoneVar{} percent. Moving every recorded change to the listed interval and undoing those the platform never showed gives a price coefficient of \AlphaRetimed{} (\AlphaRetimedSE{}) in the regression of the mean utilities on price, against \AlphaRegBase{} with the recorded dates; pricing the proprietary products at their listed prices throughout gives \AlphaPropListed{} (\AlphaPropListedSE{}). The file \texttt{timing\_audit.csv}, included in the replication package (Appendix~\ref{app:availability}), lists the match change by change.

\subsection{Consistency of the use-case category datasets}

The category datasets are the platform's sampled classification of prompts, scaled up to the platform's volume. Table~\ref{tab:catcheck} reports three checks against the unsampled rankings dataset. Summing a model's classified tokens across categories reproduces its platform share with a correlation of \CatCorr{} in logs and places \CatWithin{} percent of model-weeks within 25 percent. Classified tokens are \CatClassified{} percent of platform tokens in the median week. The week-to-week variability of a model's share within a category (median standard deviation of weekly log changes \CatSDCat{}) is close to that of its platform share (\CatSDPlat{}), so the sampling adds little noise at the weekly frequency we use. The classification itself cannot be audited.

\begin{table}[H]\centering\caption{Consistency of the use-case category datasets}\label{tab:catcheck}\small
\begin{tabular}{lr}\toprule Check & Value \\ \midrule
Weeks with both category and platform data & 72 \\
Model-weeks compared & 4,115 \\
Correlation of log model shares, classified traffic vs platform & 0.88 \\
Median absolute log ratio of classified to platform share & 0.26 \\
Share of model-weeks within 25 percent & 48\% \\
Classified tokens as a share of platform tokens (median week) & 95\% \\
Median s.d. of weekly log share changes, within category & 0.51 \\
Median s.d. of weekly log share changes, platform & 0.46 \\
\bottomrule\end{tabular}
\tabnote{Classified traffic is the platform's sampled and upsampled assignment of prompts to use-case categories (Data API); platform shares are from the top-fifty daily rankings dataset. Both cover the top fifty models per week.}
\end{table}

\subsection{Data and code availability}\label{app:availability}

All estimation, cleaning and chain-linking scripts, together with the model crosswalk, the audit of repricing dates (\texttt{timing\_audit.csv}) and a manifest of the archived captures used, will be released in a public replication package.

\emph{OpenRouter.} OpenRouter publishes its public rankings and the datasets of its official Data API (\texttt{/api/v1/datasets/rankings-daily} and the category rankings) under a Creative Commons Attribution 4.0 International license (CC~BY~4.0, \url{https://creativecommons.org/licenses/by/4.0/}). Extracts from these datasets, aggregated to calendar weeks and matched as described in Appendix~\ref{app:data}, can be redistributed with attribution and notice of the modifications. Following OpenRouter's citation format, their source is: OpenRouter (openrouter.ai/rankings), as of 25 October 2026 (category rankings as of 26 October 2026), licensed under CC~BY~4.0. The license covers the datasets that OpenRouter publishes through these endpoints. Our other OpenRouter sources are the list of models and variants retrieved from its public models endpoint (\texttt{/api/v1/models}) on 24 October 2026, which we use for the crosswalk, and historical captures of its rankings page, application rankings and model list (Appendix~\ref{app:orprices}) obtained from the Internet Archive: \ORCaptures{} captures of the rankings page and \OrCaptures{} of the model list. For these sources the replication package provides the manifest of captures and the parsing scripts, and redistributes derived tables only where consistent with OpenRouter's terms.

\emph{Artificial Analysis.} Model characteristics, intelligence scores and benchmark prices are based on data from Artificial Analysis (\url{https://artificialanalysis.ai/}), assembled from \AASnapshots{} captures of its public leaderboard taken from the Internet Archive and from records obtained through the Artificial Analysis API under a paid plan. These data remain subject to Artificial Analysis's terms of use, which restrict redistribution. We therefore do not redistribute raw Artificial Analysis records, or derived panels containing Artificial Analysis fields, without permission. The replication package supplies the crosswalk, the manifest of capture timestamps and the local parsing and chain-linking scripts, so that researchers who obtain the underlying records under the applicable terms can reconstruct the characteristics panel. Artificial Analysis has not verified or endorsed the chain-linked index, the derived variables or the conclusions of this paper.

\emph{Auxiliary data.} The pairwise preference data of Appendix~\ref{app:arena} come from four public LMArena releases on Hugging Face (\url{https://huggingface.co/lmarena-ai}: arena-human-preference-55k, -100k and -140k, and arena-expert-5k, accessed on 21 November 2026) and remain governed by their respective dataset licenses. The replication scripts load these releases by their dataset identifiers, and the package does not redistribute their records. The incident records of Anthropic's status page and the GPU rental price series built from archived Lambda and RunPod price pages, used in Appendix~\ref{app:failed}, are documented in the replication package with source URLs, capture timestamps and parsing scripts.

\section{Proofs}\label{app:proofs}

\subsection{Propositions~\ref{prop:area} and \ref{prop:logit}}

\emph{Proposition~\ref{prop:area}.} Let $W(t)=\E\max\{t+e_{ij},\max_{k\ne j}(\delta_k+e_{ik}),e_{i0}\}$ be expected maximum utility as a function of product $j$'s mean utility, with the other mean utilities fixed and $\E|e_{ik}|<\infty$ for every $k$. $W$ is convex and, wherever it is differentiable, $W'(t)=\Pr(j\text{ is chosen})=s_j(t,\delta_{-j})$, because raising $t$ raises the maximum one for one on the occasions that choose $j$ and leaves it unchanged on the others \citep{McFadden1981}. As $t\to-\infty$, $t+e_{ij}$ falls below the best alternative on almost every occasion, so by dominated convergence $W(t)$ tends to the expected maximum over the choice set without $j$. Hence $W(\delta_j)-\lim_{t\to-\infty}W(t)=\int_{-\infty}^{\delta_j}s_j(t,\delta_{-j})\,dt$, and multiplying by $M/\alpha$ gives the first expression in \eqref{eq:area}. With a common price coefficient, product $j$'s mean utility at own price $p$ is $\delta_j-\alpha(p-p_j)$; the substitution $t=\delta_j-\alpha(p-p_j)$ maps $(-\infty,\delta_j]$ to $[p_j,\infty)$ with $dt=-\alpha\,dp$, which gives the second expression, the integral being zero beyond the choke price $\bar p_j$ when demand reaches zero at a finite price.

\emph{Proposition~\ref{prop:logit}.} (a) In the logit $s_j(t)=e^t/(A+e^t)$ with $A=1+\sum_{k\ne j}e^{\delta_k}$, so $\int_{-\infty}^{\delta_j}s_j\,dt=\ln(A+e^{\delta_j})-\ln A=-\ln(1-s_j)$, and $-\ln(1-s)=s(1+s/2+s^2/3+\dots)$. (b) In the random-coefficients logit the same calculation holds for each consumer $i$ with $s_{ij}$ in place of $s_j$; integrating over $F$ gives $-(M/\alpha)\int\ln(1-s_{ij})\,dF$. Because $s\le-\ln(1-s)\le s/(1-s)$ for $s\in[0,1)$, the integral lies between $\int s_{ij}dF=s_j$ and $s_j/(1-\max_is_{ij})$, which is $s_j(1+O(\max_is_{ij}))$. (c) In the nested logit, $W=\ln\big(1+\sum_hD_h^{1-\rho}\big)$ with $D_h=\sum_{k\in h}e^{\delta_k/(1-\rho)}$. Removing $j$ from nest $g$ multiplies $D_g$ by $1-s_{j|g}$, so $W$ falls by $-\ln\big(1-s_g[1-(1-s_{j|g})^{1-\rho}]\big)$, where $s_g=D_g^{1-\rho}/(1+\sum_hD_h^{1-\rho})$. Since $1-(1-x)^{1-\rho}=(1-\rho)x(1+O(x))$ and $s_gs_{j|g}=s_j$, the fall is $(1-\rho)s_j(1+O(s_{j|g}))$. (d) The area of the triangle under a line through $(p_j,q_j)$ with slope $-b$ is $q_j^2/(2b)$; with $|\epsilon_{jj}|=bp_j/q_j$ this is $p_jq_j/(2|\epsilon_{jj}|)$, and in the logit $b=\alpha q_j(1-s_j)$.

\subsection{Proposition~\ref{prop:bounds}}

Write $q(p)$ for the product's demand as its own price rises from $p_0$ with everything else fixed, $q_0=q(p_0)$ and $b=-q'(p_0)$. If $q$ is convex, $q(p)\ge\max\{q_0-b(p-p_0),0\}$, and integrating from $p_0$ gives $\int q\,dp\ge q_0^2/(2b)$. If $\ln q$ is concave, $\ln q(p)\le\ln q_0-(b/q_0)(p-p_0)$, and integrating $q_0e^{-(b/q_0)(p-p_0)}$ gives $\int q\,dp\le q_0^2/b$. The value is $\int_{p_0}^{\bar p}q\,dp$ by Proposition~\ref{prop:area}.

\subsection{Theorems~\ref{thm:decomp} and \ref{thm:tail} and Corollary~\ref{cor:index}}

\emph{Theorem~\ref{thm:decomp}.} For a choice occasion, the maximum of dollar utilities over the full choice set minus the maximum over the set without $j$ is $(w_{ij}-\max_{k\ne j}w_{ik})^+=D_{ij}^+$; multiplying the expectation by $M$ gives $\Delta\CS_j=M\,\E[D_j^+]$. Because the price coefficient is common, raising $p_j$ by $r$ lowers $D_{ij}$ by $r$ for every occasion, so $s_j(r)=\Pr(D_j>r)$, $-\partial s_j/\partial p_j=f_j(0)$ and $|\epsilon_{jj}|=p_jf_j(0)/s_j$. Then $\Delta\CS_j=Ms_j\,\E[D_j\mid D_j>0]=q_j\Lambda_js_j/f_j(0)$, which equals $\Lambda_jp_jq_j/|\epsilon_{jj}|$ for $p_j>0$. Demand as a function of the price increase $r$ is $M\Pr(D_j>r)$, so convex demand is a non-increasing density of $D_j$ on $(0,\infty)$ and log-concave demand a log-concave survival function; Proposition~\ref{prop:bounds} then gives $\Lambda_j\in[1/2,1]$.

\emph{Theorem~\ref{thm:tail}.} Let $T=\max_{k\ne j}w_k-m_j$, so $D_j=\tau_j\zeta_j-T$. Independence makes $T$ independent of $\zeta_j$. For $S_t=\bar F(t/\tau_j)$, let $b_t=\tau_j\beta(t/\tau_j)$ denote the positive excess scale. The generalized Pareto limit of \citet{BalkemaDeHaan1974} and \citet{Pickands1975} is a distributional limit. To use it for welfare and derivatives, we additionally require convergence of the normalized conditional mean and of the density at zero. More precisely, along the sequence under consideration, assume $s_j=\E S_T\to0$, the relevant expectations below are finite and positive, and
\[
\E[D_j^+]=\frac{\E[S_Tb_T]}{1-\gamma}(1+o(1)),\qquad
f_j(0)=\E[S_T/b_T](1+o(1)).
\]
These are the weighted convergence conditions in the theorem. They follow from uniform conditional mean and density approximations with integrable dominating functions; membership in a domain of attraction alone does not guarantee them. Define $\E_* Z=\E[S_TZ]/\E S_T$, expectation under the threshold distribution reweighted by the probability that $j$ wins. Theorem~\ref{thm:decomp} then gives
\[
\Lambda_j=\frac{\E_* b_T\,\E_*(1/b_T)}{1-\gamma}(1+o(1)).
\]
Cauchy--Schwarz implies $\E_* b_T\,\E_*(1/b_T)\ge1$, proving the asymptotic lower bound. If the threshold concentrates so that, for some deterministic $c_j>0$, $b_T/c_j\to1$ and $c_j/b_T\to1$ in this weighted $L^1$ sense, the product tends to one. This proves the fringe limit and states the integrability needed in addition to concentration in probability.

For the crowded-market benchmark, normalize the common mean to zero and the common scale to one. Let $T_n$ be the maximum of $n$ i.i.d.\ rival shocks. With extreme-value normalizing constants $a_n>0,b_n$, write $Y_n=(T_n-b_n)/a_n$ and $g(y)=1+\gamma y$. The limit $Y$ has cdf $\exp[-g(y)^{-1/\gamma}]$, so $V=g(Y)^{-1/\gamma}$ is standard exponential (use $V=e^{-Y}$ at $\gamma=0$). The additional moment and density convergence assumptions yield
\[
 n s_j\to\E V=1,\qquad
 n a_n f_j(0)\to\E[V^{1+\gamma}]=\Gamma(2+\gamma),
\]
\[
 \frac{n}{a_n}\E[D_j^+]\to\frac{\E[V^{1-\gamma}]}{1-\gamma}
 =\frac{\Gamma(2-\gamma)}{1-\gamma}=\Gamma(1-\gamma).
\]
The first identity also follows from symmetry, $s_j=1/(n+1)$. The moment $\E[V^{1+\gamma}]$ is finite only for $\gamma>-2$, while the mean-excess restriction is $\gamma<1$. Multiplication gives $\Gamma(2+\gamma)\Gamma(1-\gamma)$ for $-2<\gamma<1$. The trigonometric expression follows from the reflection formula, with removable singularities at $-1$ and $0$. This calculation uses identical mean utilities and scales; an arbitrary maximum of heterogeneous rival utilities need not give the same constant.

For part (ii), tail quantiles are regularly varying: the excess scale at survival probability $s$ is proportional to $s^{-\gamma}$ up to a slowly varying function, with the endpoint distance used for $\gamma<0$ and the Gumbel auxiliary scale for $\gamma=0$. In the concentrating-threshold case this directly gives the mean margin and hazard in \eqref{eq:tail}. In the symmetric sequence $s_j\sim1/n$ and $a_n$ has the corresponding regular variation; the preceding limits give value per unit proportional to $a_n\Gamma(1-\gamma)$ and semi-elasticity proportional to $\Gamma(2+\gamma)/a_n$. The constants differ from the fringe constants, but the powers of the share are the same. Varying means, scales or the rival threshold distribution across products can change these constants, which is why the empirical cross-product restriction needs the stated approximation.

\emph{Corollary~\ref{cor:index}.} Let $A_{i,1}$ and $A_{i,2}$ be the largest and second-largest new-product utilities, and $B_i$ the best utility outside $N$. With unique choices, only the best product in $N$ can have a positive individual winning margin. Thus
\[
\sum_{j\in N}D_{ij}^+=(A_{i,1}-\max\{A_{i,2},B_i\})^+,
\]
and the exact difference between joint and summed individual removal values is
\[
\Delta\CS_N-\sum_{j\in N}\Delta\CS_j=M\,\E[(A_{i,2}-B_i)^+]\ge0.
\]
The overlap assumption makes the difference negligible relative to the sum. Write $S=\sum_{j\in N}s_j$. As $S\to0$, the sufficient conditions in the corollary imply $\E[(A_{i,2}-B_i)^+]=O(S^2)$ and $\sum_j\E[D_{ij}^+]\ge cS$ for some $c>0$, giving a relative error of order $S$. A small overlap probability alone is insufficient when conditional losses on the overlap event grow without bound. Dividing by expenditure and applying Theorem~\ref{thm:decomp} gives the first-order expression. With $q_j(p)\propto p^{-\eta}$ and $\eta>1$, the conditional survival of $D_j$ above zero is $(1+r/p_j)^{-\eta}$ at excess $r$, a generalized Pareto law with shape $1/\eta$ and scale $p_j/\eta$. Hence $\Lambda_j=\eta/(\eta-1)$ and the term becomes $\sum_j\omega_j/(\eta-1)$, the first-order form of the CES variety correction in \citet{Feenstra1994}. This uses the conditional excess law in place of the symmetric crowded-market Gamma factor.

\emph{Dependence across products.} Theorem~\ref{thm:decomp} permits arbitrary dependence. Theorem~\ref{thm:tail} does not. The nested and random-coefficients logit formulas follow directly from Proposition~\ref{prop:logit}; they do not require an extension of the independent-shock theorem. Conditional on random coefficients, the idiosyncratic logit shocks are independent, but averaging the conditional results requires control of conditional shares and excess scales. The marginal tail of a product's utility alone does not establish the unconditional scaling law. In the vertical model, $e_{ij}=\nu_i x_j$ creates dependence through the same taste coefficient for every product, and its removal values must be computed from its upper-envelope geometry.

\section{Identification and Robustness}\label{app:ident}

\subsection{Robustness of the main specification}\label{sec:robust}

Table~\ref{tab:robustness} re-estimates the main specification under assumptions that cannot be tested within the model. Because every specification in the table is a logit-family model, Proposition~\ref{prop:logit} applies to each, and entrants' values in each are their tokens divided by that specification's price coefficient, up to the factor $1-\rho$ in the nested logit. The table therefore checks the price coefficient and the dollar scale.

\begin{sidewaystable}\centering\caption{Robustness of the welfare estimates}\label{tab:robustness}\footnotesize
\resizebox{\textheight}{!}{\begin{tabular}{lrrrrrrr}\toprule
Variant & $\alpha$ & Median elasticity & CS per M tokens, first week (\$) & last week (\$) & Ratio & Total CS (\$ bn) & Entrants' CS (\$ bn) \\ \midrule
Main specification ($\kappa=2$) & 0.186 & $-$0.15 & 1.82 & 12.16 & 6.7 & 44.67 & 11.27 \\
Nested logit (free, open, proprietary; $\rho=0.58$) & 0.069 & $-$0.13 & 4.74 & 8.05 & 1.7 & 38.01 & 13.10 \\
Market size $\kappa=1.25$ & 0.186 & $-$0.15 & 3.26 & 21.43 & 6.6 & 49.76 & 11.25 \\
Market size $\kappa=4$ & 0.182 & $-$0.15 & 0.85 & 5.72 & 6.7 & 41.88 & 11.47 \\
Drop weeks with daily-window captures & 0.207 & $-$0.17 & 1.63 & 10.81 & 6.6 & 39.89 & 10.00 \\
Input-token price instead of blended & 0.337 & $-$0.17 & 1.00 & 6.73 & 6.7 & 24.72 & 6.21 \\
Archived captures only (sample ends May 2026) & 0.209 & $-$0.17 & 1.66 & 8.32 & 5.0 & 7.56 & 2.32 \\
Drop weeks in which stealth previews carried over 10\% of tokens & 0.231 & $-$0.18 & 1.46 & 9.52 & 6.5 & 34.95 & 8.98 \\
Last-regime index instead of time-averaged chained index & 0.183 & $-$0.15 & 1.98 & 12.31 & 6.2 & 43.92 & 11.43 \\
Fifty largest products per week in every week (API coverage applied throughout) & 0.295 & $-$0.22 & 1.18 & 9.91 & 8.4 & 35.67 & 7.06 \\
Open-weight prices held at first posted value (proprietary repricings and free tiers only) & 0.181 & $-$0.15 & 3.98 & 12.47 & 3.1$^{a}$ & 45.83 & 11.59 \\
OpenRouter listed prices for every product listed in at least 80\% of its weeks & 0.227 & $-$0.14 & 1.49 & 9.96 & 6.7 & 36.60 & 9.24 \\
Weeks to October 2025 only & 0.186 & $-$0.15 & 1.81 & 6.20 & 3.4 & 1.31 & 0.65 \\
Weeks to October 2025, market size anchored to Google's token volume$^{c}$ & 0.181 & $-$0.14 & 1.41 & 7.13 & 5.0 & 1.42 & 0.67 \\
Normal random coefficient on price (mean $\alpha$ shown)$^{b}$ & 0.430 & $-$0.31 & --- & --- & --- & --- & --- \\
Log-normal price coefficient (mean $\alpha$ shown) & 0.630 & $-$0.39 & 2.09 & 11.95 & 5.7 & 44.77 & 9.93 \\
Log-normal taste for the intelligence index & 0.190 & $-$0.15 & 1.79 & 11.45 & 6.4 & 42.59 & 11.04 \\
Posted price blended at 17 input tokens per output token & 0.290 & $-$0.16 & 1.16 & 7.81 & 6.7 & 28.69 & 7.21 \\
Price blended at the product-week's own prompt/completion mix & 0.012 & $-$0.01 & 27.05 & 173.74 & 6.4 & 639.92 & 168.00 \\
Price coefficient set to 0.060 (stress test) & 0.060 &  & 5.63 & 37.63 & 6.7 & 138.26 & 34.87 \\
Price coefficient set to 0.086 (stress test) & 0.086 &  & 3.93 & 26.26 & 6.7 & 96.46 & 24.33 \\
Price coefficient set to 0.122 (stress test) & 0.122 &  & 2.77 & 18.51 & 6.7 & 68.00 & 17.15 \\
Price coefficient set to 0.148 (logit with product effects) & 0.148 &  & 2.28 & 15.26 & 6.7 & 56.05 & 14.14 \\
Price coefficient set to 0.153 (long-run coefficient of the dynamic specification) & 0.153 &  & 2.21 & 14.76 & 6.7 & 54.22 & 13.68 \\
Price coefficient set to 0.279 (lowest within-product IV estimate) & 0.279 &  & 1.21 & 8.09 & 6.7 & 29.73 & 7.50 \\
Price coefficient set to 0.430 (mean of the price random coefficient) & 0.430 &  & 0.79 & 5.25 & 6.7 & 19.29 & 4.87 \\
Price coefficient set to 0.985 (differentiation IV) & 0.985 &  & 0.34 & 2.29 & 6.7 & 8.42 & 2.12 \\
Price coefficient set to 2.335 (number-of-hosts IV) & 2.335 &  & 0.14 & 0.97 & 6.7 & 3.55 & 0.90 \\
\bottomrule\end{tabular}}
\begin{minipage}{\textheight}\footnotesize\emph{Notes:} Each row re-estimates the indicated specification (or recomputes welfare at the indicated price coefficient with mean utilities held fixed) and recomputes the welfare measures. Ratio is surplus per million tokens in the last week relative to the first. Total CS is the sum over sample weeks of the compensating variation of losing all models; entrants' CS is the sum of lifetime contributions of models entering during the sample. OpenRouter traffic only. $^{a}$Not comparable with the other rows: the welfare calculation in this row uses the held open-weight prices, which exceed what users of those models paid later in the sample (Appendix~\ref{app:pricevar}); the row checks only the price coefficient and the ranking of entrants. $^{b}$A normal price coefficient puts positive mass on users who are almost insensitive to price, whose compensating variation is unbounded; finite simulated values are an artifact of the integration nodes and are not reported. $^{c}$Potential market $M_t=Q_t+cG_t$, where $G_t$ interpolates Google's reported monthly token volume log-linearly between April 2024 and October 2025 and $c$ sets the median outside share to one-half, as in the main specification.\end{minipage}
\end{sidewaystable}

\textit{Market size.} Shrinking the outside option ($\kappa=1.25$) or enlarging it ($\kappa=4$) changes the price coefficient by less than its standard error, because the week effects absorb the level of the outside share, and leaves the value of entrants essentially unchanged. The value of the whole menu moves, as it must: in the logit it is $\ln(1/s_{0t})/\alpha$ per choice occasion. A constant $\kappa$ also fixes the platform's share of the potential market. As an alternative we anchor the potential market to Google's reported monthly token volume (Appendix~\ref{app:kappa}), interpolated between the public figures of April 2024 and October 2025, so that the inside share is no longer fixed and moves from \AltAnchShareFirst{} percent in February 2024 to \AltAnchShareLast{} percent in October 2025. On the weeks up to October 2025 this gives a price coefficient of \AltAnchAlpha{} (\AltAnchAlphaSE{}) against \AltTruncAlpha{} with $\kappa=2$ on the same weeks, entrants' values \AltAnchRatio{} times as large, and a rank correlation of \AltAnchSpear{}.

\textit{Source and span of the quantity data.} Restricting the sample to the archived weeks (through May 2026) gives a price coefficient within a third of a standard error of the main estimate and an aggregate of \CSTotalAlphaArchive{} dollars against \CSTotalSample{}, the difference being the growth of the platform after May 2026. Applying the Data API's truncation to the fifty largest products in every week (Appendix~\ref{app:top50}) gives a price coefficient of \TruncAlpha{} (\TruncAlphaSE{}), entrants' contributions of \TruncEntrants{} dollars, and a ranking of entrants with a rank correlation of \TruncRankCorr{} with the main one. Dropping the weeks reconstructed from daily tables changes nothing, and dropping the five weeks in which stealth pre-release models carried more than ten percent of tokens gives a price coefficient of \NoStealthAlpha{}.

\textit{Index revisions.} Two of Artificial Analysis's revisions reordered models as well as rescaling them, in July 2024 (rank correlation \RegimeJulyCorr{}) and February 2025 (\RegimeFebCorr{}). Taking each model's index from the last regime in which it was scored gives a price coefficient of \IndexLastAlpha{} and a rank correlation of \IndexLastRankCorr{} with the main ranking of entrants.

\textit{Price variable.} The posted price is blended at three input tokens per output token, the convention of Artificial Analysis; the platform's traffic averages \IORatioAll{} input tokens per output token. Blending posted prices at \BlendRatio{} to one gives a price coefficient of \BlendAlpha{} (\BlendAlphaSE{}) and dollar figures \BlendScalePct{} percent lower, with the same ranking. Blending at each product-week's own mix, or using the realized price, gives a coefficient near zero, because the mix and the realized price vary within a product with the traffic that arrives: weeks with surges of prompt-heavy or cached agentic traffic have both a lower average price and more tokens. The posted price at a fixed blend isolates the creators' pricing decisions. Prompt caching, which the platform reports only in aggregate, lowers the price of repeated prompt tokens for agentic traffic; it is one reason the realized price falls when such traffic surges, and it means that the posted price overstates the marginal price for some users. We cannot measure cached shares by model. OpenRouter's own listed prices, which include temporary discounts and for open-weight models the cheapest host's price, give the estimates reported in Section~\ref{sec:results}.\ref{sec:ident_evidence} and Table~\ref{tab:tail}.

\textit{Price heterogeneity and units.} A normal random coefficient on price produces a tail of nearly price-insensitive users whose compensating variation is unbounded; a log-normal coefficient gives \CSTotalLogPrice{} dollars, close to the main specification. Estimating on request shares gives the same coefficient within sampling error, and because values are then proportional to requests rather than tokens, a ranking of entrants with a rank correlation of \RankCorrRequests{} with the token ranking and \TopTenOverlapRequests{} of the same ten largest entrants. Reasoning models consume more tokens per request; which unit is right is a question about the unit of choice, which the demand system does not answer.

\subsection{Instruments and first stages}\label{app:iv}

The excluded instruments are the differentiation instruments of \citet{GandhiHoude2019} in local and quadratic form for the intelligence index, log speed, open-weights, reasoning and free-tier indicators; the sums of rivals' characteristics; the log parameter count; and the number of other products offered by the same creator in the week. After partialling out the included characteristics and the week effects, we keep the first twelve principal components of the standardized instrument matrix. The first-stage $F$-statistic for the excluded instruments is \FirstStageCS{} in the cross-sectional design and \FirstStageFE{} in the product-fixed-effects design. Table~\ref{tab:firststage} reports the first stages.

\begin{table}[H]\centering\caption{First-stage strength of the excluded instruments}\label{tab:firststage}\small
\begin{tabular}{lrr}\toprule Design & Number of instruments & First-stage $F$ \\ \midrule
Week and creator effects, characteristics included & 12 & 96.9 \\
Week and product effects (within-product variation) & 12 & 34.7 \\
\bottomrule\end{tabular}\end{table}

\textit{The host-count instrument.}\label{app:hostopen} For open-weight models the posted price in our data is the median across the third-party hosts that serve the model, so the number of hosts is a candidate instrument with a first stage that works through competition. Within product and week, an additional log host lowers the log price by \HostOpenFirstStage{} ($t$-statistic \HostOpenFirstStageT{}, \HostOpenProducts{} products, \HostOpenN{} product-weeks). The instrumented price coefficient is \HostOpenAlpha{} (\HostOpenAlphaSE{}), an implied median own-price elasticity of \HostOpenElast{}, against \HostOpenOLSAlpha{} (\HostOpenOLSAlphaSE{}) treating the same prices as predetermined on the same sample. No other evidence in the data supports an elasticity of that size. Hosts also move shares through channels other than price, since they enter when a model's demand grows and each one adds throughput and availability, so the instrument fails the exclusion restriction and the estimate plays no further role in the paper.

\textit{Two further designs.} We also tried to use outages and a cost shifter. An outage removes a product from the menu for a few hours, which would identify where its buyers go. The status page of Anthropic records every incident since December 2023. We measure each day's exposure as the hours of major or critical incidents affecting the API, divided by twenty-four, using \OutIncidents{} incidents on \OutDays{} days, and regress the log daily share of every product in the platform's daily data on exposure interacted with an indicator for Claude models, with product-by-week and day effects. Claude's share does not fall on incident days; the coefficient is \OutOwn{} (\OutOwnSE{}), and \OutOwnNL{} (\OutOwnNLSE{}) excluding the three weeks after each Claude release. The platform reroutes Claude requests to the cloud providers that also serve the models when Anthropic's API fails, and incidents tend to occur when demand for Claude is high, so status-page incidents do not remove Claude from the menu that the platform's users face. The cost of serving an open-weight model rises with the active parameters it uses per token and with the rental price of the GPUs that serve it. We built a monthly index of on-demand H100 rental prices from archived price pages of Lambda and RunPod and used its interaction with log active parameters as an instrument for the price of open-weight products, with product and week effects. The first-stage $F$ statistic is \GpuFAA{} with Artificial Analysis prices and \GpuFOR{} with OpenRouter's listed prices. Posted GPU rental prices change rarely, and the market prices at which capacity actually trades are not archived. The exercise has one by-product: for open-weight products, the within-product regression of mean utilities on price gives a coefficient of \GpuOlsOR{} (\GpuOlsORSE{}) with OpenRouter's listed prices and \GpuOlsAA{} (\GpuOlsAASE{}) with the median host price, consistent with the listed price being the one users of the platform respond to.\label{app:failed}

\subsection{A daily event study}\label{app:daily}

The Data API reports, for every day from 1 January 2025, the tokens of the fifty largest model variants and an aggregate of the rest. We map variants to Artificial Analysis models with the crosswalk (the mapped variants carry \DaMapped{} percent of tokens), drop free variants, and compute each paid model's daily share of platform tokens. Artificial Analysis's captures are almost daily through December 2025 and monthly thereafter, so a change in a model's posted price can be dated to within a few days in 2025. We keep changes of more than five percent whose dating interval is at most ten days, drop the days inside that interval, and require the model to be among the fifty largest on at least half of the days in a window of twenty-one days on each side. Control products are those present on the same share of days with no price change in the window. The regression of the log daily share on the treated product's post-event indicator times the dollar price change includes event-by-product and event-by-day effects and the treated product's own linear trend in event time, so that the jump at the change is measured against the product's ramp-up. \DaEventsRelaxed{} changes qualify; with stricter filters (changes above ten percent, dating within a week, presence on four-fifths of days), \DaEventsStrict{}. The semi-elasticity is \DaSemi{} (\DaSemiSE{}) and \DaSemiStrict{} (\DaSemiStrictSE{}) respectively. Daily data sharpen the timing but not the sample: the price changes that can be dated precisely are few and fall mostly on open-weight models, whose posted price is the median across hosts.

\subsection{Asymmetric responses to price increases and cuts}\label{app:asym}

The event study in Section~\ref{sec:results}.\ref{sec:ident_evidence} finds that shares rise after price cuts and do not fall after price increases in the following month. Two explanations compete: creators time increases to surges in demand, or routing is sticky in a way that mutes the response to increases. Writing each product's posted price as its initial price plus the cumulative increases $U_{jt}$ less the cumulative cuts $C_{jt}$, and entering the two separately in the fixed-effects regression, distinguishes them. Stickiness would make the long-run response to increases smaller than to cuts. Timing would make the association with increases larger, because a transitory surge reverts after the increase. The static regression gives a coefficient of \AsymDownStatic{} (\AsymDownStaticSE{}) on cuts and \AsymUpStatic{} (\AsymUpStaticSE{}) on increases, over \AsymNDown{} products with a cut and \AsymNUp{} with an increase. The dynamic specification with the lagged share gives short-run coefficients of \AsymDownSR{} (\AsymDownSRSE{}) and \AsymUpSR{} (\AsymUpSRSE{}) and long-run coefficients of \AsymDownLR{} and \AsymUpLR{}. The $p$-value for equal responses is \AsymPStatic{} in the static and \AsymPDyn{} in the dynamic specification. The response to increases is larger rather than smaller, which is what timing to transitory peaks predicts. The pattern is also consistent with increases that arrive once a model's demand has saturated, so the asymmetry does not by itself establish the direction of any bias; what it establishes is that the coefficient identified from cuts alone is close to the main estimate.

\subsection{The vertical model}\label{app:vertical}

\emph{Products.} The vertical model is estimated on model-weeks. A free tier and the paid tier of the same model have the same intelligence index and cannot both have positive shares in a model with one dimension of taste heterogeneity, so their tokens are summed; the price is the posted price of the paid tier, or zero for models offered only free. The characteristic $x_j$ is the chained index divided by ten, and exact ties are broken by adding $10^{-7}$ in order of the index.

\emph{Inversion.} In week $t$ order the $K$ models by $x_j$, with the outside option first ($x_0=0$, $d_0=0$). A user with taste $\nu$ chooses model $k$ if $\nu$ lies between the cutoffs $c_k$ and $c_{k+1}$, where $c_k=F^{-1}(1-\sum_{m\ge k}s_m)$ and $F$ is the distribution of $\nu$, standard normal in the baseline and log-normal with log standard deviation 0.5 or 1 in the other rows of Table~\ref{tab:valuation}. Indifference at $c_k$ between $k-1$ and $k$ gives $d_k = d_{k-1} - c_k(x_k-x_{k-1})$. Every model with a positive share is on the upper envelope, and the shares are reproduced exactly.

\emph{Price coefficient.} Writing $d_{jt} = \xi_j + \xi_t - \alpha_V\,p_{jt} + w_{jt}\psi + \Delta\xi_{jt}$, where $\alpha_V$ is the price coefficient relative to the scale of $\nu$ and $w_{jt}$ contains $\log(1+\text{age})$, log speed, log latency and an indicator for the presence of a free tier, $\alpha_V$ is estimated by least squares with model and week effects on paid model-weeks, with standard errors clustered by model. Dollar values are utility differences divided by $\alpha_V$.

\emph{Welfare.} For an interior model $k$, removing it moves the users in $(c_k,c_{k+1})$ to the better of models $k-1$ and $k+1$, whose utilities cross at $c^\ast=(d_{k-1}-d_{k+1})/(x_{k+1}-x_{k-1})$. The loss per choice occasion is $\int_{c_k}^{c^\ast}(u_k-u_{k-1})\,dF+\int_{c^\ast}^{c_{k+1}}(u_k-u_{k+1})\,dF$, with $u_j=d_j+\nu x_j$, computed in closed form. The derivative of model $k$'s share with respect to its own price is $-\alpha_V\,[f(c_k)/(x_k-x_{k-1})+f(c_{k+1})/(x_{k+1}-x_k)]$, which gives the implied elasticities and the linear-demand row of Table~\ref{tab:valuation}; the median implied elasticity across paid model-weeks is \VNElastMedian{}. For the highest-quality model there is only a lower neighbor: its choice interval extends to infinity, the upper-boundary density term is absent, and the welfare integral is over $(c_K,\infty)$. Its winning margin need not be bounded under normal tastes. Flow values recompute the upper envelope of the surviving models. Because tiers are aggregated here, ending only a free tier does not remove the underlying model from this choice set; a tier-level exit requires a counterfactual for tier availability or effective price rather than deletion of the model.

\subsection{The path to pure characteristics}\label{app:path}

The rows of Table~\ref{tab:valuation} with $\sigma$ fixed use the main specification's data, instruments and integration nodes. For each value of $\sigma$ the shares are inverted for the mean utilities, the linear parameters including the price coefficient are concentrated out by GMM with the main specification's final weighting matrix, and the objective is evaluated at the fixed $\sigma$. With the weighting matrix held fixed, the difference between this objective and the objective at the estimate is a distance statistic for the restriction $\sigma=\sigma_0$. Welfare is computed by the same program as in the main specification. The implied elasticities at the repricing events are the own-price elasticities of the repriced product in the week before the event, from the full matrix of elasticities in that week; the measured elasticities are the event-level difference-in-differences estimates of Table~\ref{tab:did}, the coefficient on treated $\times$ post divided by the log price change, with the proprietary cuts re-dated as in Section~\ref{sec:results}.\ref{sec:ident_evidence}. The event-level estimates are noisy and include positive values for some cuts, so we compare medians.

The three-dimensional path uses the specification with random coefficients on the intelligence index, open weights and log output speed, estimated with the same instruments; its rows multiply all three standard deviations by the stated factor and re-solve as above.

\FigPath

\subsection{Slope models and corner bounds}\label{app:corners}

For demand that is both convex and log-concave above the observed price, Proposition~\ref{prop:bounds} bounds each positive-priced product's value by $p_jq_j/(2|\epsilon_{jj}|)$ and $p_jq_j/|\epsilon_{jj}|$ given its elasticity. Before estimating the tail of tastes, a simpler question is how much the values depend on the two corners of Theorem~\ref{thm:tail}: elasticities proportional to price ($\gamma=\theta=0$, the small-share logit) and constant elasticities across products ($\gamma=0$, $\theta=1$). Table~\ref{tab:bounds} applies the bounds with three slope models estimated in the panel. In the logit's form, with the price in levels, the coefficient is \SlLevel{} (\SlLevelSE{}). With the log price the elasticity is \SlLogProp{} (\SlLogPropSE{}) for proprietary and \SlLogOpen{} (\SlLogOpenSE{}) for open-weight products, and \SlTierLow{}, \SlTierMid{} and \SlTierHigh{} (standard errors \SlTierLowSE{}, \SlTierMidSE{}, \SlTierHighSE{}) for products in the lowest, middle and highest third of prices, whose median prices are \SlTierLowPrice{}, \SlTierMidPrice{} and \SlTierHighPrice{} dollars per million tokens. With the logit's slopes the bounds on entrants' value are \BdLogitLo{} to \BdLogitHi{} billion dollars; with constant elasticity by ownership, \BdTypeLo{} to \BdTypeHi{} billion, and by price tercile \BdTierLo{} to \BdTierHi{} billion. Under the ownership model only \BdTypeOverlap{} of the logit's ten largest entrants remain in the top ten and the open-weight share falls to \BdTypeOpen{} percent, with \BdTypeTopThree{} the largest. The joint estimates of Section~\ref{sec:valuation}.\ref{sec:tail} reject that corner ($\theta=1$) and put the market much closer to the logit's.

\begin{table}[t]
\centering\caption{Values of entrants from own-price slopes}\label{tab:bounds}\scriptsize
\resizebox{\textwidth}{!}{\begin{tabular}{lrrrrrrl}
\toprule
 & \multicolumn{2}{c}{Entrants' value (\$ bn)} & Rank corr. & Rank corr. & Top 10 & Open-weight & \\
\cmidrule(lr){2-3}
Slope model & lower & upper & with tokens & with spending & in common & share (\%) & Largest three (upper bound) \\
\midrule
Logit slopes (elasticity proportional to price) & 5.88 & 11.76 & 1.00 & 0.82 & 10 & 63 & DeepSeek V4 Flash 0731 (Max); DeepSeek V4.1 Flash (Max); Hy3 \\
Constant elasticity by ownership & 4.46 & 8.92 & 0.94 & 0.85 & 4 & 47 & Kimi K3 (Max); Claude Opus 4.7 (Max); GLM-5.2 (Max) \\
Constant elasticity by price tercile & 3.90 & 7.80 & 0.97 & 0.84 & 4 & 41 & Claude Opus 4.7 (Max); DeepSeek V4 Flash 0731 (Max); Nemotron 3 Ultra 550B A55B (Reasoning) \\
\bottomrule
\end{tabular}
}
\tabnote{Each row assigns every paid product-week an own-price elasticity from the indicated model and bounds its value by Proposition~\ref{prop:bounds}: $p_jq_j/(2|\epsilon_{jj}|)$ (lower, linear demand beyond the observed price) and $p_jq_j/|\epsilon_{jj}|$ (upper, exponential demand); free products are valued at the main specification's value and half of it. Logit slopes are the main specification's elasticities. The constant-elasticity models are within-product regressions of $\ln(s_{jt}/s_{0t})$ on the log price, interacted with ownership or with the product's price tercile, with product and week effects, age bins, log speed and log latency; the elasticity is the coefficient times $(1-s_{jt})$. Sums over the \NEntrants{} entrants' lifetimes, OpenRouter traffic only. Rank correlations (Spearman) and the top ten refer to the upper bound.}
\end{table}\label{app:slopes}

\emph{Attribution of the tail-based ratio.}\label{app:attrib} The listed-price ratio of \OrRatio{} (Table~\ref{tab:tail}, Panel~D) combines three things: the level of the fitted semi-elasticities, the slope $\theta$ with respect to price and the slope $\gamma$ with respect to share. The level of $\bar h$ depends on where the moderators are centered, so we compare levels at the weights that identify a single price slope: the squared within-product price variation left after product and week effects and the controls. A regression with one common slope recovers approximately the average of product-specific slopes at these weights, and the restricted regression gives \AtRnA{}, close to the logit's \AtAlpha{}. Rescaling the fitted power-law schedule to an average of \AtAlpha{} at these weights requires $\bar h=\AtHbarRescaled{}$ instead of \AtHbar{}. At that level entrants are worth \AtShape{} of the logit value; with $\gamma=\theta=0$ the same calculation gives \AtConst{}, with $\theta$ alone \AtThetaOnly{} and with $\gamma$ alone \AtGammaOnly{}. Averaging over the order in which the two slopes are added (Shapley), the log of the ratio, \AtLogTotal{}, splits into \AtLogTheta{} for $\theta$, \AtLogGamma{} for $\gamma$, \AtLogConst{} for the constant schedule and \AtLogLevel{} for the level. The level term is a consequence of the functional form: at the identifying weights the linear schedule that the regression estimates averages \AtMeanLin{}, close to $\alpha$, while the power law used for valuation averages \AtMeanPow{}, because it is convex in the log moderators and stays positive where the linear form turns negative. Restricted re-estimation orders the slopes in the same way: imposing $\gamma=0$ gives $\theta=\AtRgTheta{}$ and a ratio of \AtRgRatio{}; imposing $\theta=0$ gives $\gamma=\AtRtXi{}$ and \AtRtRatio{}; imposing both gives \AtRnRatio{}.

\emph{Slope models.} The regressions behind Table~\ref{tab:bounds} use paid product-weeks, the dependent variable $\ln s_{jt}-\ln s_{0t}$, product and week effects, nine age bins, log speed and log latency, with standard errors clustered by product. In the levels form the price coefficient is \SlLevel{} (\SlLevelSE{}); the log-price forms give an elasticity of \SlLogProp{} (\SlLogPropSE{}) for proprietary and \SlLogOpen{} (\SlLogOpenSE{}) for open-weight products, and \SlTierLow{} (\SlTierLowSE{}), \SlTierMid{} (\SlTierMidSE{}) and \SlTierHigh{} (\SlTierHighSE{}) by price tercile. Product-weeks are assigned to terciles by the product's mean price. The elasticity assigned to a product-week is the coefficient times one minus its share. Free products have no price elasticity and are valued at the main specification's value (upper bound) and half of it (lower bound); they account for a small part of entrants' value.

\emph{Minimum distance.} For each repricing event $e$ the measured elasticity $\hat\epsilon_e$ is the difference-in-differences coefficient divided by the log price change, with standard error $\hat s_e$. For $\sigma$ on a grid between the estimate and 20, the model elasticity $\epsilon_e(\sigma)$ is interpolated in $\log\sigma$ between the points of the path. The estimator minimizes $J(\sigma)=\sum_e(\hat\epsilon_e-\epsilon_e(\sigma))^2/\hat s_e^2$ over the \MDN{} events; the 95 percent set is $\{\sigma:J(\sigma)\le J_{\min}+3.84\}$. The minimum is at $\sigma=\MDSigma{}$, and the set runs from the lower end of the grid, the main estimate, to \MDCIHi{}. At the minimum $J=\MDJ{}$ on \MDDF{} degrees of freedom. With the six proprietary cuts as Artificial Analysis recorded them, the minimum was at the main estimate and the set ended at 2.06. The re-dated cut to Gemini 1.5 Flash, a large and precisely estimated response on a cheap product whose implied elasticity is small at every point of the path, accounts for most of the change.

\emph{Units.} Artificial Analysis reports the cost of running its intelligence index per task for most models from 2025; dividing by the model's blended price gives tokens per task, of which we take the model's median across captures. Models carrying \UnCover{} percent of the sample's tokens have the field. The task-unit logit uses the price per task, a potential market of twice the platform's tasks (with unmatched traffic at the week's average tokens per task), product and week effects, $\log(1+\text{age})$, log speed and log latency.

\subsection{The tail of tastes in pairwise choices}\label{app:arena}

The tail of the distribution of tastes can also be read from choices that involve no prices. LMArena shows a user the answers of two anonymous models to the user's own prompt and records which the user prefers. We pool four of its releases on Hugging Face, downloaded on 21 November 2026: arena-human-preference-55k, -100k and -140k and arena-expert-5k. After dropping battles that appear in more than one release, ties and models with fewer than two hundred battles, they contain \ArN{} choices with a strict preference, of which the three human-preference releases contribute 39,241, 65,178 and 98,341 and the expert release 761. If the utility of model $m$ on an occasion is $b_m+\varepsilon$ with $\varepsilon$ independent and generalized extreme value with shape $\gamma$, the probability that $a$ beats $b$ is a known function of $b_a-b_b$ and $\gamma$; $\gamma=0$ gives the logistic link of the Bradley--Terry model, that is, the logit. We profile the likelihood over $\gamma$, maximizing over the model effects at each value.

\begin{table}[t]
\centering\caption{The tail of tastes in pairwise choices}\label{tab:arena}\footnotesize
\begin{tabular}{lcccr}
\toprule
Battles & $\hat\gamma$ & 95\% interval & LR against $\gamma=0$ & Battles \\
\midrule
All releases & 0.37 & [0.3, 0.4] & 43.8 & 203,521 \\
2023--2024 release & 0.19 & [0.1, 0.3] & 6.0 & 39,241 \\
2024--2025 release & 0.38 & [0.2, 0.5] & 12.6 & 65,178 \\
2025 release & 0.61 & [0.5, 0.7] & 40.3 & 98,341 \\
English prompts & 0.50 & [0.3, 0.6] & 15.2 & 87,978 \\
Coding prompts & 0.55 & [0.3, 0.7] & 13.4 & 39,883 \\
\bottomrule
\end{tabular}

\tabnote{Maximum likelihood on LMArena's public battles in which a user preferred one of two anonymous models (ties dropped; models with at least 200 battles). The utility of a model on an occasion is a model effect plus an i.i.d.\ generalized extreme value draw with shape $\gamma$; $\gamma=0$ is the logistic (Bradley--Terry) model, $\gamma<0$ gives an upper-bounded GEV product shock in this pairwise specification. The likelihood is profiled over a grid of $\gamma$ with step 0.1, maximizing over the model effects at each value; the interval collects the grid values within 1.92 log points of the maximum; LR is twice the log-likelihood gain over $\gamma=0$.}
\end{table}

Table~\ref{tab:arena} reports the estimates. Across all releases $\hat\gamma=\ArXi{}$, with an interval of [\ArLo{}, \ArHi{}], and the likelihood ratio against the logistic link is \ArLR{}. Negative GEV shape parameters ($\gamma<0$) fit worst within this pairwise specification. The estimate is larger in the later releases and for coding prompts. The heavier tail is visible without the model: in the \ArBigGapN{} battles between models whose logistic ratings differ by more than two units, the weaker model won \ArBigGapObs{} percent of the time, against \ArBigGapLogit{} percent predicted by the logistic link.

These battles complement the marketplace estimate of the tail. They carry no prices, count battles instead of tokens, and pool prompts of different difficulty. Heterogeneity in quality gaps across prompts can thicken the pooled tail. The preference for a positive shape parameter is therefore evidence within this pairwise GEV specification; it does not identify the marketplace's token-weighted taste distribution or test every bounded-margin model.

\subsection{A single demand system with use-case micro moments}\label{app:micro}
The category-by-category estimates of Section~\ref{sec:facts} treat each use case as a separate market. A more disciplined use of the same data is as micro moments in one demand system \citep{BLP2004,ConlonGortmaker2025}. The platform's classification tells us, for each use case, the average quality of the models that use case routes to, and the model should reproduce those averages. We implement this with typed agents. Every market contains six types of user (programming, role-play, technology, science, translation and other), with population weights equal to the platform's classified-token shares in that week. Type dummies enter as demographics with type-specific shifts to the coefficient on the intelligence index, and a normal random coefficient on the index captures dispersion within type. The five micro moments match, for each named type, the model's conditional expectation $\E[\text{index}_j \mid \text{type } c,\ j \neq 0]$ to its observed counterpart in the \MicroMarkets{} weeks with category data. Product and week effects, the price coefficient and the differentiation instruments are as in the main specification.

\begin{table}[t]
\centering\caption{Single demand system with use-case micro moments}\label{tab:micro}\small
\resizebox{\textwidth}{!}{\begin{tabular}{lrrrrrr}\toprule Type & Weight (\%) & Index shift $\pi_c$ (s.e.) & $\beta^{\mathrm{index}}_c$ & Observed mean index & Simulated mean index & Entrants' CS share (\%) \\ \midrule
Programming & 36 & 1.01 (3.70) & 1.32 & 22.3 & 21.0 & 56 \\
Roleplay & 19 & 1.33 (3.59) & 1.64 & 17.2 & 17.1 & 12 \\
Technology & 18 & 0.35 (3.67) & 0.66 & 20.6 & 20.2 & 16 \\
Science & 17 & 0.73 (3.64) & 1.04 & 19.8 & 19.6 & 10 \\
Translation & 3 & 1.50 (3.58) & 1.81 & 16.0 & 15.9 & 1 \\
Other (baseline) & 8 & 0 & 0.31 (0.28) & & & 4 \\
\midrule Price coefficient $\alpha$ (common) & & 0.180 (0.023) & & & & \\
Within-type s.d. of index taste $\sigma$ & & 1.69 (0.13) & & & & \\
\bottomrule\end{tabular}
}
\tabnote{Typed agents with population weights equal to the platform's classified-token shares by week. Type dummies shift the coefficient on the intelligence index; standard errors of the shifts in parentheses. Micro moments match the model's conditional mean index of the models each type routes to with the observed token-weighted mean in \MicroMarkets{} weeks with category data. A type's index coefficient is the second-stage coefficient for the baseline type plus the type shift. Entrants' surplus share is the type's share of the lifetime contributions of entrants, computed from the single system with each type's own coefficients.}
\end{table}

Table~\ref{tab:micro} reports the estimates. The single system matches the five moments (the largest deviation between simulated and observed mean index is \MicroFitMaxDev{} index points) and leaves the price coefficient at \MicroAlpha{} (\MicroAlphaSE{}), with within-type dispersion of \MicroSigmaIndex{} (\MicroSigmaIndexSE{}) per ten points. Every named type is assigned a larger taste for the index than the residual type, by between \MicroPiIndexTechnology{} (technology) and \MicroPiIndexTranslation{} (translation) per ten points, but the shifts have standard errors of about 3.6 and do not distinguish the types from one another. Five conditional means identify five shifts only loosely in a system that also has a free dispersion parameter. The system does reproduce the concentration of entrants' value in programming traffic, which receives \MicroEntrantsShareProgramming{} percent of entrants' contributions on a population weight of \MicroWeightProgramming{} percent. We also attempted moments on the mean price each type pays, which would identify type-specific price coefficients. These moments proved uninformative: free and near-free tiers dominate every type's mean price, the objective is flat in the type-specific price shifts, and the optimizer does not converge. The separate estimates of Section~\ref{sec:facts} therefore remain the source for tastes by type.

\section{Supply, Incumbents and Further Results}\label{app:more}

\subsection{Incumbents' prices after entry}\label{app:inc}

The contributions in the paper hold rivals' prices fixed. Table~\ref{tab:incumbent} asks whether rivals' posted prices in fact moved. In the eight weeks after each of the ten largest entrants arrived, the mean change in incumbents' log posted prices was \IncPost{} percent, against \IncPre{} in the eight weeks before and \IncBase{} across all product-weeks. \IncShareCut{} percent of incumbents had a lower price eight weeks later, against \IncBaseShareCut{} percent in all weeks. Because the entry indicator varies only by week, the regression includes product effects and a linear trend rather than week effects, with standard errors clustered by week. It attributes to the four entry weeks a change of \IncReg{} log points (standard error \IncRegSE{}), and \IncRegProp{} (\IncRegPropSE{}) for proprietary incumbents; in a placebo distribution of random sets of four weeks, \IncPlaceboP{} of draws show a larger fall. The sixteen entry weeks of the twenty-five largest entrants give \IncRegTwentyFive{} (\IncRegSETwentyFive{}), and the \IncEventsShare{} entry weeks of the \IncEntrantsShare{} entrants that reached two percent of the potential market give \IncRegShare{} (\IncRegSEShare{}), with net cuts worth \IncRatioPctShare{} percent of those entrants' surplus; the larger set of events rules out an average response of more than about one and a half log points. Valued at observed tokens, the net price cuts of incumbents in the eight weeks after the ten largest entries were worth \IncCutsUSD{} dollars, \IncRatioPct{} percent of the \IncEntrantsUSD{} dollars of surplus the entrants themselves created over the same weeks; after the twenty-five largest entries incumbents' prices rose on net. Incumbents may trim prices by a few percent after the largest entries. The value of the trims is small relative to the value of the entrants.

\begin{table}[t]
\centering\caption{Incumbents' posted prices after the arrival of the largest entrants}\label{tab:incumbent}\small
\resizebox{0.95\textwidth}{!}{\begin{tabular}{lrrr}\toprule & Ten largest entrants & Twenty-five largest entrants & Entrants reaching 2\% share \\ \midrule
Entrants & 10 & 25 & 67 \\
Entry weeks & 4 & 16 & 43 \\
Incumbent paid products observed over the window & 117 & 1,262 & 3,854 \\
Mean change in log posted price, eight weeks after entry & $-$0.002 & +0.014 & +0.001 \\
\quad eight weeks before entry & $-$0.019 & +0.002 & $-$0.002 \\
\quad all product-weeks (baseline) & $-$0.006 & $-$0.006 & $-$0.006 \\
Share of incumbents with a lower price eight weeks later & 14\% & 5\% & 6\% \\
\quad baseline & 2\% & 2\% & 2\% \\
Regression: entry-week indicator, product effects and trend (s.e.) & $-$0.041 (0.023) & +0.005 (0.011) & +0.003 (0.007) \\
\quad proprietary incumbents only & $-$0.027 (0.013) & $-$0.003 (0.006) & +0.002 (0.004) \\
Placebo: share of 999 random week sets with a larger price fall & 0.14 & 0.98 & 0.93 \\
Value of incumbents' net price cuts over eight weeks (M\$) & 15 & $-$1 & 27 \\
Entrants' own surplus over the same eight weeks (M\$) & 989 & 1,562 & 1,961 \\
\bottomrule\end{tabular}
}
\tabnote{Entry weeks are the weeks in which the ten (twenty-five) entrants with the largest lifetime surplus first appear. Incumbents are paid products present at least a week before the entry week and eight weeks after it. The regression is of the eight-week-forward change in a product's log posted price on an indicator for entry weeks, with product effects and a linear trend, over all product-weeks; standard errors clustered by calendar week. The placebo row is the share of 999 random sets of the same number of weeks after which the mean change in incumbents' prices was lower than after the entry weeks. The value of net price cuts is the sum over incumbents of their tokens in the eight weeks after entry times the fall in their price from the entry week, in millions of dollars; the entrants' surplus is the sum of their weekly contributions over the same weeks.}
\end{table}

\subsection{A two-type supply side}\label{app:supply}

We assume that proprietary creators choose the per-token prices of their products on the platform to maximize the sum of profits over their portfolio, taking rivals' prices as given, while open-weight and free products are priced exogenously, by competitive third-party hosting at cost or at zero. The first-order conditions at observed prices identify marginal costs for proprietary products given the estimated demand system. Table~\ref{tab:supply} summarizes the result. The implied cost is non-negative for only \SupplyShareNonneg{} percent of proprietary product-weeks (\SupplyShareNonnegHigh{} percent of those priced at a dollar or more, none of those priced below), with a median implied markup of \SupplyMedianMarkup{} dollars per million tokens. The demand system's price sensitivity is too low, and the posted prices of most proprietary models too close to those of open models, for platform-level profit maximization to rationalize them. We read this as evidence that static Bertrand--Nash pricing against the platform's demand does not describe creators' list prices, which lie below the platform-level optimum. Three explanations are consistent with that: creators set one list price for a far larger market, in which demand through direct contracts, cloud resellers and competing models may be more price-sensitive than on the platform; they may price below short-run optima to build scale and developer adoption; and the common price coefficient may understate price sensitivity among cheap products, as the steeper semi-elasticities of cheaper products in Section~\ref{sec:valuation}.\ref{sec:tail} suggest. The calculation uses the main specification's elasticities. Under the steeper own-price responses estimated in Section~\ref{sec:valuation}.\ref{sec:tail}, implied markups would be smaller for the products whose fitted semi-elasticities exceed $\alpha$, so repeating it with those responses is a check on the tail specification as well as on the pricing model. Because the pricing model is rejected, we put little weight on its counterfactual, in which removing a large entrant and letting proprietary rivals reprice changes the welfare loss by a median factor of \SupplyMedianRatio{} relative to fixed prices.

\begin{table}[H]\centering\caption{Two-type supply side: implied costs and repricing counterfactuals}\label{tab:supply}\small
\begin{tabular}{lr}\toprule \multicolumn{2}{l}{\emph{Implied marginal costs of proprietary products (Bertrand--Nash on the platform)}} \\ \midrule
Proprietary product-weeks & 5,809 \\
Share with non-negative implied cost & 27\% \\
\quad priced at \$1 or more per million tokens & 41\% \\
\quad priced below \$1 & 0\% \\
Median implied markup (\$ per million tokens) & 5.67 \\
\bottomrule\end{tabular}
\vspace{1ex}
\resizebox{\textwidth}{!}{\begin{tabular}{lrrrr}\toprule Entrant & Value, prices fixed (M\$) & Value, rivals reprice (M\$) & Ratio & Mean rival price change \\ \midrule
DeepSeek V4.1 Flash (Max) & 849 & 885 & 1.04 & +8.4\% \\
GLM-5.3-Flash & 552 & 597 & 1.08 & +5.3\% \\
GPT-5.6 Luna (Max) & 453 & 435 & 0.96 & $-$2.7\% \\
Hy3 & 288 & 299 & 1.04 & +2.9\% \\
DeepSeek V4 Flash 0731 (Max) & 249 & 269 & 1.08 & +2.4\% \\
MiniMax-M3 & 222 & 234 & 1.06 & +1.4\% \\
GLM-5.2 (Max) & 209 & 227 & 1.09 & +1.5\% \\
MiMo-V2.5 & 202 & 208 & 1.03 & +1.4\% \\
Nemotron 3 Ultra 550B A55B (Reasoning) & 154 & 157 & 1.02 & +0.7\% \\
DeepSeek V4 Pro 0813 (Max) & 113 & 122 & 1.08 & +1.0\% \\
\bottomrule\end{tabular}}
\begin{minipage}{\textwidth}\footnotesize\emph{Notes:} Costs from the first-order conditions of multi-product Bertrand--Nash pricing by proprietary creators at observed prices, with open-weight and free products priced exogenously. Counterfactuals: value of the entrant over its first thirteen weeks with all prices fixed, and with proprietary rivals repricing to the new equilibrium after the entrant's removal; mean rival price change is the average proportional change in proprietary rivals' prices.\end{minipage}
\end{table}

\subsection{Further specifications and figures}\label{app:further}

\FigPlacebo
\begin{table}[t]
\centering\caption{The price coefficient under alternative sources of identification: all estimates}\label{tab:ident_full}\small
\resizebox{\textwidth}{!}{\begin{tabular}{llrrr}\toprule Specification & Source of identification & $\alpha$ & (s.e.) & Median elasticity \\ \midrule
Logit, creator and week effects & cross-section, predetermined & 0.031 & (0.008) & $-$0.02 \\
Logit, creator and week effects & cross-section, differentiation IV & 0.058 & (0.031) & $-$0.05 \\
Logit, product and week effects & within product, predetermined & 0.148 & (0.074) & $-$0.12 \\
RC logit, product and week effects (main) & within product, predetermined & 0.186 & (0.076) & $-$0.15 \\
RC logit, log-normal price coefficient (median) & within product, predetermined & 0.385 &  & $-$0.39 \\
RC logit, log-normal taste for the index & within product, predetermined & 0.190 & (0.076) & $-$0.15 \\
RC logit, posted price blended at 17:1 & within product, predetermined & 0.290 & (0.101) & $-$0.16 \\
RC logit, price at the product-week's own token mix & within product, predetermined & 0.012 & (0.009) & $-$0.01 \\
RC logit, request shares & within product, predetermined & 0.222 & (0.073) & $-$0.18 \\
RC logit, open-weight prices held at first posted value & within product, proprietary repricings and free tiers & 0.181 & (0.078) & $-$0.15 \\
Logit, product and week effects & within product, differentiation IV & 0.279 & (0.416) & $-$0.22 \\
RC logit, product and week effects & within product, differentiation IV & 0.985 & (0.516) & $-$0.79 \\
Logit, product and week effects & within product, number-of-hosts IV & 2.335 & (0.395) & $-$1.87 \\
RC logit, realized price & within product, predetermined & 0.002 & (0.004) & $-$0.00 \\
Nested logit (free, open, proprietary), product and week effects & within product, predetermined & 0.069 & (0.041) & $-$0.13 \\
Logit, open-weight paid products only & within product, number-of-hosts IV & 5.541 & (0.952) & $-$2.35 \\
Free versus paid tier of the same model, same week & within model-week contrast &  &  &  \\
Dynamic logit, long-run coefficient & within product, lagged share & 0.153 &  &  \\
Event study, price cuts only & four weeks after repricing &  &  & $-$0.07 \\
Event study, price increases only & four weeks after repricing &  &  & $-$0.02 \\
Stacked difference-in-differences, proprietary list-price cuts (re-dated) & announced creator price changes & 0.236 & (0.118) & $-$1.64 \\
Stacked difference-in-differences, all price cuts & posted-price changes & 0.304 & (0.126) & $-$0.71 \\
Stacked difference-in-differences, price increases & posted-price changes & $-$0.007 & (0.313) & $-$0.01 \\
\bottomrule\end{tabular}
}
\tabnote{Each row is a separate estimate of the price coefficient $\alpha$ (dollars per million tokens), with its standard error, clustered by product, and the implied median own-price elasticity across paid products. The event-study elasticity is the change in residualized log share over the four weeks after a repricing divided by the log price change; the dynamic long-run coefficient is the short-run coefficient divided by one minus the coefficient on the lagged share. The free-versus-paid contrast is reported in the text.}
\end{table}
\begin{table}[t]
\centering\caption{Announced list-price changes of proprietary models: difference-in-differences estimates}\label{tab:did}\footnotesize
\resizebox{\textwidth}{!}{\begin{tabular}{llrrrrrr}\toprule Model & Week & Price before & Price after & Pre-event share (\%) & $\beta$ (s.e.) & Elasticity & Implied $\alpha$ \\ \midrule
\multicolumn{8}{l}{\emph{Price cuts, dated from the creators' announcements and OpenRouter's listed prices}} \\
GPT-4o (Nov '24) & 2024-09-30 & 7.50 & 4.38 & 0.9 & $-$0.01 (0.28) & 0.02 & 0.00 (0.09) \\
Gemini 1.5 Flash (Sep '24) & 2024-08-12 & 0.53 & 0.13 & 0.6 & 2.99 (0.16) & $-$2.15 & 7.58 (0.41) \\
GPT-5.6 Sol (Max) & 2026-08-17 & 11.25 & 8.00 & 0.4 & 1.32 (0.26) & $-$3.88 & 0.41 (0.08) \\
Gemini 1.5 Pro (Sep '24) & 2024-09-30 & 5.25 & 2.19 & 0.3 & 0.63 (0.28) & $-$0.72 & 0.21 (0.09) \\
\midrule
Precision-weighted, proprietary cuts (n=4) & & & & & & $-$1.94 (0.11) & 0.330 (0.050) \\
Precision-weighted, open-weight cuts (host-driven) (n=18) & & & & & & $-$0.16 (0.07) & 0.156 (0.106) \\
Precision-weighted, open-weight increases (host-driven) (n=13) & & & & & & 0.15 (0.08) & $-$0.170 (0.116) \\
\bottomrule\end{tabular}
}
\tabnote{Each row is a change of more than 25 percent in the posted blended price of a proprietary paid product with a pre-event share of at least 0.1 percent of the potential market. $\beta$ is the coefficient on treated $\times$ post in a regression of the log share relative to the outside good on product and week effects over the eight weeks before and after the change; controls are the proprietary paid products whose price did not change in the window. Standard errors clustered by product. Elasticity is $\beta$ divided by the log price change; implied $\alpha$ is $-\beta$ divided by the dollar change. Precision-weighted combinations use inverse-variance weights. Open-weight changes are shown for comparison. The proprietary cuts are dated to the week in which each cut took effect, from the creators' announcements and OpenRouter's listed prices (Section~\ref{sec:results}.\ref{sec:ident_evidence}); prices before and after are the creators' list prices blended at three to one. Six changes that Artificial Analysis's records suggest are not listed: Gemini 1.0 Pro (2024-04-08; the cut cannot be dated), Claude Sonnet 5 (2026-07-27; no price change), the June 2024 tier changes for Gemini 1.5 Pro and Flash, and two increases that never appear in OpenRouter's listed prices, Gemini 2.5 Flash (2025-07-28; a move from preview to general-availability variants) and Gemini 2.0 Flash (2026-02-02). The open-weight events are dated by the week in which Artificial Analysis's recorded host-median price changed. Model names are Artificial Analysis's labels for the evaluated configuration.}
\end{table}
\FigEventStudy
\begin{table}[t]
\centering\caption{Probing the natural experiments: refinements, placebos and pre-trends}\label{tab:did_deep}\small
\resizebox{\textwidth}{!}{\begin{tabular}{lrrr}\toprule Design & $\alpha$ & (s.e.) & Events \\ \midrule
Stacked DiD, re-dated proprietary cuts, all weeks & 0.236 & (0.118) & 4 \\
\quad dropping the week straddling the effective date & 0.239 & (0.119) & 4 \\
\quad controls within a factor of three of the pre-event price & 0.301 & (0.126) & 4 \\
\quad controls that entered within ten weeks of the treated product & 0.303 & (0.102) & 4 \\
\quad treated product's linear pre-trend extrapolated & $-$0.423 & (0.238) & 4 \\
Leave-one-event-out range & 0.17 to 0.37 & & \\
\midrule
Placebo: 999 draws of fake events on unchanged products, mean (s.d.) & $-$0.04 & (0.54) & \\
\quad one-sided p-value of the actual estimate & 0.04 & & \\
Event-time coefficients: mean over weeks $-8$ to $-2$ & $-$0.10 & & \\
\quad mean over weeks 0 to 4 & $-$0.03 & & \\
\quad mean over weeks 5 to 8 & 0.19 & & \\
Treated pre-trend per week ($\alpha$ units) & 0.231 & (0.079) & \\
\bottomrule\end{tabular}
}
\tabnote{Stacked difference-in-differences across the four re-dated proprietary list-price cuts of Section~\ref{sec:results}.\ref{sec:ident_evidence}, with event-specific product and week effects and proprietary controls; standard errors clustered by product. Event days are the effective dates of the cuts (12 August 2024 for Gemini 1.5 Flash, 1 October 2024 for Gemini 1.5 Pro, between 2 and 6 October 2024 for GPT-4o, and 21 August 2026 for GPT-5.6 Sol). The first row keeps every week and equals the estimate of Table~\ref{tab:ident_full} (\DiDStackedAlphaPropCuts{}); the second row drops the week containing the cut where the cut took effect after its Monday. The \EvPostPre{} of Table~\ref{tab:alpha_v14} is a different statistic, the mean of the weekly event-time coefficients after the cut against the eight weeks before. Age-matched controls are products that entered the platform within ten weeks of the treated product. The detrended design adds a treated-product linear time trend estimated jointly with the treatment effect. Placebo draws assign the actual price changes to randomly chosen proprietary products whose price never changed, at random dates. The leave-one-out range, the placebo draws, the event-time coefficients and the age-matched and detrended designs all drop the straddling week.}
\end{table}
\FigPretrends
\begin{sidewaystable}
\centering\caption{Entrants with the largest consumer-surplus contribution}\label{tab:top_models}\footnotesize
\resizebox{\textheight}{!}{\begin{tabular}{llrrrrrrccr}
\toprule
Model & Creator & Entry week & Index & Price & Peak share (\%) & CS first 13 wks (M\$) & CS lifetime (M\$) & 95\% CI & Rank (5--95\%) & From outside (\%) \\
\midrule
DeepSeek V4 Flash 0731 (Max) & DeepSeek & 2026-04-20 & 33.52 & 0.37 & 10.65 & 249.07 & 1,211.49 & [717, 3,952] & 1--2 & 17.71 \\
DeepSeek V4.1 Flash (Max) & DeepSeek & 2026-09-07 & 39.42 & 0.53 & 11.92 & 849.31 & 849.31 & [479, 2,904] & 2--3 & 15.14 \\
Hy3 & Tencent & 2026-04-20 & 27.29 & 0.18 & 9.17 & 287.05 & 657.32 & [399, 2,293] & 3--5 & 25.53 \\
MiMo-V2.5 & Xiaomi & 2026-04-20 & 27.62 & 0.17 & 9.01 & 202.35 & 582.19 & [346, 2,042] & 4--6 & 26.00 \\
GLM-5.3-Flash & Z AI & 2026-08-24 & 43.91 & 0.24 & 5.59 & 551.59 & 551.59 & [284, 1,600] & 3--7 & 7.23 \\
GPT-5.6 Luna (Max) & OpenAI & 2026-07-06 & 40.32 & 0.45 & 7.17 & 452.66 & 471.88 & [243, 1,501] & 4--8 & 9.66 \\
Nemotron 3 Ultra 550B A55B (Reasoning) & NVIDIA & 2026-06-01 & 28.19 & 0.00 & 2.54 & 154.34 & 345.81 & [203, 1,278] & 6--11 & 28.30 \\
MiniMax-M3 & MiniMax & 2026-06-01 & 34.13 & 0.45 & 4.85 & 221.57 & 304.59 & [192, 924] & 7--14 & 13.89 \\
DeepSeek V4 Pro 0813 (Max) & DeepSeek & 2026-04-20 & 34.70 & 1.06 & 2.89 & 113.28 & 287.99 & [166, 956] & 8--13 & 12.86 \\
GLM-5.2 (Max) & Z AI & 2026-06-15 & 39.36 & 2.15 & 3.03 & 208.51 & 246.87 & [115, 894] & 10--17 & 7.57 \\
MiMo-V2.6-Flash & Xiaomi & 2026-09-21 & 37.83 & 0.17 & 3.33 & 203.84 & 203.84 & [121, 703] & 10--21 & 16.66 \\
Gemini 3 Flash Preview (Non-reasoning) & Google & 2025-12-15 & 18.42 & 1.12 & 4.11 & 43.57 & 202.74 & [106, 756] & 10--22 & 36.59 \\
Claude Sonnet 4.6 (Non-reasoning, High) & Anthropic & 2026-02-16 & 25.56 & 6.11 & 3.35 & 75.67 & 193.66 & [57, 1,287] & 9--22 & 22.03 \\
Gemini 2.5 Flash (Non-reasoning) & Google & 2025-04-14 & 11.15 & 0.79 & 9.62 & 15.92 & 176.83 & [87, 485] & 11--30 & 47.89 \\
DeepSeek V3.2 (Non-reasoning) & DeepSeek & 2025-12-01 & 15.14 & 0.40 & 3.37 & 29.37 & 158.51 & [88, 522] & 13--28 & 41.76 \\
Claude Opus 4.7 (Max) & Anthropic & 2026-04-13 & 39.30 & 10.30 & 3.65 & 128.17 & 152.84 & [25, 1,709] & 8--42 & 4.36 \\
Gemini 2.5 Flash-Lite (Non-reasoning) & Google & 2025-06-16 & 8.89 & 0.18 & 2.45 & 5.07 & 142.69 & [71, 493] & 14--30 & 60.13 \\
GLM-5.3 (Max) & Z AI & 2026-08-17 & 46.48 & 2.15 & 1.58 & 138.96 & 138.96 & [53, 523] & 13--29 & 4.83 \\
Grok Code Fast 1 & xAI & 2025-08-25 & 15.23 & 0.53 & 13.28 & 90.63 & 129.31 & [64, 171] & 16--60 & 27.15 \\
GPT-6 Luna (Max) & OpenAI & 2026-09-21 & 38.05 & 0.20 & 2.06 & 123.41 & 123.41 & [66, 497] & 14--32 & 16.06 \\
\bottomrule
\end{tabular}
}
\tabnote{Index is the chained AA intelligence index; price is the token-weighted blended price over the model's life; peak share is the largest weekly share of the potential market. Consumer-surplus figures are in millions of dollars at the main price coefficient and refer to OpenRouter traffic only; the interval is a 95 percent parametric bootstrap interval with \BootDraws{} draws, and ``Rank (5--95\%)'' is the 5th to 95th percentile of the model's position in the ranking of entrants across the same draws. ``From outside'' is the token-weighted share of the model's tokens that would go to the outside option rather than to another model on the menu if it were removed; the outside option includes both routing elsewhere and not making the request. Index and prices are based on data from Artificial Analysis (\url{https://artificialanalysis.ai/}); the chain-linked index is constructed by the authors and is not endorsed by Artificial Analysis.}
\end{sidewaystable}
\FigTopModels
\begin{table}[t]
\centering\caption{Consumer surplus from entrants, by group}\label{tab:groups}\small
\resizebox{0.9\textwidth}{!}{\begin{tabular}{llrrrr}
\toprule
Grouping & Group & Entrants & CS first 13 wks (M\$) & CS lifetime (M\$) & Tokens (T) \\
\midrule
Entry quarter & 2024Q1 & 2 & 0.1 & 0.7 & 0.1 \\
Entry quarter & 2024Q2 & 16 & 2.5 & 39.2 & 6.8 \\
Entry quarter & 2024Q3 & 23 & 3.4 & 122.1 & 22.5 \\
Entry quarter & 2024Q4 & 22 & 2.8 & 29.3 & 5.4 \\
Entry quarter & 2025Q1 & 39 & 55.1 & 192.9 & 35.0 \\
Entry quarter & 2025Q2 & 39 & 155.5 & 581.7 & 103.6 \\
Entry quarter & 2025Q3 & 42 & 226.1 & 590.7 & 106.5 \\
Entry quarter & 2025Q4 & 39 & 215.9 & 631.7 & 115.5 \\
Entry quarter & 2026Q1 & 38 & 742.1 & 1,152.8 & 207.2 \\
Entry quarter & 2026Q2 & 32 & 2,061.9 & 4,359.9 & 771.6 \\
Entry quarter & 2026Q3 & 39 & 3,363.7 & 3,406.3 & 594.9 \\
Entry quarter & 2026Q4 & 7 & 159.7 & 159.7 & 28.7 \\
Open weights & Proprietary & 145 & 2,792.9 & 4,168.4 & 745.7 \\
Open weights & Open weights & 193 & 4,195.9 & 7,098.6 & 1,252.2 \\
Reasoning & Non-reasoning & 197 & 877.0 & 2,275.8 & 410.8 \\
Reasoning & Reasoning & 141 & 6,111.8 & 8,991.2 & 1,587.0 \\
\bottomrule
\end{tabular}
}
\tabnote{Entrants are models first observed on OpenRouter more than four weeks after the start of the estimation sample. Figures are sums over models in the group, in millions of dollars (OpenRouter traffic only) and trillions of tokens.}
\end{table}
\begin{table}[t]
\centering\caption{Coverage of the estimation sample by half-year}\label{tab:coverage}\small
\resizebox{\textwidth}{!}{\begin{tabular}{lrrrrrrr}
\toprule
Period & Weeks & Products & Models & Creators & Tokens (T) & Free-tier share & Matched share of tokens \\
\midrule
2024H1 & 20 & 48 & 42 & 15 & 0.918 & 0.030 & 0.733 \\
2024H2 & 27 & 97 & 83 & 19 & 4.45 & 0.014 & 0.846 \\
2025H1 & 24 & 198 & 153 & 21 & 42.72 & 0.331 & 0.957 \\
2025H2 & 26 & 258 & 209 & 28 & 119 & 0.118 & 0.964 \\
2026H1 & 26 & 281 & 247 & 32 & 542 & 0.090 & 0.902 \\
2026H2 & 15 & 106 & 99 & 20 & 1,290 & 0.089 & 0.807 \\
\bottomrule
\end{tabular}
}
\tabnote{Matched share is the share of all OpenRouter tokens in the period routed to models in the estimation sample. The free-tier share is the share of sample tokens routed to free tiers.}
\end{table}
\FigEntryQuarter

\paragraph{Unrestricted random coefficient on the constant.} Allowing a random coefficient on the constant in the main specification gives a standard deviation of \SigmaConstRCIV{} with a standard error of \SigmaConstRCIVSE{} in the instrumented version and an estimate on the boundary in the predetermined-price version. It is not identified by the within-product variation and is fixed at zero in the reported specifications.

\paragraph{Log-normal taste for the intelligence index.} Replacing the normal random coefficient on the index with $\beta_i = \exp(\pi + \sigma\nu_i)$, so that every user values quality positively, gives $\pi = \LIPi{}$ (standard error \LIPiSE{}) and $\sigma = \LISigma{}$ (\LISigmaSE{}). The product effects absorb the mean utility of the index, so the two parameters are identified only from the shape of the heterogeneity and are imprecise, but the implied distribution (median \LIIndexMedian{}, mean \LIIndexMean{}, standard deviation \LIIndexSD{} per ten index points) is well determined. The price coefficient is \LIAlpha{} (\LIAlphaSE{}). Entrants' lifetime contributions sum to \LIEntrants{} dollars, with the same ten largest entrants and a rank correlation of \LIRankCorr{} with the main ranking, as Proposition~\ref{prop:logit} implies.

\paragraph{Reweighting entrants' contributions across use cases.} Each use-case demand system of Section~\ref{sec:facts} gives every entrant a lifetime contribution per token of that use case's traffic. Aggregating these with the platform's own use-case weights (programming \RWProgWeight{} percent of the tokens in the five use cases) reproduces the main ranking (rank correlation \RWPlatformRankCorrMain{}). Aggregating them instead with an illustrative enterprise-like mix, in which programming has 30 percent of the weight, technology 35, science 25, translation 8 and role-play 2, gives a ranking with a rank correlation of \RWEnterpriseRankCorr{} with the platform-weighted one and the same ten largest entrants (\RWEnterpriseTopTen{} of ten), led by \RWEnterpriseTopThree{}. This illustrative reweighting leaves the leading entrants unchanged. It is not a fixed-composition re-estimation of pooled demand over time.

\paragraph{Differentiation instruments within products.} With three, six, twelve and twenty principal components of the differentiation-instrument matrix as excluded instruments, the product-fixed-effects logit price coefficient is $-1.04$, $-0.13$, $-0.11$ and $+0.09$ respectively, with first-stage $F$-statistics between 36 and 80. The instability reflects what the instruments measure within a product: the arrival and departure of close rivals, which shifts the product's share directly.

\paragraph{Welfare at alternative price coefficients.} The rows of Table~\ref{tab:robustness} that fix the price coefficient hold the estimated mean utilities fixed and change only the conversion of utility into dollars. Every ratio in the paper is therefore identical across them.

\end{document}